\documentclass[11pt,a4paper]{article}
\usepackage{fullpage}
\usepackage{thm-restate}
\usepackage{amsmath,amsthm,amssymb,mathtools,bbm}
\usepackage{array,booktabs}
\usepackage{complexity,enumitem,xspace}
\usepackage{tikz}
\usetikzlibrary{calc}
\usepackage{needspace,microtype}
\usepackage{todonotes}
\usepackage[numbers]{natbib}
\usepackage{hyperref}
\hypersetup{hypertexnames=false}
\usepackage{aliascnt}
\usepackage{etoolbox}
\usepackage[capitalise]{cleveref}

\newaliascnt{lemma}{theorem}
\newtheorem{lemma}[lemma]{Lemma}
\aliascntresetthe{lemma}
\crefname{lemma}{Lemma}{Lemmas}
\Crefname{lemma}{Lemma}{Lemmas}
\newaliascnt{corollary}{theorem}
\newtheorem{corollary}[corollary]{Corollary}
\aliascntresetthe{corollary}
\crefname{corollary}{Corollary}{Corollaries}
\Crefname{corollary}{Corollary}{Corollaries}
\theoremstyle{definition}
\newtheorem{definition}{Definition}

\newlength{\RoundedBoxWidth}
\newsavebox{\GrayRoundedBox}
\newenvironment{GrayBox}[1]%
  {
    \setlength{\RoundedBoxWidth}{.93\textwidth}
    \def \boxheading{#1}
    \begin{lrbox}{\GrayRoundedBox}
      \begin{minipage}{\RoundedBoxWidth}%
  }
  {
      \end{minipage}
    \end{lrbox}
    \begin{center}
      \begin{tikzpicture}
        \node(Text) [
          fill = none,
          rounded corners = 2ex,
          inner sep = 2ex,
          text width = \RoundedBoxWidth
        ]{\usebox{\GrayRoundedBox}};

        \coordinate(X) at (current bounding box.north west);
        \node(Title) [draw = none,
          rectangle,
          inner sep = 3pt,
          anchor = north west,
          fill = none]
        at ($(X) + (6pt, .75em)$) {\boxheading};
        
        \draw[black!20, line width=0.4pt, rounded corners=2ex] 
        let 
          \p 1 = (Text.north west),
          \p 2 = (Text.north east),
          \p 3 = (Text.south east),
          \p 4 = (Text.south west),
          \p 6 = (Title.east),
        in
          (\x 6, \y 1) -- (\p 2) -- (\p 3) -- (\p 4) -- (\x 1,  \y 1 - 2ex);

        \draw[black!20, line width=0.4pt, rounded corners=2ex] 
        let 
          \p 1 = (Text.north west),
          \p 5 = (Title.west),
        in
          (\x 1,  \y 1 - 2ex)arc[start angle = 180, end angle = {acos((\x 5 - (\x 1 + 2ex))/2ex)}, radius = 2ex];

      \end{tikzpicture}
    \end{center}%
  }

\newenvironment{defproblemx}[1]{%
  \noindent \ignorespaces
  \parindent =0pt
  \vspace *{-1.5em}
  \begin{GrayBox}{\textsc{#1}}%
    \begin{tabular}{@{}>{\itshape}p{1cm}@{\hspace{1em}}p{\dimexpr \linewidth -1cm-1em\relax}@{}}%
}{%
    \end{tabular}%
  \end{GrayBox}%
  \ignorespacesafterend
}

\DeclarePairedDelimiter{\paren}{(}{)}
\DeclarePairedDelimiter{\set}{\lbrace}{\rbrace}
\DeclarePairedDelimiter{\angles}{\langle}{\rangle}
\DeclarePairedDelimiter{\abs}{\lvert}{\rvert}
\DeclarePairedDelimiter{\norm}{\lVert}{\rVert}
\DeclarePairedDelimiter{\card}{\lvert}{\rvert}
\DeclarePairedDelimiter{\ceil}{\lceil}{\rceil}
\DeclarePairedDelimiter{\floor}{\lfloor}{\rfloor}
\newcommand{\vect}[1]{\boldsymbol{\mathbf{#1}}}

\newcommand{\bigO}{\mathcal{O}}

\renewcommand{\poly}{\mathrm{poly}}

\newcommand{\opt}{\mathrm{OPT}}
\newcommand{\cost}{\mathrm{cost}}
\newcommand{\sel}{\mathrm{sel}}
\newcommand{\adj}{\mathrm{adj}}
\newcommand{\bal}{\mathrm{bal}}

\let\primitiveSpan\span
\renewcommand{\span}{\mathrm{span}}
\makeatletter
\patchcmd{\align@}{\span}{\primitiveSpan}{}{\errmessage{Cannot preserve span in align}}
\patchcmd{\measure@}{\span}{\primitiveSpan}{}{\errmessage{Cannot preserve span in measure}}
\patchcmd{\gather@}{\span}{\primitiveSpan}{}{\errmessage{Cannot preserve span in gather}}
\patchcmd{\sp@n}{\span}{\primitiveSpan}{}{\errmessage{Cannot preserve span in multispan}}
\makeatother
\newcommand{\kmeans}{\textnormal{\textsc{Euclidean $k$-means}}\xspace}
\newcommand{\kcenter}{\textnormal{\textsc{Euclidean $k$-center}}\xspace}
\newcommand{\planarkmeans}{\textnormal{\textsc{Planar Euclidean $k$-means}}\xspace}
\newcommand{\mcclique}{\textnormal{\textsc{Multicolored Clique}}\xspace}
\newcommand{\kclique}{\textnormal{\textsc{$k$-Clique}}\xspace}

\setlist{topsep=5pt,itemsep=3pt,parsep=0pt}
\setlist[enumerate,1]{label=(\arabic*),ref=\arabic*}

\newcommand{\ksh}{k^{\mathrm{sh}}}
\newcommand{\kpriv}{k^{\mathrm{priv}}}

\title{Exact Euclidean $k$-Means: Faster in the Plane, Hard Beyond It}
\author{
  Tian Bai\thanks{Funded by the European Union, GA{\small \#}101126560; Bergen research and training program for future AI leaders across the disciplines, LEAD AI and by the Trond Mohn forskningsstiftelse (grant no. TMS2023TMT01). University of Bergen, Norway. Email: \texttt{tian.bai@uib.no}.}
\and
Fedor Fomin\thanks{Supported by the European Research Council (ERC) under the European Union's Horizon 2020 research and innovation programme (NewPC grant agreement No.  101199930).
University of Bergen, Norway. Email: \texttt{fedor.fomin@uib.no}.}
\and
Xiaoyang Xu\thanks{University of California, Santa Barbara, USA. Email: \texttt{xiaoyangxu@ucsb.edu}. Supported by NSF Grant CCF-2505099.}
}
\date{}

\begin{document}

\maketitle

\begin{abstract}
  \kmeans is a fundamental problem in data analysis, with extensive practical use and a rich theory of approximation algorithms, parameterized algorithms, and coresets.
  Given $n$ points in $\mathbb{R}^{d}$ and an integer $k$, the task is to choose $k$ centers anywhere in $\mathbb{R}^{d}$ to minimize the sum of squared distances from the points to their nearest centers.
  Despite decades of algorithmic progress, the complexity of exact computation has remained poorly understood.
  In fixed dimension, the benchmark is still the algorithm of Inaba, Katoh, and Imai from 1994, which uses $\bigO\paren{n^{kd+1}}$ arithmetic operations.
  Whether its linear dependence on $kd$ in the exponent is necessary has been raised repeatedly in the literature.

  We take a first step toward resolving this long-standing question.
  Our message is simple: in the plane, the Inaba--Katoh--Imai algorithm is not optimal; in every fixed dimension at least three, it most likely is, up to constant factors in the exponent.
  More precisely, we obtain the following results.
  \begin{itemize}
    \item
    A deterministic exact algorithm running in $n^{\bigO\paren{k/(\log k)^{2/3}}}$ time in the real-RAM model for \planarkmeans.
    For rational inputs of total binary encoding length $L$, its bit complexity is $n^{\bigO\paren{k/(\log k)^{2/3}}}L^{\bigO(1)}$.
    Thus the exponent is sublinear in the number of centers.

    \item
    For every fixed dimension $d\ge 3$, the decision version of \kmeans is $\W[1]$-hard parameterized by $k$.

    \item
    For every fixed number of centers $k\ge 2$, the decision version of \kmeans is $\W[1]$-hard parameterized by $d$.

    \item
    A quantitative reduction showing that an improvement over the linear $kd$ exponent would transfer to \mcclique.
    In particular, an exact algorithm running in $f(k,d)n^{o(kd)}L^{\bigO(1)}$ time throughout $k\ge 2$, $d\ge 3$, for any computable function $f(\cdot)$, would yield a $g(q)N^{o(q)}$-time algorithm for \mcclique on $N$ vertices with $q$ color classes, for some computable function $g(\cdot)$.
  \end{itemize}
  The key algorithmic contribution is a compact representation of clusters shared across separator regions that avoids guessing their centers.
  For the lower bounds, the key technical contribution is a family of geometric selectors that encode choices from several color classes using only two centers.
  
\end{abstract}
\pagenumbering{gobble}
\newpage
\tableofcontents
\pagenumbering{arabic}

% INTRODUCTION
% !TeX root = ../main.tex

\section{Introduction}
\label{sec:introduction}

\kmeans{} is one of the fundamental optimization problems in data analysis.
Its applications range from vector quantization~\cite{Lloyd} and large-scale
clustering~\cite{Sculley10} to learning visual
representations~\cite{CNL11}.
Given $n$ points $X \subseteq \mathbb{R}^{d}$ and an integer $k$, the task is
to choose centers
$\vect{\mu}_{1},\vect{\mu}_{2},\ldots,\vect{\mu}_{k} \in \mathbb{R}^{d}$ minimizing
\[
  \sum_{\vect{x} \in X} \min_{i \in [k]} \|\vect{x}-\vect{\mu}_{i}\|^{2}.
\]
We study the continuous problem: the centers may be placed anywhere in
$\mathbb{R}^{d}$.
Throughout the paper, \kmeans{} refers to this problem, and \planarkmeans{} to its restriction to $d=2$.

A substantial algorithmic theory has developed around this objective.
It includes approximation algorithms~\cite{CKM19}, parameterized approximation schemes~\cite{KSS10,FMS07}, studies of parameterized complexity~\cite{FGS21}, and compression through coresets~\cite{HPM04,CSS21}.
The problem has also been studied in the online~\cite{CGKR21}, streaming~\cite{CWZ23}, fully dynamic~\cite{HK20}, and distributed~\cite{BEL13} settings, as well as under differential privacy~\cite{GKM20}, fairness constraints~\cite{BCFN19}, and explainability requirements~\cite{MDRF20}.
Even the running time of Lloyd's practical heuristic has been the subject of a polynomial smoothed analysis~\cite{AMR11}.
Despite this extensive study, the exact complexity of \kmeans{} remains poorly understood.

The reference point is the algorithm of Inaba, Katoh, and Imai, introduced in~\cite{IKI94}; see also the journal version~\cite{IKI}.
Its running-time bound is $\bigO\paren{n^{kd+1}}$.
This bound counts arithmetic operations; our bit-complexity bounds explicitly account for the binary input length.
Thus the problem is polynomial-time solvable when both $k$ and $d$ are fixed, but the exponent grows linearly with their product.
Although the problem is $\NP$-hard even in the plane~\cite{Mahajan} and for $k=2$ when the dimension is part of the input~\cite{Aloise}, these results do not determine whether the linear dependence on $kd$ in the exponent is necessary.
For over three decades, the algorithm has remained the benchmark for exact \kmeans{} in fixed dimension $d \ge 2$.

The gap between this upper bound and the known hardness results has been highlighted repeatedly.
In their work on $\NP$-hardness, Mahajan, Nimbhorkar, and Varadarajan~\cite{Mahajan} asked how the complexity of planar \kmeans{} depends on $k$, noting that the Inaba-Katoh-Imai algorithm runs in quasi-polynomial time when $k=\bigO\paren{\log n}$.
Cohen-Addad, de Mesmay, Rotenberg, and Roytman~\cite{CdMRR18} raised the related question of whether the $n^{\bigO(k)}$ running time for exact clustering could be improved in low dimensions.
For unrestricted centers, Fomin, Golovach, and Simonov~\cite{FGS21} described fixed-parameter tractability with respect to $k+d$ as a long-standing open question.
More recently, Bentert et al.~\cite{BFGSSU26} noted that even fixed-parameter tractability of planar \kmeans{} with respect to $k$ remained unresolved.

The dependence on $k$ in the exponent was explicitly addressed  by Karthik~C.~S.\ at the 2024 workshop on
\emph{Frontiers of Geometric Algorithms}: does the Exponential Time
Hypothesis (ETH)~\cite{IPZ} rule out an $n^{o(k)}$-time algorithm
for continuous \kmeans{} in some fixed
dimension~\cite[Problem~1.2.2]{KKS24open}?
This brings us to the central question motivating our work.

\begin{center}
  \begingroup
  \setlength{\fboxsep}{9pt}
  \fbox{%
    \begin{minipage}{\dimexpr\linewidth-2\fboxsep-2\fboxrule\relax}
      \centering
      \textbf{Is the algorithm of Inaba, Katoh, and Imai optimal?}

      \smallskip
      For a fixed dimension $d \ge 2$, can \kmeans{} be solved exactly
      with an exponent of $n$ that is sublinear in $k$?
    \end{minipage}%
  }
  \endgroup
\end{center}

The main message of this paper is simple: for $d=2$, the Inaba--Katoh--Imai algorithm is not optimal.
For every fixed $d\ge 3$, it most likely is!

%We show that the answer changes between dimensions two and three.
%%In the plane, the exponent can be made sublinear in $k$.
%%In dimension at least three, we prove a uniform  lower bound
%%
%%\footnote{A few days back, we would write ETH lower bound.}
% 
%  requiring an exponent proportional to $kd$, even when the running time may include
%%an arbitrary computable factor depending only on $k$ and $d$ and a fixed
%%polynomial factor in the binary input length.
%%For each fixed degree of that polynomial factor, the lower bound applies
%%to all sufficiently large products $kd$.
%%In particular, the classical algorithm of Inaba, Katoh, and Imai  is optimal up to constant factors
%%in the exponent in every fixed dimension at least three.

% Preamble: load thm-restate and declare the theorem environment if needed.
% \usepackage{amsthm,thm-restate}
% \newtheorem{theorem}{Theorem}

\subsection{Our results}
\label{sec:our-results}

Our results distinguish the planar version of \kmeans{} from every fixed dimension at least three.
In the plane, we give an exact algorithm whose exponent is sublinear in the number of centers.
Such an improvement is impossible in higher fixed dimensions even with an arbitrary multiplicative factor depending only on the number of centers, unless \kclique with $N$ vertices and $q$ colors admits a $g(q)N^{o(q)}$-time algorithm for some computable function $g(\cdot)$.
Throughout, we consider the continuous version of the problem (i.e., centers are unrestricted so they may lie anywhere in $\mathbb{R}^{d}$).
For rational inputs, we use the bit-RAM model and write $L$ for the total binary input length, including the threshold for decision instances; otherwise, for arbitrary real inputs, we use the real-RAM model.

% \paragraph{A sublinear exponent in the plane.}

\begin{restatable}{theorem}{planaralgorithm} \label{thm: sub n^k}\label{thm:main}
  \planarkmeans can be solved exactly by a deterministic algorithm in time $n^{\bigO(k/(\log k)^{2/3})}$ in the real-RAM model; for rational inputs of total binary encoding length $L$, the algorithm runs in time $n^{\bigO(k/(\log k)^{2/3})}L^{\bigO(1)}$ in the bit-RAM model.
  In both models, the algorithm returns an optimal partition and its cluster means.
\end{restatable}

\paragraph{Linear exponents in higher dimensions.}

We obtain several lower bounds.
We first show that, unless $\FPT=\W[1]$, \kmeans is not fixed-parameter tractable parameterized by $k$ in any fixed dimension
$d\ge 3$.
Our second theorem complements this result by proving that \kmeans is not fixed-parameter tractable parameterized by $d$ in any fixed number of clusters $k\ge 2$.

\begin{restatable}{theorem}{fixeddimensionhardness}
  \label{thm:fixed-dimension-hardness}
  For every fixed integer $d\ge 3$, the decision version of \kmeans in $\mathbb{R}^{d}$ is $\W[1]$-hard parameterized by $k$.
  This claim holds even for sets of distinct integer points whose coordinate magnitudes are bounded by a fixed polynomial in $n$.
\end{restatable}

\begin{restatable}{theorem}{fixedcenterhardness}
  \label{thm:fixed-center-hardness}
  For every fixed integer $k\ge 2$, the decision version of \kmeans in $\mathbb{R}^{d}$ is $\W[1]$-hard parameterized by $d$.
  This claim holds even for sets of distinct integer points whose coordinate magnitudes are bounded by a fixed polynomial in $n$.
\end{restatable}

These results describe the dependence on each parameter separately.
Our main theorem controls their product uniformly, including parameter pairs in which both $k$ and $d$ grow.

When we began writing this manuscript, the natural way to formulate our quantitative lower bounds was under the Exponential Time Hypothesis (ETH).
In view of the recently announced refutation of ETH~\cite{OpenAI26ETH}, we prefer to state directly what our reduction guarantees: an exact algorithm for \kmeans with a given running time would yield an algorithm for \mcclique with a quantitatively related running time.

Recall that \mcclique takes as input a graph on $N$ vertices partitioned into $q$ color classes and asks whether it contains a clique with exactly one vertex from each class.
A standard quantitative hardness assumption is that this problem admits no $g(q)N^{o(q)}$-time algorithm for any computable function $g$~\cite[p.~27:5]{KM20}.
Although this assumption follows from ETH~\cite{CHKX}, a refutation of ETH does not, by itself, refute it.
In particular, the announced subexponential-time algorithm for fixed-width satisfiability does not by itself yield such an algorithm for \mcclique.

The following theorem states the quantitative implication established by our reduction, including its dependence on both $k$ and $d$, without imposing a hardness assumption.

\begin{restatable}[Product reduction]{theorem}{producthardness}
  \label{thm:product-lower-bound}
  There is an absolute constant $c\ge1$, such that for $k\ge2$ and $d\ge3$, if \kmeans can be solved in time
  \begin{equation*}
    f\paren{k,d}n^{\kappa kd}L^{\nu}
  \end{equation*}
  for $\kappa \ge 0$, $\kappa kd > \nu \geq 0$, and some computable function $f(\cdot)$, then \mcclique with $q \geq kd$ colors can be solved in time 
  \begin{equation*}
    g\paren{q}N^{c \kappa q}
  \end{equation*}
  for some computable function $g(\cdot)$.

  Moreover, the reduction produces only sets of distinct integer points whose coordinate magnitudes are bounded by a fixed polynomial in $n$, so it suffices that the assumed clustering algorithm handles inputs of this form.
  In particular, an exact algorithm for \kmeans running in time 
  \begin{equation*}
    f(k,d)n^{o(kd)}L^{\bigO(1)}
  \end{equation*}
  throughout the parameter range $k\ge 2$, $d\ge 3$ would yield an algorithm for \mcclique running in time
  \begin{equation*}
    g\paren{q}N^{o(q)},
  \end{equation*}
   for some computable function $g(\cdot)$.
\end{restatable}

Under the assumption that \mcclique admits no $g\paren{q}N^{o(q)}$-time algorithm for any computable function $g(\cdot)$, the theorem rules out an exact algorithm for \kmeans running in time $f\paren{k,d}n^{o(kd)}L^{\bigO(1)}$ for any computable function $f(\cdot)$.
Here, the little-o bound is uniform as $kd \to \infty$, and the theorem also rules out algorithms whose exponent of $n$ is $o(kd)$ along even a single sequence of parameter pairs with $kd\to\infty$.
The arbitrary factor $f(k,d)$ cannot compensate for a sublinear exponent in the product $kd$.
In particular, it rules out running times with exponents $\sqrt{kd}$, $kd/\log k$, $2^{k} + d$, and even $(\min\set{k,d})^{2}$.

\subsection{Related work}

\paragraph{Status of conditional lower bounds.}
Several works discussed below derived quantitative lower bounds under ETH or Gap-ETH.
On 26 October 2026, OpenAI announced a deterministic subexponential-time algorithm for fixed-width CNF satisfiability and exact
counting~\cite{OpenAI26ETH}.
At the time of writing, an independent examination is being organized by Impagliazzo, Paturi, and Williams~\cite{IPW26ETH}.
If the announced algorithm is correct, it refutes both ETH and the usual Gap-ETH assumption.
We therefore present the ETH- and Gap-ETH-based bounds below as historical conditional results.
The underlying reductions, and any $\NP$-hardness or $\W[1]$-hardness consequences they establish, remain valid.
 
\paragraph{Exact algorithms and discrete centers.}

In the discrete version, centers must be chosen from a prescribed finite set supplied with the input.
Cohen-Addad, de Mesmay, Rotenberg, and Roytman~\cite{CdMRR18} gave a parameter-preserving reduction from Partial Vertex Cover, establishing $\W[1]$-hardness with respect to $k$ already in dimension four.
Their reduction also yielded, under ETH, the exclusion of $f(k)n^{o(k)}$-time algorithms for every computable function $f(\cdot)$.
The $\W[1]$-hardness conclusion is independent of ETH.
They explicitly noted that their reduction does not establish hardness for unrestricted centers.
They also gave an exact planar algorithm running in $(n+m)^{\bigO(\sqrt{k})}$ time, where $m$ is the number of candidate centers.
This algorithm uses small separators in the Voronoi diagram of a hypothetical solution, following the approach of Marx and Pilipczuk~\cite{MarxPilipczuk} for planar facility-location problems.
The prescribed candidate set makes it possible to enumerate the centers that describe a separator.

A different line of work studies exact algorithms exponential in the number of input points, with no restriction on the dimension.
Fomin, Golovach, Inamdar, Purohit, and Saurabh~\cite{FGIPS} gave an $\bigO^{*}(1.89^{n})$-time algorithm for the discrete version in which
the candidate centers are the input points.
For unrestricted centers and $k=2$, Aman, Karthik~C.~S., and Punna~\cite{AKP} obtained an exact algorithm running in $1.7297^{n}\mathrm{poly}(n,d)$ time.
These results optimize the exponential dependence on $n$; we study the exponent of the polynomial dependence on $n$ in fixed dimension.

\paragraph{Discretization for bounded integer coordinates.}

A folklore centroid argument gives an exact discretization for bounded integer coordinates.
If $X\subseteq\mathbb{Z}^{d}\cap[-U,U]^{d}$ for an integer $U\ge 1$, a cluster mean has the form $s/t$, where $s\in\mathbb{Z}^{d}$,
$1\le t\le n$, and $|s_i|\le tU$ for every coordinate.
Enumerating these points gives at most $n(2nU+1)^d$ candidates containing an optimal set of centers.
For fixed $d$ and $U=n^{\bigO(1)}$, this yields a polynomial-time reduction to the discrete version.
For general binary-encoded integer coordinates, the enumeration is only pseudo-polynomial in $U$; clearing denominators of rational inputs
need not produce polynomially bounded coordinates.
For approximation in fixed dimension, Matou\v{s}ek~\cite{Mat00} constructed finite candidate sets that incur only a $(1+\varepsilon)$ loss, without requiring bounded integer coordinates.

\enlargethispage{\baselineskip}
\paragraph{Comparison with \kcenter.}

Regarding the maximum-distance objective, low-dimensional geometry permits a sublinear exponent in the number of centers.
Agarwal and Procopiuc~\cite{AP} gave an exact algorithm for \kcenter running in $n^{\bigO\paren{dk^{1-1/d}}}$ time.
For every fixed $d\ge 2$, Chitnis and Saurabh~\cite{CS22} derived, under ETH, the exclusion of $f(k)n^{o(k^{1-1/d})}$-time algorithms for the discrete version, for every computable function $f(\cdot)$.
Blank et al.~\cite{BBCKKLW26} obtained the corresponding ETH-conditional bound for the continuous version.
%These works established matching exponents conditionally on ETH; the upper bounds themselves are independent of that assumption.
Concerning the dependence on dimension, Cabello et al.~\cite{CGKMR11} proved $\W[1]$-hardness with respect to $d$ even for Euclidean $2$-center.
Their reduction also yielded an $n^{o(d)}$ exclusion under ETH \footnote{Each running-time lower bound for \kcenter relies on a classic hardness assumption implied by ETH, concerning either binary CSP on full $d$-dimensional grids~\cite{MarxSidiropoulos14} or \kclique~\cite{CGKMR11}.
Refuting ETH would not necessarily invalidate these lower bounds, which remain valid under the corresponding intermediate assumptions.}.

\paragraph{Approximation algorithms.}
Approximation schemes for Euclidean \kmeans{} have been developed under two complementary parameterizations.
Kumar, Sabharwal, and Sen~\cite{KSS10} gave a randomized $(1+\varepsilon)$-approximation algorithm running in $2^{(k/\varepsilon)^{\bigO(1)}} nd$ time.
This is a fixed-parameter approximation scheme in $k$ and $1/\varepsilon$, with linear dependence on the input size $nd$.
Feldman, Monemizadeh, and Sohler~\cite{FMS07} improved the dependence on these parameters using weak coresets.
When $d$ is fixed and $k$ is part of the input, Cohen-Addad, Klein, and Mathieu~\cite{CKM19} and, independently, Friggstad, Rezapour, and Salavatipour~\cite{FRS19} obtained PTASes based on local search.
Cohen-Addad, Feldmann, and Saulpic~\cite{CFS21} subsequently obtained approximation schemes for doubling metrics that, in Euclidean space, run in $f(d,\varepsilon)n\log^{\bigO(1)}n$ time.
Further improvements to the dependence on $\varepsilon$ in fixed Euclidean dimension were obtained by Cohen-Addad et al.~\cite{CKSS26low}, who also derived complementary lower bounds conditional on Gap-ETH.

When both $k$ and $d$ are unrestricted, polynomial-time algorithms achieve constant approximation factors.
Kanungo et al.~\cite{KMNPSW04} obtained a $(9+\varepsilon)$-approximation by local search.
Subsequent improvements include the $5.912$-approximation of Cohen-Addad, Esfandiari, Mirrokni, and Narayanan~\cite{CEMN22}
and the $(4+\varepsilon)$-approximation of Charikar et al.~\cite{CCGGLW26}.
A recent preprint of Anand et al.~\cite{ACCGGLSV26} further improves the ratio to $3+\ln 2+\varepsilon$.
On the hardness side, Awasthi, Charikar, Krishnaswamy, and Sinop~\cite{ACKS15} proved that, for some constant $\varepsilon>0$, a $(1+\varepsilon)$-approximation is $\NP$-hard when the dimension is part of the input.
The role of unrestricted centers has also been studied in general metrics: Cohen-Addad, Karthik~C.~S., and Lee~\cite{CKL21} proved $\NP$-hardness of $(4-\varepsilon)$-approximation for continuous $k$-means in high-dimensional $\ell_\infty$, even for $k=4$.

\paragraph{Coresets.}
An $\varepsilon$-coreset is a small weighted representation of the input that preserves the clustering cost, within a multiplicative factor of $1\pm\varepsilon$, simultaneously for every set of $k$ centers.
Har-Peled and Mazumdar~\cite{HPM04} gave early geometric constructions for Euclidean $k$-means and $k$-median.
Feldman and Langberg~\cite{FL11} developed a general framework based on sampling and uniform approximation, while Feldman, Schmidt, and
Sohler~\cite{FSS20} obtained summaries whose size is independent of both $n$ and $d$.
More recent constructions sharpen the dependence on $k$ and $\varepsilon$~\cite{CSS21,CLSSS22,HLW24}.
For example, Cohen-Addad et al.~\cite{CLSSS22} constructed Euclidean $k$-means coresets of size $\widetilde{\bigO} \paren{\min\set{k^{3/2}\varepsilon^{-2}, k\varepsilon^{-4}}}$, independently of $n$ and $d$; the tilde suppresses logarithmic factors
in $k/\varepsilon$.
Huang, Li, and Wu~\cite{HLW24} proved that $\Omega(k\varepsilon^{-4})$ points are necessary in sufficiently high dimension when $\varepsilon=\Omega(k^{-1/4})$, matching the second bound up to logarithmic factors in this regime.
These compression guarantees allow multiplicative error in the objective and do not, by themselves, preserve the exact optimum.

\paragraph{Bounds under XXH.}

Cohen-Addad et al.~\cite{CKSS26near} introduced the \emph{Exponential Time for Expanders Hypothesis} (XXH).
Informally, XXH postulates hardness for a gap version of partial vertex cover on regular graphs with strong small-set vertex expansion:
distinguishing whether some set of half the vertices covers almost all edges, or every such set leaves a constant fraction uncovered.
It excludes randomized algorithms running in time $2^{N^{1-\varepsilon}}$ for every fixed $\varepsilon>0$, where $N$ is the number of graph vertices.
Under XXH, they obtained nearly tight lower bounds for parameterized approximation of \kmeans, complementing the coreset-based algorithm of Feldman, Monemizadeh, and Sohler~\cite{FMS07}.
Using dimension reduction and coresets, they also derived lower bounds for exact algorithms.
Specifically, for every fixed $\varepsilon>0$, XXH rules out algorithms solving Euclidean $k$-means for all $k$ and $d$ in either of the
running times $n^{(k\sqrt{d})^{1-\varepsilon}}$ and $n^{d^{1-\varepsilon}}$; see~\cite[Corollary~1.3]{CKSS26near}.

The quantification over $k$ and $d$ in~\cite{CKSS26near} is essential.
Each statement excludes a single algorithm satisfying the indicated running-time bound throughout the joint parameter range; it does not establish that bound separately for every fixed dimension.
In particular, these results do \emph{not} exclude an exact $n^{\bigO(\sqrt{k})}$-time algorithm in the plane ($d=2$).
Thus \cite{CKSS26near}  does not establish an $f(k)n^{o(k)}$ lower bound in any fixed dimension, and its statement does not include arbitrary parameter-dependent prefactors $f(k,d)$.

XXH must be distinguished from ETH and Gap-ETH in light of the announced $d$-SAT algorithm.
It excludes $2^{N^{1-\varepsilon}}$-time algorithms for a particular gap problem on expanders, for every fixed $\varepsilon>0$.
The reported formalized $d$-SAT bound has the form
\begin{equation*}
  2^{\bigO_{d}\paren{N(\log\log N)^2/\sqrt{\log N}}}\mathrm{poly}(L),
\end{equation*}
where $N$ is the number of variables and $L$ is the input length~\cite{OpenAI26ETHLean}.
This is a subexponential upper bound, but the expression $N(\log\log N)^2/\sqrt{\log N}$ grows faster than $N^{1-\varepsilon}$ for every fixed $\varepsilon>0$.
Thus, the announced $d$-SAT bound does not by itself refute XXH, even assuming a linear-size encoding of the expander problem as $d$-SAT.
The results of~\cite{CKSS26near,CKSS26nearFull} should therefore retain their explicit XXH qualification.
The separate question of whether XXH is plausible in light of the new algorithm remains open.

\paragraph{Arrangements in geometric optimization.}

The algorithm of Inaba, Katoh, and Imai~\cite{IKI94} enumerates partitions induced by Voronoi diagrams. Some of our algorithmic ideas build on this approach. 
A different route to finite enumeration comes from the convex combinatorial optimization framework of Onn and Rothblum~\cite{OR04}.
Their zonotope method enumerates relevant vertices of projected partition polytopes and gives an $n^{\bigO(dk)}$ bound for unrestricted convex vector partitioning into $k$ parts in dimension $d$.
They also discuss balanced minimum-variance clustering as an application.
The underlying machinery for hyperplane arrangements was developed earlier by Edelsbrunner, O'Rourke, and Seidel~\cite{EOS86}, who showed
how to construct the arrangement of $N$ hyperplanes in $\mathbb{R}^{d}$ in $\bigO(N^{d})$ time for every fixed $d\ge 2$.

Polynomial comparisons require the more general machinery of real algebraic geometry.
Basu, Pollack, and Roy~\cite{BPR06} provide algorithms for sampling points realizing the sign conditions of polynomials on algebraic sets.
Simonov, Fomin, Golovach, and Panolan~\cite{SFGP19} used this machinery for PCA with outliers: comparisons of distances to a subspace determine
the possible outlier sets, reducing the problem to $n^{\bigO(d^{2})}$ ordinary PCA instances.
More recently, Bentert et al.~\cite{BFGSSU26} used sign-condition sampling over a space of affine subspaces to obtain an exact algorithm
for projective clustering running in $n^{\bigO \paren{\min\{dk(r+1),dk(d-r+1)\}}}$, where $r$ is the dimension of each fitted affine subspace.
For $r=0$, this recovers an $n^{\bigO(dk)}$ bound for $k$-means.
These approaches share a general principle: enumerate the finitely many assignments induced by geometric parameters, then optimize for each assignment.

\section{Preliminaries}\label{sec:preliminaries}

% % The algorithm of this paper builds on the framework of Inaba, Katoh, and Imai~\cite{IKI94}: optimal clusterings are described by the Voronoi cells of their means, and the partitions of the input by Voronoi diagrams are few, because comparing distances becomes linear once the centers are lifted.
% % This section fixes the notation and states these classical facts, together with the parallel-axis theorem and Lloyd's two minimizations, on which they rest.

\paragraph{Points, means, and costs.}
Throughout, $X$ is a set of $n$ points in $\mathbb{R}^d$, and $k$ is an integer with $1\le k\le n$; for larger $k$, the clustering into single points is optimal.
The algorithm of this paper is for the plane, $d=2$.
Logarithms are binary, $\|\vect{x}\|$ is the Euclidean norm, and $\angles{\vect{x},\vect{y}}$ is the scalar product of vectors $\vect{x}$ and $\vect{y}$.
For a nonempty finite set $S$ of points, its \emph{mean} and its \emph{cost} are
    \begin{equation*}
    \bar{\vect{x}}(S)=\frac1{|S|}\sum_{\vect{x}\in S}\vect{x}
    \qquad\text{and}\qquad
    \cost(S)=\sum_{\vect{x}\in S}\|\vect{x}-\bar{\vect{x}}(S)\|^2,
\end{equation*}
and the empty set has cost zero.
For a point $\vect{y}$, the \emph{cost of $S$ at the center $\vect{y}$}, which measures every point of $S$ from $\vect{y}$, is $\cost(S;\vect{y})=\sum_{\vect{x}\in S}\|\vect{x}-\vect{y}\|^2$.

\paragraph{Clusterings.}
A \emph{clustering} of $X$ is a partition of $X$ into at most $k$ nonempty \emph{clusters}; its cost is the sum of the costs of its clusters, and an \emph{optimal clustering} is a clustering of minimum cost.
We write $\opt_{k}\paren{X}$ for the cost of an optimal clustering of $X$.
When every cluster $C$ of a clustering is given a center $\vect{y}_C$, the \emph{cost of the clustering at these centers} is the sum of the costs $\cost(C;\vect{y}_C)$.
\kmeans{} asks for an optimal clustering of a given set $X$ and the means of its clusters, and \planarkmeans{} is the case $d=2$.

\paragraph{The parallel-axis theorem.}
The parallel-axis theorem states that, for every nonempty finite set $S$ and every point $\vect{y}$,
\begin{equation}\label{eq:centroid}
\cost(S;\vect{y})=\cost(S)+|S|\cdot\|\bar{\vect{x}}(S)-\vect{y}\|^2.
\end{equation}
Indeed, writing $\vect{x}-\vect{y}=(\vect{x}-\bar{\vect{x}}(S))+(\bar{\vect{x}}(S)-\vect{y})$ and expanding the square leaves the cross products $2\angles{\bar{\vect{x}}(S)-\vect{y},\sum_{\vect{x}\in S}(\vect{x}-\bar{\vect{x}}(S))}$, which vanish~\cite[p.~335]{IKI94}.
So the mean of $S$ is its cheapest center, and the cost of a clustering at any centers is at least its cost, with equality when every center is the mean of its cluster.

\paragraph{Lloyd's two minimizations.}
Lloyd's method~\cite{Lloyd} alternates two minimizations of the cost of a clustering at centers.
For fixed centers, sending every point to a nearest center minimizes it over all clusterings; for fixed clusters, moving every center to the mean of its cluster minimizes it over all centers, by~\eqref{eq:centroid}, and turns it into the cost of the clustering.
Two consequences are used throughout.
First, the minimum cost of a clustering of $X$ is the minimum, over all sets of at most $k$ centers, of the sum of the squared distances of the points of $X$ from their nearest centers, which is the objective of the introduction; and the means of an optimal clustering are optimal centers.
Second, fixing centers loses nothing.
Fix the means of some clusters of an optimal clustering, or of all of them, as centers.
Attach some clusters of a clustering to these centers, at most one to each, and measure every attached cluster from its center and every other cluster from its own mean.
Over all clusterings and all such attachments, one that is cheapest when measured in this way is an optimal clustering: by~\eqref{eq:centroid}, its cost is at most its measured cost, and the optimal clustering, attached to its own means, has measured cost equal to the optimum.

\paragraph{Voronoi cells and optimal clusterings.}
For finitely many points, the \emph{Voronoi cell} of one of them is the set of points of $\mathbb{R}^d$ that are at least as close to it as to every other one, and the cells of all of them form the \emph{Voronoi diagram} of these points.
In an optimal clustering, every point is at least as close to the mean of its own cluster as to the means of the other clusters, because moving a point to a cluster with a strictly closer mean would lower the cost at the old means, and moving the centers to the new means would not raise it, by Lloyd's two minimizations.
That is, every cluster of an optimal clustering lies in the Voronoi cell of its mean in the Voronoi diagram of the means~\cite[Theorem~1]{IKI94}.

\paragraph{Planar separators.} 

Our work relies on planar separators. Our primary separator theorem is \cref{lem:weighted-division} by Aleksandrov, Djidjev, Guo, and Maheshwari~\cite{ADGM02}.
\begin{lemma}\label{lem:weighted-division}
    Let $H$ be a planar graph with nonnegative vertex weights $w(v)$, and let $\lambda\ge1$ be an integer.
    Then $H$ has a set $Z$ of vertices such that every component of $H-Z$ has at most $\lambda$ vertices and
    \begin{equation*}
        \sum_{v\in Z}w(v) \le 4\sqrt{\frac{2|V(H)|}{\lambda}\sum_{v\in V(H)}w(v)^2}.
    \end{equation*}
\end{lemma}

\paragraph{Models of computation.}\label{sec:model}\label{sec:common-implementation}
For real inputs, we count operations of the \emph{real RAM}, that is, arithmetic operations and comparisons of real numbers, with every input coordinate stored as one real number.
For rational inputs, we use the \emph{bit-RAM model}, a RAM whose operations take time polynomial in the bit lengths of their operands and register indices, and $L$ denotes the total binary input length.

\section{Technical Overview}

  \subsection{the algorithm for \planarkmeans{}}\label{sec:overview-simple}

We sketch the $n^{o(k)}$ algorithm of \cref{thm:main}.
Our starting point is the algorithm of Cohen-Addad, de Mesmay, Rotenberg, and Roytman~\cite[Section~7]{CdMRR18} for the case in which the centers must be chosen from $m$ given candidate centers: by the method of Marx and Pilipczuk~\cite{MarxPilipczuk}, it finds an optimal solution in time $(n+m)^{\bigO(\sqrt k)}$.
It guesses the candidate centers of the $\bigO(\sqrt k)$ cells along a balanced separator of the Voronoi diagram of an optimal solution, which also determines how the separator divides the input, and recurses on the two sides.
In \planarkmeans{}, the centers are the means of the unknown clusters.
A Voronoi cell is the intersection of fewer than $k$ halfplanes, and the points of $X$ in a halfplane form one of only $n^{\bigO(1)}$ sets, so the means of the sets of points of $X$ in intersections of fewer than $k$ halfplanes give $n^{\bigO(k)}$ candidate centers.
Guessing $\bigO(\sqrt k)$ of them takes $n^{\bigO(k^{3/2})}$ operations, more than the $n^{\bigO(k)}$ operations of the algorithm of Inaba, Katoh, and Imai~\cite{IKI94}.
The obstacle is the cells with many sides: if every cell had $\bigO(1)$ sides, there would be only $n^{\bigO(1)}$ candidate centers.

In our algorithm, instead of centers, we guess the parts into which a separator divides $X$.
A part is the set of points of $X$ in a region of the plane, and it can be guessed among $n^{\bigO(1)}$ possibilities for every side of the region's boundary, however many cells the region contains.
A part need not consist of whole clusters: a cell with many sides can be cut so that its points lie in different parts, and its cluster is then \emph{shared} by these parts.
In \cref{fig:decomposition}(a), part~1 contains twelve cells and six triangles cut from the purple and the teal cell, yet its region meets the gray separator along only six sides.
The purple and the teal cluster are each shared by parts~1 and~2 and by two gray triangles.
Few cells have many sides, so there are few shared clusters, and once their centers are fixed, whatever they are, the parts no longer interact.

\Cref{sec:overview-parts} constructs the parts and the candidates that describe them.
Two ideas then give the $n^{o(k)}$ algorithm.
First, once the centers of the shared clusters are fixed, the costs separate over the parts, and planarity lets the parts be merged into few groups (\cref{sec:overview-planarity}).
Second, the threshold that decides which cells are cut is chosen by averaging (\cref{sec:overview-averaging}).
\Cref{sec:simple} gives the complete proof.

\subsubsection{Guessing the parts}\label{sec:overview-parts}

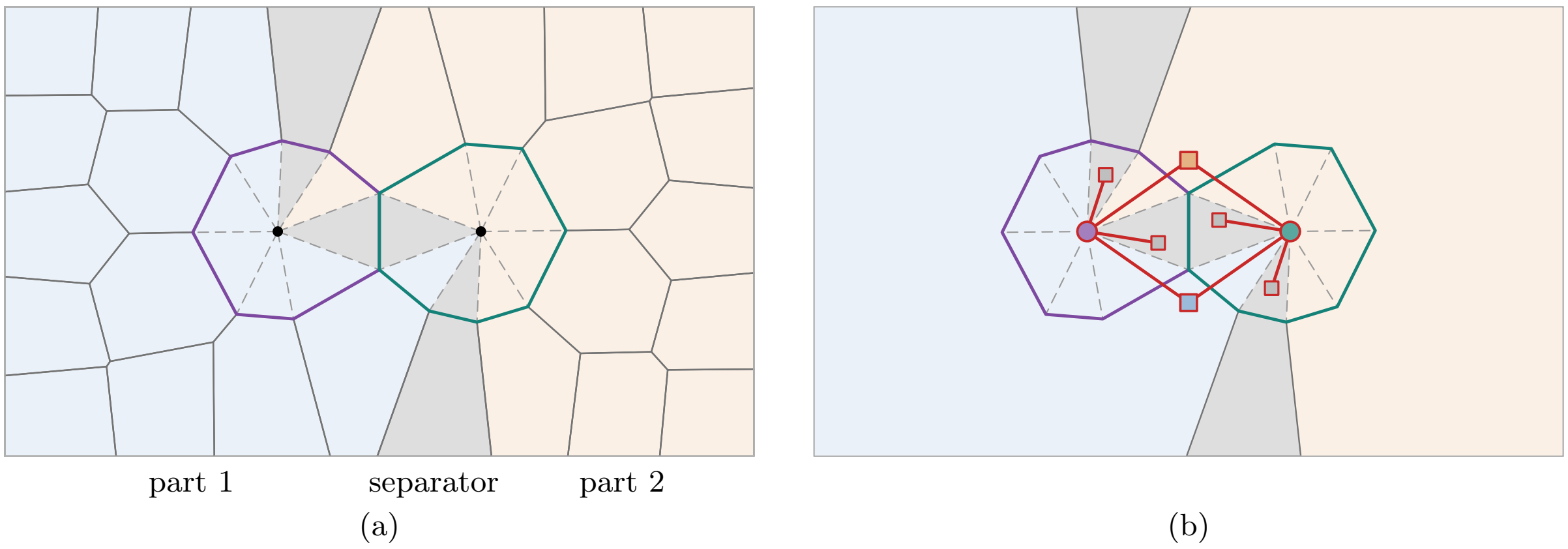
\begin{figure}[tb]
\centering
\begingroup
\definecolor{decompositionBlue}{RGB}{35,105,175}
\definecolor{decompositionOrange}{RGB}{205,115,30}
\definecolor{decompositionPurple}{RGB}{124,72,160}
\definecolor{decompositionTeal}{RGB}{20,130,120}
\definecolor{decompositionRed}{RGB}{200,40,40}
\begin{tikzpicture}[x=0.76cm,y=0.76cm,font=\footnotesize,line cap=round,line join=round]
  % (a) The Voronoi cells, clipped to the frame, of the means of an optimal clustering (computed; the means
  % come from Lloyd's iteration on a density that is sparse in two disks around the purple and the teal mean,
  % so every other mean is the centroid of its cell under that density). The purple and the teal cell have
  % eight sides, every other cell at most six; the two are cut by fans from their means (dots). Separator gray,
  % part 1 blue, part 2 orange.
  % (b) The same regions; the bipartite graph between the parts and the shared clusters (red), with straight
  % edges, each inside the region of its part and entering the mean through a fan triangle of that part; no
  % two edges cross (all computed).
  \begin{scope}[xshift=0.00cm]
    \fill[black!13] (-1.356,0.000)--(0.000,-0.511)--(0.000,0.511)--cycle (-1.356,0.000)--(-0.667,1.061)--(-1.302,1.210)--cycle (1.356,-0.000)--(0.000,0.511)--(0.000,-0.511)--cycle (1.356,-0.000)--(0.666,-1.061)--(1.303,-1.210)--cycle (-0.028,-3.000)--(1.497,-3.000)--(1.303,-1.210)--(0.666,-1.061)--cycle (0.029,3.000)--(-1.498,3.000)--(-1.302,1.210)--(-0.667,1.061)--cycle;
    \fill[decompositionBlue!9] (-1.356,0.000)--(-1.302,1.210)--(-1.986,1.003)--cycle (-1.356,0.000)--(-1.986,1.003)--(-2.490,-0.011)--cycle (-1.356,0.000)--(-2.490,-0.011)--(-1.906,-1.106)--cycle (-1.356,0.000)--(-1.906,-1.106)--(-1.146,-1.167)--cycle (-1.356,0.000)--(-1.146,-1.167)--(0.000,-0.511)--cycle (1.356,-0.000)--(0.000,-0.511)--(0.666,-1.061)--cycle (-3.640,1.607)--(-3.842,1.825)--(-5.000,1.814)--(-5.000,0.530)--(-3.889,0.629)--cycle (-2.515,3.000)--(-3.753,3.000)--(-3.842,1.825)--(-3.640,1.607)--(-2.685,1.626)--cycle (-2.203,-3.000)--(-0.656,-3.000)--(-1.146,-1.167)--(-1.906,-1.106)--(-2.217,-1.476)--cycle (-3.594,-1.733)--(-3.869,-0.697)--(-5.000,-0.603)--(-5.000,-1.923)--(-3.641,-1.803)--cycle (-3.753,3.000)--(-5.000,3.000)--(-5.000,1.814)--(-3.842,1.825)--cycle (-2.217,-1.476)--(-1.906,-1.106)--(-2.490,-0.011)--(-3.340,-0.027)--(-3.869,-0.697)--(-3.594,-1.733)--cycle (-2.490,-0.011)--(-1.986,1.003)--(-2.685,1.626)--(-3.640,1.607)--(-3.889,0.629)--(-3.340,-0.027)--cycle (-5.000,-3.000)--(-3.514,-3.000)--(-3.641,-1.803)--(-5.000,-1.923)--cycle (-3.889,0.629)--(-5.000,0.530)--(-5.000,-0.603)--(-3.869,-0.697)--(-3.340,-0.027)--cycle (-3.514,-3.000)--(-2.203,-3.000)--(-2.217,-1.476)--(-3.594,-1.733)--(-3.641,-1.803)--cycle (-0.656,-3.000)--(-0.028,-3.000)--(0.666,-1.061)--(-0.000,-0.511)--(-1.146,-1.167)--cycle (-1.498,3.000)--(-2.515,3.000)--(-2.685,1.626)--(-1.986,1.003)--(-1.302,1.210)--cycle;
    \fill[decompositionOrange!11] (-1.356,0.000)--(0.000,0.511)--(-0.667,1.061)--cycle (1.356,-0.000)--(1.905,1.106)--(1.147,1.167)--cycle (1.356,-0.000)--(1.147,1.167)--(0.000,0.511)--cycle (1.356,-0.000)--(1.303,-1.210)--(1.984,-1.004)--cycle (1.356,-0.000)--(1.984,-1.004)--(2.491,0.013)--cycle (1.356,-0.000)--(2.491,0.013)--(1.905,1.106)--cycle (3.743,-3.000)--(5.000,-3.000)--(5.000,-1.837)--(3.849,-1.847)--cycle (5.000,1.914)--(5.000,3.000)--(3.517,3.000)--(3.639,1.788)--cycle (5.000,0.581)--(5.000,1.914)--(3.639,1.788)--(3.605,1.739)--(3.867,0.683)--cycle (1.497,-3.000)--(2.516,-3.000)--(2.684,-1.627)--(1.984,-1.004)--(1.303,-1.210)--cycle (3.517,3.000)--(2.201,3.000)--(2.218,1.479)--(3.605,1.739)--(3.639,1.788)--cycle (5.000,-1.837)--(5.000,-0.552)--(3.895,-0.653)--(3.631,-1.606)--(3.849,-1.847)--cycle (0.655,3.000)--(0.029,3.000)--(-0.667,1.061)--(-0.000,0.511)--(1.147,1.167)--cycle (3.631,-1.606)--(3.895,-0.653)--(3.335,0.028)--(2.491,0.013)--(1.984,-1.004)--(2.684,-1.627)--cycle (2.516,-3.000)--(3.743,-3.000)--(3.849,-1.847)--(3.631,-1.606)--(2.684,-1.627)--cycle (5.000,-0.552)--(5.000,0.581)--(3.867,0.683)--(3.335,0.028)--(3.895,-0.653)--cycle (2.201,3.000)--(0.655,3.000)--(1.147,1.167)--(1.905,1.106)--(2.218,1.479)--cycle (1.905,1.106)--(2.491,0.013)--(3.335,0.028)--(3.867,0.683)--(3.605,1.739)--(2.218,1.479)--cycle;
    \draw[black!55,line width=.45pt] (-3.640,1.607)--(-3.842,1.825)--(-5.000,1.814)--(-5.000,0.530)--(-3.889,0.629)--cycle;
    \draw[black!55,line width=.45pt] (-2.515,3.000)--(-3.753,3.000)--(-3.842,1.825)--(-3.640,1.607)--(-2.685,1.626)--cycle;
    \draw[black!55,line width=.45pt] (3.743,-3.000)--(5.000,-3.000)--(5.000,-1.837)--(3.849,-1.847)--cycle;
    \draw[black!55,line width=.45pt] (5.000,1.914)--(5.000,3.000)--(3.517,3.000)--(3.639,1.788)--cycle;
    \draw[black!55,line width=.45pt] (-2.203,-3.000)--(-0.656,-3.000)--(-1.146,-1.167)--(-1.906,-1.106)--(-2.217,-1.476)--cycle;
    \draw[black!55,line width=.45pt] (-3.594,-1.733)--(-3.869,-0.697)--(-5.000,-0.603)--(-5.000,-1.923)--(-3.641,-1.803)--cycle;
    \draw[black!55,line width=.45pt] (-3.753,3.000)--(-5.000,3.000)--(-5.000,1.814)--(-3.842,1.825)--cycle;
    \draw[black!55,line width=.45pt] (-2.217,-1.476)--(-1.906,-1.106)--(-2.490,-0.011)--(-3.340,-0.027)--(-3.869,-0.697)--(-3.594,-1.733)--cycle;
    \draw[black!55,line width=.45pt] (5.000,0.581)--(5.000,1.914)--(3.639,1.788)--(3.605,1.739)--(3.867,0.683)--cycle;
    \draw[black!55,line width=.45pt] (1.497,-3.000)--(2.516,-3.000)--(2.684,-1.627)--(1.984,-1.004)--(1.303,-1.210)--cycle;
    \draw[black!55,line width=.45pt] (3.517,3.000)--(2.201,3.000)--(2.218,1.479)--(3.605,1.739)--(3.639,1.788)--cycle;
    \draw[black!55,line width=.45pt] (-2.490,-0.011)--(-1.986,1.003)--(-2.685,1.626)--(-3.640,1.607)--(-3.889,0.629)--(-3.340,-0.027)--cycle;
    \draw[black!55,line width=.45pt] (5.000,-1.837)--(5.000,-0.552)--(3.895,-0.653)--(3.631,-1.606)--(3.849,-1.847)--cycle;
    \draw[black!55,line width=.45pt] (0.655,3.000)--(0.029,3.000)--(-0.667,1.061)--(-0.000,0.511)--(1.147,1.167)--cycle;
    \draw[black!55,line width=.45pt] (-5.000,-3.000)--(-3.514,-3.000)--(-3.641,-1.803)--(-5.000,-1.923)--cycle;
    \draw[black!55,line width=.45pt] (-3.889,0.629)--(-5.000,0.530)--(-5.000,-0.603)--(-3.869,-0.697)--(-3.340,-0.027)--cycle;
    \draw[black!55,line width=.45pt] (-0.028,-3.000)--(1.497,-3.000)--(1.303,-1.210)--(0.666,-1.061)--cycle;
    \draw[black!55,line width=.45pt] (3.631,-1.606)--(3.895,-0.653)--(3.335,0.028)--(2.491,0.013)--(1.984,-1.004)--(2.684,-1.627)--cycle;
    \draw[black!55,line width=.45pt] (-3.514,-3.000)--(-2.203,-3.000)--(-2.217,-1.476)--(-3.594,-1.733)--(-3.641,-1.803)--cycle;
    \draw[black!55,line width=.45pt] (-0.656,-3.000)--(-0.028,-3.000)--(0.666,-1.061)--(-0.000,-0.511)--(-1.146,-1.167)--cycle;
    \draw[black!55,line width=.45pt] (0.029,3.000)--(-1.498,3.000)--(-1.302,1.210)--(-0.667,1.061)--cycle;
    \draw[black!55,line width=.45pt] (2.516,-3.000)--(3.743,-3.000)--(3.849,-1.847)--(3.631,-1.606)--(2.684,-1.627)--cycle;
    \draw[black!55,line width=.45pt] (5.000,-0.552)--(5.000,0.581)--(3.867,0.683)--(3.335,0.028)--(3.895,-0.653)--cycle;
    \draw[black!55,line width=.45pt] (-1.498,3.000)--(-2.515,3.000)--(-2.685,1.626)--(-1.986,1.003)--(-1.302,1.210)--cycle;
    \draw[black!55,line width=.45pt] (2.201,3.000)--(0.655,3.000)--(1.147,1.167)--(1.905,1.106)--(2.218,1.479)--cycle;
    \draw[black!55,line width=.45pt] (1.905,1.106)--(2.491,0.013)--(3.335,0.028)--(3.867,0.683)--(3.605,1.739)--(2.218,1.479)--cycle;
    \draw[black!40,line width=.4pt,densely dashed] (-1.356,0.000)--(0.000,-0.511);
    \draw[black!40,line width=.4pt,densely dashed] (-1.356,0.000)--(0.000,0.511);
    \draw[black!40,line width=.4pt,densely dashed] (-1.356,0.000)--(-0.667,1.061);
    \draw[black!40,line width=.4pt,densely dashed] (-1.356,0.000)--(-1.302,1.210);
    \draw[black!40,line width=.4pt,densely dashed] (-1.356,0.000)--(-1.986,1.003);
    \draw[black!40,line width=.4pt,densely dashed] (-1.356,0.000)--(-2.490,-0.011);
    \draw[black!40,line width=.4pt,densely dashed] (-1.356,0.000)--(-1.906,-1.106);
    \draw[black!40,line width=.4pt,densely dashed] (-1.356,0.000)--(-1.146,-1.167);
    \draw[decompositionPurple,line width=.9pt] (0.000,-0.511)--(0.000,0.511)--(-0.667,1.061)--(-1.302,1.210)--(-1.986,1.003)--(-2.490,-0.011)--(-1.906,-1.106)--(-1.146,-1.167)--cycle;
    \draw[black!40,line width=.4pt,densely dashed] (1.356,-0.000)--(1.905,1.106);
    \draw[black!40,line width=.4pt,densely dashed] (1.356,-0.000)--(1.147,1.167);
    \draw[black!40,line width=.4pt,densely dashed] (1.356,-0.000)--(0.000,0.511);
    \draw[black!40,line width=.4pt,densely dashed] (1.356,-0.000)--(0.000,-0.511);
    \draw[black!40,line width=.4pt,densely dashed] (1.356,-0.000)--(0.666,-1.061);
    \draw[black!40,line width=.4pt,densely dashed] (1.356,-0.000)--(1.303,-1.210);
    \draw[black!40,line width=.4pt,densely dashed] (1.356,-0.000)--(1.984,-1.004);
    \draw[black!40,line width=.4pt,densely dashed] (1.356,-0.000)--(2.491,0.013);
    \draw[decompositionTeal,line width=.9pt] (1.905,1.106)--(1.147,1.167)--(0.000,0.511)--(0.000,-0.511)--(0.666,-1.061)--(1.303,-1.210)--(1.984,-1.004)--(2.491,0.013)--cycle;
    \draw[black!30,line width=.45pt] (-5,-3) rectangle (5,3);
    \foreach \p in {(-1.356,0.000),(1.356,-0.000)} \fill[black] \p circle (1.5pt);
    \node at (-2.51,-3.38) {part 1};
    \node at (0.73,-3.38) {separator};
    \node at (3.24,-3.38) {part 2};
    \node at (0,-3.95) {(a)};
  \end{scope}
  \begin{scope}[xshift=8.21cm]
    \fill[black!13] (-1.356,0.000)--(0.000,-0.511)--(0.000,0.511)--cycle (-1.356,0.000)--(-0.667,1.061)--(-1.302,1.210)--cycle (1.356,-0.000)--(0.000,0.511)--(0.000,-0.511)--cycle (1.356,-0.000)--(0.666,-1.061)--(1.303,-1.210)--cycle (-0.028,-3.000)--(1.497,-3.000)--(1.303,-1.210)--(0.666,-1.061)--cycle (0.029,3.000)--(-1.498,3.000)--(-1.302,1.210)--(-0.667,1.061)--cycle;
    \fill[decompositionBlue!9] (-1.356,0.000)--(-1.302,1.210)--(-1.986,1.003)--cycle (-1.356,0.000)--(-1.986,1.003)--(-2.490,-0.011)--cycle (-1.356,0.000)--(-2.490,-0.011)--(-1.906,-1.106)--cycle (-1.356,0.000)--(-1.906,-1.106)--(-1.146,-1.167)--cycle (-1.356,0.000)--(-1.146,-1.167)--(0.000,-0.511)--cycle (1.356,-0.000)--(0.000,-0.511)--(0.666,-1.061)--cycle (-3.640,1.607)--(-3.842,1.825)--(-5.000,1.814)--(-5.000,0.530)--(-3.889,0.629)--cycle (-2.515,3.000)--(-3.753,3.000)--(-3.842,1.825)--(-3.640,1.607)--(-2.685,1.626)--cycle (-2.203,-3.000)--(-0.656,-3.000)--(-1.146,-1.167)--(-1.906,-1.106)--(-2.217,-1.476)--cycle (-3.594,-1.733)--(-3.869,-0.697)--(-5.000,-0.603)--(-5.000,-1.923)--(-3.641,-1.803)--cycle (-3.753,3.000)--(-5.000,3.000)--(-5.000,1.814)--(-3.842,1.825)--cycle (-2.217,-1.476)--(-1.906,-1.106)--(-2.490,-0.011)--(-3.340,-0.027)--(-3.869,-0.697)--(-3.594,-1.733)--cycle (-2.490,-0.011)--(-1.986,1.003)--(-2.685,1.626)--(-3.640,1.607)--(-3.889,0.629)--(-3.340,-0.027)--cycle (-5.000,-3.000)--(-3.514,-3.000)--(-3.641,-1.803)--(-5.000,-1.923)--cycle (-3.889,0.629)--(-5.000,0.530)--(-5.000,-0.603)--(-3.869,-0.697)--(-3.340,-0.027)--cycle (-3.514,-3.000)--(-2.203,-3.000)--(-2.217,-1.476)--(-3.594,-1.733)--(-3.641,-1.803)--cycle (-0.656,-3.000)--(-0.028,-3.000)--(0.666,-1.061)--(-0.000,-0.511)--(-1.146,-1.167)--cycle (-1.498,3.000)--(-2.515,3.000)--(-2.685,1.626)--(-1.986,1.003)--(-1.302,1.210)--cycle;
    \fill[decompositionOrange!11] (-1.356,0.000)--(0.000,0.511)--(-0.667,1.061)--cycle (1.356,-0.000)--(1.905,1.106)--(1.147,1.167)--cycle (1.356,-0.000)--(1.147,1.167)--(0.000,0.511)--cycle (1.356,-0.000)--(1.303,-1.210)--(1.984,-1.004)--cycle (1.356,-0.000)--(1.984,-1.004)--(2.491,0.013)--cycle (1.356,-0.000)--(2.491,0.013)--(1.905,1.106)--cycle (3.743,-3.000)--(5.000,-3.000)--(5.000,-1.837)--(3.849,-1.847)--cycle (5.000,1.914)--(5.000,3.000)--(3.517,3.000)--(3.639,1.788)--cycle (5.000,0.581)--(5.000,1.914)--(3.639,1.788)--(3.605,1.739)--(3.867,0.683)--cycle (1.497,-3.000)--(2.516,-3.000)--(2.684,-1.627)--(1.984,-1.004)--(1.303,-1.210)--cycle (3.517,3.000)--(2.201,3.000)--(2.218,1.479)--(3.605,1.739)--(3.639,1.788)--cycle (5.000,-1.837)--(5.000,-0.552)--(3.895,-0.653)--(3.631,-1.606)--(3.849,-1.847)--cycle (0.655,3.000)--(0.029,3.000)--(-0.667,1.061)--(-0.000,0.511)--(1.147,1.167)--cycle (3.631,-1.606)--(3.895,-0.653)--(3.335,0.028)--(2.491,0.013)--(1.984,-1.004)--(2.684,-1.627)--cycle (2.516,-3.000)--(3.743,-3.000)--(3.849,-1.847)--(3.631,-1.606)--(2.684,-1.627)--cycle (5.000,-0.552)--(5.000,0.581)--(3.867,0.683)--(3.335,0.028)--(3.895,-0.653)--cycle (2.201,3.000)--(0.655,3.000)--(1.147,1.167)--(1.905,1.106)--(2.218,1.479)--cycle (1.905,1.106)--(2.491,0.013)--(3.335,0.028)--(3.867,0.683)--(3.605,1.739)--(2.218,1.479)--cycle;
    \draw[black!55,line width=.45pt] (0.029,3.000)--(-1.498,3.000)--(-1.302,1.210)--(-0.667,1.061)--cycle;
    \draw[black!55,line width=.45pt] (-0.028,-3.000)--(1.497,-3.000)--(1.303,-1.210)--(0.666,-1.061)--cycle;
    \draw[black!40,line width=.4pt,densely dashed] (-1.356,0.000)--(0.000,-0.511);
    \draw[black!40,line width=.4pt,densely dashed] (-1.356,0.000)--(0.000,0.511);
    \draw[black!40,line width=.4pt,densely dashed] (-1.356,0.000)--(-0.667,1.061);
    \draw[black!40,line width=.4pt,densely dashed] (-1.356,0.000)--(-1.302,1.210);
    \draw[black!40,line width=.4pt,densely dashed] (-1.356,0.000)--(-1.986,1.003);
    \draw[black!40,line width=.4pt,densely dashed] (-1.356,0.000)--(-2.490,-0.011);
    \draw[black!40,line width=.4pt,densely dashed] (-1.356,0.000)--(-1.906,-1.106);
    \draw[black!40,line width=.4pt,densely dashed] (-1.356,0.000)--(-1.146,-1.167);
    \draw[decompositionPurple,line width=.9pt] (0.000,-0.511)--(0.000,0.511)--(-0.667,1.061)--(-1.302,1.210)--(-1.986,1.003)--(-2.490,-0.011)--(-1.906,-1.106)--(-1.146,-1.167)--cycle;
    \draw[black!40,line width=.4pt,densely dashed] (1.356,-0.000)--(1.905,1.106);
    \draw[black!40,line width=.4pt,densely dashed] (1.356,-0.000)--(1.147,1.167);
    \draw[black!40,line width=.4pt,densely dashed] (1.356,-0.000)--(0.000,0.511);
    \draw[black!40,line width=.4pt,densely dashed] (1.356,-0.000)--(0.000,-0.511);
    \draw[black!40,line width=.4pt,densely dashed] (1.356,-0.000)--(0.666,-1.061);
    \draw[black!40,line width=.4pt,densely dashed] (1.356,-0.000)--(1.303,-1.210);
    \draw[black!40,line width=.4pt,densely dashed] (1.356,-0.000)--(1.984,-1.004);
    \draw[black!40,line width=.4pt,densely dashed] (1.356,-0.000)--(2.491,0.013);
    \draw[decompositionTeal,line width=.9pt] (1.905,1.106)--(1.147,1.167)--(0.000,0.511)--(0.000,-0.511)--(0.666,-1.061)--(1.303,-1.210)--(1.984,-1.004)--(2.491,0.013)--cycle;
    \draw[black!30,line width=.45pt] (-5,-3) rectangle (5,3);
    \draw[decompositionRed,line width=.9pt] (-0.000,-0.950)--(-1.356,0.000);
    \draw[decompositionRed,line width=.9pt] (-0.000,-0.950)--(1.356,-0.000);
    \draw[decompositionRed,line width=.9pt] (-0.000,0.950)--(-1.356,0.000);
    \draw[decompositionRed,line width=.9pt] (-0.000,0.950)--(1.356,-0.000);
    \draw[decompositionRed,line width=.9pt] (-1.108,0.757)--(-1.356,0.000);
    \draw[decompositionRed,line width=.9pt] (-0.407,-0.153)--(-1.356,0.000);
    \draw[decompositionRed,line width=.9pt] (0.407,0.153)--(1.356,-0.000);
    \draw[decompositionRed,line width=.9pt] (1.108,-0.757)--(1.356,-0.000);
    \node[draw=decompositionRed,fill=decompositionBlue!45,line width=.7pt,minimum size=4.8pt,inner sep=0pt] at (-0.000,-0.950) {};
    \node[draw=decompositionRed,fill=decompositionOrange!55,line width=.7pt,minimum size=4.8pt,inner sep=0pt] at (-0.000,0.950) {};
    \node[draw=decompositionRed,fill=black!25,line width=.6pt,minimum size=3.9pt,inner sep=0pt] at (-1.108,0.757) {};
    \node[draw=decompositionRed,fill=black!25,line width=.6pt,minimum size=3.9pt,inner sep=0pt] at (-0.407,-0.153) {};
    \node[draw=decompositionRed,fill=black!25,line width=.6pt,minimum size=3.9pt,inner sep=0pt] at (0.407,0.153) {};
    \node[draw=decompositionRed,fill=black!25,line width=.6pt,minimum size=3.9pt,inner sep=0pt] at (1.108,-0.757) {};
    \node[circle,draw=decompositionRed,fill=decompositionPurple!70,line width=.7pt,minimum size=5.6pt,inner sep=0pt] at (-1.356,0.000) {};
    \node[circle,draw=decompositionRed,fill=decompositionTeal!70,line width=.7pt,minimum size=5.6pt,inner sep=0pt] at (1.356,-0.000) {};
    \node at (0,-3.95) {(b)};
  \end{scope}
\end{tikzpicture}
\endgroup
\caption{(a) The Voronoi cells of an optimal clustering.
The cells of the purple and the teal cluster have many sides and are cut into fan triangles from their means (dots).
The separator (gray) consists of two cells and four fan triangles, each a part of its own, and the components on its two sides give parts~1 and~2.
Both parts contain fan triangles of both cut cells, so both may use both shared clusters, and \cref{sec:overview-planarity} merges them into one group.
(b) The bipartite graph between the parts (squares) and the shared clusters (circles), drawn in red without crossings: every shared cluster at its mean, a vertex in the region of every part that may use a shared cluster, and every edge through a fan triangle of its part.}
\label{fig:decomposition}
\end{figure}

The parts are cheap to guess if a separator with few sides divides the plane into their regions.
The construction starts from an optimal clustering and the Voronoi cells of its means, in which its clusters lie (\cref{sec:preliminaries}); for a cluster $C$, we write $\deg(C)$ for the number of sides of its cell.
The cells have $\bigO(k)$ sides in all.
If every cell had $\bigO(1)$ sides, the planar separator theorem, applied recursively as by Frederickson~\cite{Fre87}, would leave components of at most $\kpriv$ cells, for a bound $\kpriv$ chosen later (it will also bound the private clusters of a part), by removing cells with only $\bigO(k/\sqrt{\kpriv})$ sides in all.
Cells with many sides spoil this, so we fix a threshold $t$ and cut every cell with at least $t$ sides into \emph{fan triangles}, by the segments from a point inside the cell to its corners (\cref{fig:decomposition}(a)).
There are only $\bigO(k/t)$ such \emph{cut cells}; their clusters will be shared, and we write $\ksh$ for their number.
The other cells and the fan triangles are the \emph{tiles}.

The two sides of a separator may share clusters, so the algorithm does not recurse as Cohen-Addad et al.\ do.
Instead, it removes a set of \emph{separator tiles} that splits the other tiles, all at once, into components of at most $\kpriv$ tiles each, where tiles are connected through common sides.
Every component and every separator tile gives a \emph{part}, the set of points of $X$ in its tiles; these tiles form the \emph{region} of the part.
The cluster of a cell that is not cut is \emph{private} to the part whose region contains the cell, and the cluster of a cut cell is shared by the parts whose regions contain its fan triangles; these parts \emph{may use} it.
A weighted separator theorem~\cite{ADGM02}, with every tile weighted by its number of sides, gives separator tiles with
\begin{equation*}
  \bigO\paren[\bigg]{\sqrt{\frac{k}{\kpriv}\paren[\Big]{k+\sum_{C\text{private}}\deg(C)^2}}}
\end{equation*}
sides in all (\cref{lem:weighted-division}).
A part has at most $\kpriv$ private clusters, so a larger $\kpriv$ shortens the separator but gives the parts more private clusters; the bound $\kpriv$ is chosen together with the threshold (\cref{sec:overview-averaging}).

Each part is described by triangles: the regions are bounded by sides of separator tiles, so they can be triangulated with $\bigO(1)$ triangles for every such side, and the points of $X$ in a triangle, as in a halfplane, form one of only $n^{\bigO(1)}$ sets.
Note that this triangulation only describes the parts already formed, whereas the earlier fan triangulation cuts high-degree cells into tiles.
Just as Cohen-Addad et al.\ guess candidate centers, the algorithm guesses \emph{candidates} (\cref{def:candidate}), but a candidate describes all parts at once and contains no center.
Specifically, it consists of the following information:
\begin{itemize}
  \item the point sets of the triangles and their corresponding parts;
  \item the number of private clusters of each part; and
  \item the shared clusters that each part may use, as represented by the red graph in \cref{fig:decomposition}(b).
\end{itemize}
So, given bounds on $\ksh$ and on $\sum_{C\text{ private}}\deg(C)^2$, the algorithm lists
\begin{equation}\label{eq:overview-candidates}
  n^{\bigO\bigl(\ksh+\sqrt{(k/\kpriv)(k+\sum_{C\text{private}}\deg(C)^2)}\bigr)}
\end{equation}
candidates, one of which \emph{admits} an optimal clustering: the clustering sends every point to a private cluster of its part or to a shared cluster that the part may use (\cref{lem:geometric-candidates}).

The bipartite graph between the parts and the shared clusters, in which a part is adjacent to the shared clusters that it may use, is planar: it can be drawn with every shared cluster at the point from which its fan is drawn and every edge through a fan triangle of its part (\cref{fig:decomposition}(b)).
The merging of parts in \cref{sec:overview-planarity} rests on this.

\subsubsection{Costs that separate over the parts}\label{sec:overview-planarity}

Fix a candidate.
An \emph{assignment} of a part sends each of its points to one of its private clusters or to one of the shared clusters that it may use, and one assignment of every part forms a clustering.
A shared cluster couples the parts, because its cost is measured from the mean of all the points that it receives: in \cref{fig:decomposition}(a), the mean of the purple cluster depends on the points that parts~1 and~2 and two gray fan triangles send to it.
Measured from fixed centers instead, the cost is a sum over the parts, and by Lloyd's two minimizations, fixing the centers of the shared clusters at the means of an optimal clustering loses nothing (\cref{sec:preliminaries}).
So it suffices to keep, for every part, a \emph{representative set} of assignments, which contains a cheapest assignment for every choice of the centers of the shared clusters (\cref{def:representative,lem:lloyd}).

For every part, the method of Inaba, Katoh, and Imai applies with $\kpriv+\ksh$ centers: once the centers of the shared clusters are fixed, some cheapest assignment of the part is one of its $n^{\bigO(\kpriv+\ksh)}$ Voronoi partitions (\cref{sec:preliminaries}), although the part holds only some of the points of a shared cluster.
So every part has a representative set of $n^{\bigO(\kpriv+\ksh)}$ assignments (\cref{lem:part-table}), and if a candidate had only $\bigO(\ksh)$ parts, it would suffice to try one representative assignment of every part.

A candidate may have many more parts, but parts that use the same shared clusters into \emph{groups}, then Euler's formula suffices to bound the total number of groups by $O(k^{sh})$. 
In addition, further properties of Inaba, Katoh and Imai's algorithm bound a representative set of $n^{\bigO(\kpriv+\ksh)}$ can be enumerated for an entire group of clusters with the same shared center (\cref{lem:merge}).
Trying one representative assignment of each group takes
\begin{equation}\label{eq:overview-search}
n^{\bigO((\kpriv+\ksh)\ksh)}
\end{equation}
operations.

\subsubsection{Choosing the threshold by averaging}\label{sec:overview-averaging}

It remains to choose the threshold $t$ and the bound $\kpriv$.
The goal is an $o(k)$ bound on both exponents
\[
\ksh+\sqrt{\frac{k}{\kpriv}\Bigl(k+\sum_{C\text{ private}}\deg(C)^2\Bigr)}
\qquad\text{and}\qquad
(\kpriv+\ksh)\ksh
\]
of~\eqref{eq:overview-candidates} and~\eqref{eq:overview-search}.
A lower threshold cuts more cells, so the private cells have fewer sides, which shortens the separator, but there are more shared clusters, which lengthens the search.
With the worst-case bounds $\ksh=\bigO(k/t)$ and $\sum_{C\text{ private}}\deg(C)^2=\bigO(kt)$, no threshold makes both exponents $o(k)$.

The idea is that some threshold $t$ saves a factor $\log k$ in both bounds at once:
\[
\ksh=\bigO\Bigl(\frac{k}{t\log k}\Bigr)
\qquad\text{and}\qquad
\sum_{C\text{ private}}\deg(C)^2=\bigO\Bigl(\frac{kt}{\log k}\Bigr)
\]
(\cref{lem:cell-threshold}).
Such a threshold exists by averaging.
Charge $t$ to every shared cluster and $\deg(C)^2/t$ to every private cluster $C$; both bounds hold where the clusters are charged $\bigO(k/\log k)$ in all.
Over the thresholds that are powers of two, a cluster $C$ is charged $t$ at the thresholds $t\le\deg(C)$ and $\deg(C)^2/t$ at the others, two geometric series with sum $\bigO(\deg(C))$; so all clusters are charged $\bigO(k)$ over all thresholds, and at one of any $\Theta(\log k)$ thresholds, $\bigO(k/\log k)$.
The algorithm does not know this threshold, so it tries every threshold that is a power of two of at least $\sqrt k$; lower thresholds would allow more shared clusters, and the exponent of the search grows with the square of their number.
With $\kpriv=t(\log k)^{1/3}$, which balances the two exponents, both are $\bigO(k/(\log k)^{2/3})$ at the threshold given by averaging, and this gives \cref{thm:main} (\cref{sec:algorithm}).

\subsection{The lower bounds for \kmeans with $d \geq 3$}\label{sec:overview-lower-bound}

We sketch the reduction underlying \Cref{thm:product-lower-bound}.
Our source problem is \mcclique.
Given a graph $G$ on $N$ vertices partitioned into $q$ color classes, the task is to select one vertex from each class so that all selected vertices are pairwise adjacent.
The main challenge is to encode many independent discrete choices using few unrestricted centers, while making the clustering objective test whether these choices form a clique.
The centers must remain free to move: the construction has to enforce the intended behavior through the input points and their contribution to the objective.

We divide the $q$ color classes into $a$ groups of $b$ classes each, so that $q=ab$.
Each group is represented by one selector using two centers.
A selector encodes its $b$ vertex choices in $2b$ dimensions, and all selectors fit into a common space with one additional coordinate.
The resulting instance therefore has
\begin{equation*}
  k=2a,\qquad d=2b+1.
\end{equation*}
Its number of points and total binary input length are polynomial in $N$, with degrees independent of $a$ and $b$.

The first difficulty is to encode $b$ independent choices using only two centers.
By adding isolated vertices when necessary, we may assume that all color classes have the same size $t\ge3$.
We construct a selector with exactly $t^b$ optimal two-cluster partitions, all having the same cost.
Each partition corresponds to one choice of a vertex from each of the $b$ color classes.
We call the corresponding choice, together with its pair of cluster means, a \emph{state}.
Equal costs are essential: before adjacency constraints are added, the selector must not favor one tuple of vertices over another.

The second difficulty is to make the objective distinguish cliques from other choices.
We add points that give a small cost reduction whenever the selected vertices contain a particular edge.
However, these points also introduce unwanted cost variations between states, which can be larger than the reward for one edge.
Symmetric pairs of constraint points and additional balance points cancel these variations.
At the intended centers, the resulting cost is a state-independent baseline minus a fixed reward for every selected edge, up to a controlled error.
When several selectors are present, their placement must additionally ensure that each constraint point is served by its two designated centers.
This is the role of the extra coordinate and the carefully chosen orientations of the selectors.

Finally, the intended centers need not remain optimal after the constraint points are added.
We give the selector points sufficiently large polynomial multiplicities so that moving the centers away from a state incurs a quadratic cost increase, while the possible gain on the added points is controlled.
This bounds the improvement obtainable by moving the centers to well below the reward for one edge.
The resulting inverse-polynomial decision gap also allows us to round and perturb the construction into distinct integer points.

We first explain the selector and its adjacency constraints in the case $k=2$, and then show how to combine several selectors without increasing the dimension beyond $2b+1$.

\subsubsection{Constructing a selector for $k = 2$}

In this case, the optimal solution can be regarded as a partition of the input points into two clusters.
To capture the $t$ choices of vertices from each color class, we construct a gadget called a \emph{mini-selector} in a plane (cf.\ Figure~\ref{fig:overview-selector}(a)).
The mini-selector consists of two short arcs of a unit circle, each containing $t - 1$ points, and we would like the $t$ partitions induced by cut lines through the origin to be its optimal two-partitions.
As there are $b$ color classes, we then combine $b$ mini-selectors in $b$ orthogonal planes to share the same pair of centers.
By placing points (called \emph{heavy points}) at two opposite positions $\pm\hat{\vect{x}}$ between the arcs, with sufficiently large multiplicities, we can guarantee that there are exactly $t^{b}$ optimal two-partitions of all the points, and each optimal two-partition corresponds to one such partition in each mini-selector (\Cref{lem:two-cluster-partition,lem:two-center}).
As a result, we obtain a $2b$-dimensional gadget, a \emph{selector} defined in~\Cref{def:selector}, that can encode the $t^{b}$ choices of vertices from $b$ color classes (cf.\ Figure~\ref{fig:overview-selector}(b)).
The selector is introduced in~\Cref{sec:selectors} and is a key component of our reduction.

\input{figures/fig-overview-selector}

Basically, in the selector, $2b(t-1)$ points are placed near the two poles of a $2b$-dimensional sphere, and the heavy points lie at two opposite positions $\pm\hat{\vect{x}}$ inside the ball, in its equatorial plane.
Furthermore, by carefully designing the multiplicity of the heavy points, the optimal centers are forced to lie on a concentric sphere of radius $r<1$.
Geometrically, the selector is a fixed configuration of input points in the unit ball in $\mathbb{R}^{2b}$.
Its $t^{b}$ possible pairs of centers of optimal solutions, called \emph{states}, lie on a concentric sphere of radius $r<1$, and any of these states can be chosen.
Each state of the selector corresponds to one tuple of vertices from the $b$ color classes (cf.\ Figure~\ref{fig:overview-selector}(c)).

The adjacency constraints of the graph $G$ must be reflected in the costs of the selector states.
We next encode these constraints by adding points in the selector subspace.

\subsubsection{Adding adjacency constraints for a selector}

To encode the adjacency constraints of $G$, we first add four points for each pair of vertices from different color classes, discussed in~\Cref{sec:adjacency-constraints}.
We then add a pair of \emph{balance points} near the origin with suitable multiplicities to cancel unwanted cost variations across states.
Up to a small error, all choices of states share a common baseline cost, and each edge whose endpoints are both selected reduces the cost further by the same positive value (\Cref{lem:balance-points,lem:balance-cancellation,lem:grouped-cancellation}).

Fix two vertices $v'$ and $v''$ from different color classes, and let $\pm\hat{\vect{\mu}}$ be the centers of a state selecting both vertices.
Four adjacency constraint points are added for the pair $(v',v'')$, and we explain how the points work and why we need four points.
A natural approach is to add one point $\vect{y}$ on the perpendicular bisector of the line segment joining $\pm\hat{\vect{\mu}}$, which makes the cost of $\vect{y}$ attain its maximum when both vertices are selected by the state.
Thus, if $v'$ and $v''$ are adjacent, we take two coincident copies of $\vect{y}$ and move them slightly in opposite directions, parallel to the line joining the target centers.
At the centers $\pm\hat{\vect{\mu}}$, the two copies are assigned to different centers, lowering their combined cost relative to leaving them coincident.
Otherwise, if $v'$ and $v''$ are not adjacent, we keep the two copies coincident, so that they can be assigned to the same center and do not reduce the cost.

For a selected state with centers $\pm\vect{\mu}$, the cost of the point $\vect{y}$ is
\begin{equation*}
  \min\set[\big]{\norm{\vect{y}-\vect{\mu}}^{2},\norm{\vect{y}+\vect{\mu}}^{2}}
  = \norm{\vect{y}}^{2}+r^{2}-2\abs{\angles{\vect{y},\vect{\mu}}}.
\end{equation*}
The absolute-value term combines the contributions of the two vertex choices, so its variation does not generally split into separate terms for the two choices.
Thus, we instead introduce two points $\vect{y}=p \cdot \vect{e}'+q \cdot \vect{e}''$ and $\vect{z}=p \cdot \vect{e}'-q \cdot \vect{e}''$, for some coefficients $p,q>0$ (\Cref{lem:fan-routing}).
Here, $\vect{e}'$ and $\vect{e}''$ are unit vectors in the two corresponding mini-selector planes, each perpendicular to the projection of $\hat{\vect{\mu}}$ onto its plane.
The part of their combined cost that depends on the chosen state is
\begin{equation*}
  -2\paren[\big]{\abs{\angles{\vect{y},\vect{\mu}}}+\abs{\angles{\vect{z},\vect{\mu}}}}
  = -4\max\set[\big]{\abs{p\angles{\vect{\mu},\vect{e}'}}, \abs{q\angles{\vect{\mu},\vect{e}''}}}.
\end{equation*}
When we choose $q/p$ large enough, we have
\begin{equation*}
  -2\paren[\big]{\abs{\angles{\vect{y},\vect{\mu}}}+\abs{\angles{\vect{z},\vect{\mu}}}}
  = \left\{
  \begin{aligned}
    &-4p\abs{\angles{\vect{\mu},\vect{e}'}}, && \text{if $v''$ is selected}; \\
    &-4q\abs{\angles{\vect{\mu},\vect{e}''}}, && \text{if $v''$ is not selected},
  \end{aligned}
  \right.
\end{equation*}
which makes the total cost variation, summed over all target pairs from the two color classes, depend separately on the two choices of vertices.
Therefore, by adding balance points with suitable multiplicities, we can cancel the cost variations across all states, up to a small error.

% !TeX root = ../main.tex
\Needspace{7.5cm}
\begin{figure}[!htbp]
  \centering
  \begingroup
  \definecolor{overviewconstraintcenter}{RGB}{35,105,175}
  \definecolor{overviewconstraintplane}{RGB}{83,124,116}
  \definecolor{overviewconstraintactual}{RGB}{192,112,40}
  \def\constraintRadius{2.55}
  % The original r-sphere is inside the fixed unit input shell.
  \def\constraintOuterRadius{4.128571429}
  \pgfmathsetmacro{\constraintHeavyRadius}{\constraintOuterRadius/sqrt(2)}
  \def\constraintCapViewAngle{12}
  % Select the third front-arc candidate on the inner ring used in Figure 1(c).
  \def\constraintTargetCandidateAxial{0.80}
  \def\constraintTargetCandidateCount{16}
  \def\constraintTargetCandidateIndex{3}
  \pgfmathsetmacro{\constraintTargetRingRadius}
    {sqrt(1.05^2-(\constraintTargetCandidateAxial)^2)}
  \pgfmathsetmacro{\constraintTargetBalanceAngle}
    {asin(\constraintTargetCandidateAxial*tan(\constraintCapViewAngle)/\constraintTargetRingRadius)}
  \pgfmathsetmacro{\constraintTargetPhi}
    {-\constraintTargetBalanceAngle+(\constraintTargetCandidateIndex-0.5)
      *(180+2*\constraintTargetBalanceAngle)/(\constraintTargetCandidateCount/2)}
  \pgfmathsetmacro{\constraintTargetScreenX}
    {(\constraintTargetCandidateAxial*cos(\constraintCapViewAngle)
      -\constraintTargetRingRadius*sin(\constraintCapViewAngle)*sin(\constraintTargetPhi))/1.05}
  \pgfmathsetmacro{\constraintTargetScreenY}
    {\constraintTargetRingRadius*cos(\constraintTargetPhi)/1.05}
  \pgfmathsetmacro{\constraintTargetDepth}
    {(\constraintTargetCandidateAxial*sin(\constraintCapViewAngle)
      +\constraintTargetRingRadius*cos(\constraintCapViewAngle)*sin(\constraintTargetPhi))/1.05}
  \pgfmathsetmacro{\constraintAngle}
    {atan(\constraintTargetScreenY/\constraintTargetScreenX)}
  \pgfmathsetmacro{\constraintViewTilt}{acos(\constraintTargetDepth)}
  \def\constraintBasisTurn{15}
  \def\constraintPairAlong{1.35}
  \def\constraintPairAcross{0.65}
  \def\constraintSplit{0.4}
  % U and V are spatially orthogonal tangent directions; W is their normal.
  \pgfmathsetmacro{\constraintBaseUX}{-sin(\constraintAngle)}
  \pgfmathsetmacro{\constraintBaseUY}{cos(\constraintAngle)}
  \pgfmathsetmacro{\constraintBaseVX}
    {-cos(\constraintViewTilt)*cos(\constraintAngle)}
  \pgfmathsetmacro{\constraintBaseVY}
    {-cos(\constraintViewTilt)*sin(\constraintAngle)}
  \pgfmathsetmacro{\constraintUX}
    {cos(\constraintBasisTurn)*\constraintBaseUX+
     sin(\constraintBasisTurn)*\constraintBaseVX}
  \pgfmathsetmacro{\constraintUY}
    {cos(\constraintBasisTurn)*\constraintBaseUY+
     sin(\constraintBasisTurn)*\constraintBaseVY}
  \pgfmathsetmacro{\constraintVX}
    {-sin(\constraintBasisTurn)*\constraintBaseUX+
     cos(\constraintBasisTurn)*\constraintBaseVX}
  \pgfmathsetmacro{\constraintVY}
    {-sin(\constraintBasisTurn)*\constraintBaseUY+
     cos(\constraintBasisTurn)*\constraintBaseVY}
  \pgfmathsetmacro{\constraintWX}
    {sin(\constraintViewTilt)*cos(\constraintAngle)}
  \pgfmathsetmacro{\constraintWY}
    {sin(\constraintViewTilt)*sin(\constraintAngle)}
  % The shaded section is perpendicular to the TARGET center direction W.
  \pgfmathsetmacro{\constraintTargetPlaneMinor}
    {\constraintRadius*cos(\constraintViewTilt)}
  \pgfmathsetmacro{\constraintTargetPlaneAngle}{\constraintAngle+90}
  \pgfmathsetmacro{\constraintEPrimeLength}
    {\constraintOuterRadius/sqrt((\constraintUX)^2+(\constraintUY)^2)}
  \pgfmathsetmacro{\constraintESecondLength}
    {\constraintOuterRadius/sqrt((\constraintVX)^2+(\constraintVY)^2)}
  \def\constraintPanel#1#2{%
    \fill[black!1] (0,0) circle[radius=\constraintOuterRadius];
    \draw[black!15,line width=0.45pt]
      (0,0) circle[radius=\constraintOuterRadius];
    \fill[black!0.7] (0,0) circle[radius=\constraintRadius];
    % This disk is span(U,V), the perpendicular bisector of +/- hat(mu).
    \begin{scope}[rotate=\constraintTargetPlaneAngle]
      \fill[overviewconstraintplane!8] (0,0)
        ellipse[x radius=\constraintRadius,y radius=\constraintTargetPlaneMinor];
      \draw[overviewconstraintplane!30,densely dashed,line width=0.55pt]
        (-\constraintRadius,0)
        arc[start angle=180,end angle=360,
          x radius=\constraintRadius,y radius=\constraintTargetPlaneMinor];
      \draw[overviewconstraintplane!48,line width=0.65pt]
        (\constraintRadius,0)
        arc[start angle=0,end angle=180,
          x radius=\constraintRadius,y radius=\constraintTargetPlaneMinor];
    \end{scope}
    % Match Figure1(c)'s pale-gray latitude samples on the input sphere.
    \foreach \constraintLightLatitude/\constraintLightOffset in {45/15,56/0,66/5} {
      \foreach \constraintLightAzimuth in {0,30,...,330} {
        \pgfmathsetmacro{\constraintLightX}
          {\constraintOuterRadius*cos(\constraintLightLatitude)
            *cos(\constraintLightAzimuth+\constraintLightOffset)}
        \pgfmathsetmacro{\constraintLightY}
          {\constraintOuterRadius*(0.9659258*sin(\constraintLightLatitude)
            -0.2588190*cos(\constraintLightLatitude)
              *sin(\constraintLightAzimuth+\constraintLightOffset))}
        \fill[black!20]
          (\constraintLightX,\constraintLightY) circle[radius=1.95pt]
          (-\constraintLightX,-\constraintLightY) circle[radius=1.95pt];
      }
    }
    % The colored outlines follow the outer candidate rings in Figure 1(c)'s view.
    \pgfmathsetmacro{\constraintCapAxial}{\constraintRadius*\constraintTargetCandidateAxial/1.05}
    \pgfmathsetmacro{\constraintCapRadius}{sqrt((\constraintRadius)^2-(\constraintCapAxial)^2)}
    \pgfmathsetmacro{\constraintCapBalanceAngle}
      {asin(\constraintCapAxial*tan(\constraintCapViewAngle)/\constraintCapRadius)}
    % Draw both colored outlines before any candidate diamonds.
    \foreach \constraintBoundaryLayer in {-1,1} {
      \ifnum\constraintBoundaryLayer>0
        \def\constraintCandidateTint{35}
      \else
        \def\constraintCandidateTint{18}
      \fi
      \foreach \constraintCandidateSign/\constraintCandidateColor in
        {1/overviewconstraintcenter,-1/overviewconstraintactual} {
        \pgfmathtruncatemacro{\constraintRingSide}
          {\constraintBoundaryLayer*\constraintCandidateSign}
        \ifnum\constraintRingSide>0
          \pgfmathsetmacro{\constraintArcStart}{-\constraintCapBalanceAngle}
          \pgfmathsetmacro{\constraintArcEnd}{180+\constraintCapBalanceAngle}
        \else
          \pgfmathsetmacro{\constraintArcStart}{180+\constraintCapBalanceAngle}
          \pgfmathsetmacro{\constraintArcEnd}{360-\constraintCapBalanceAngle}
        \fi
        \draw[\constraintCandidateColor!\constraintCandidateTint,
          densely dashed,line width=0.45pt]
          plot[domain=\constraintArcStart:\constraintArcEnd,samples=48,variable=\constraintCapPhi]
          ({\constraintCandidateSign*(\constraintCapAxial*cos(\constraintCapViewAngle)
              -\constraintCapRadius*sin(\constraintCapViewAngle)*sin(\constraintCapPhi))},
           {\constraintCandidateSign*\constraintCapRadius*cos(\constraintCapPhi)});
      }
    }
    \foreach \constraintCandidateLayer in {-1,1} {
      \ifnum\constraintCandidateLayer>0
        \def\constraintCandidateTint{100}
      \else
        \def\constraintCandidateTint{35}
      \fi
      \foreach \constraintCandidateSign/\constraintCandidateColor in
        {1/overviewconstraintcenter,-1/overviewconstraintactual} {
        \pgfmathtruncatemacro{\constraintRingSide}
          {\constraintCandidateLayer*\constraintCandidateSign}
        \foreach \constraintCandidateAxial/\constraintCandidateCount in
          {\constraintTargetCandidateAxial/\constraintTargetCandidateCount,0.90/12,1.00/8} {
          \pgfmathsetmacro{\constraintRingAxial}
            {\constraintRadius*\constraintCandidateAxial/1.05}
          \pgfmathsetmacro{\constraintRingRadius}
            {sqrt((\constraintRadius)^2-(\constraintRingAxial)^2)}
          \pgfmathsetmacro{\constraintRingBalanceAngle}
            {asin(\constraintRingAxial*tan(\constraintCapViewAngle)/\constraintRingRadius)}
          \pgfmathtruncatemacro{\constraintHalfCount}{\constraintCandidateCount/2}
          \ifnum\constraintRingSide>0
            \pgfmathsetmacro{\constraintArcStart}{-\constraintRingBalanceAngle}
            \pgfmathsetmacro{\constraintArcSweep}{180+2*\constraintRingBalanceAngle}
          \else
            \pgfmathsetmacro{\constraintArcStart}{180+\constraintRingBalanceAngle}
            \pgfmathsetmacro{\constraintArcSweep}{180-2*\constraintRingBalanceAngle}
          \fi
          \foreach \constraintCandidateIndex in {1,...,\constraintHalfCount} {
            \pgfmathsetmacro{\constraintRingPhi}
              {\constraintArcStart+(\constraintCandidateIndex-0.5)
                *\constraintArcSweep/\constraintHalfCount}
            \coordinate (constraintCandidate) at
              ({\constraintCandidateSign*(\constraintRingAxial*cos(\constraintCapViewAngle)
                  -\constraintRingRadius*sin(\constraintCapViewAngle)*sin(\constraintRingPhi))},
               {\constraintCandidateSign*\constraintRingRadius*cos(\constraintRingPhi)});
            \draw[\constraintCandidateColor!\constraintCandidateTint,
              fill=white,line width=0.45pt]
              ([xshift=-1.2pt]constraintCandidate) --
              ([yshift=1.2pt]constraintCandidate) --
              ([xshift=1.2pt]constraintCandidate) --
              ([yshift=-1.2pt]constraintCandidate) -- cycle;
          }
        }
      }
    }
    \begin{scope}[
      x={(\constraintUX cm,\constraintUY cm)},
      y={(\constraintVX cm,\constraintVY cm)},
      z={(\constraintWX cm,\constraintWY cm)}]
      \coordinate (constraintOrigin) at (0,0,0);
      \coordinate (constraintCenter) at (0,0,\constraintRadius);
      \coordinate (constraintNegativeCenter) at (0,0,-\constraintRadius);
      % Schematic balance positions: fixed, near O, and centrally symmetric.
      \coordinate (constraintBalancePositive) at (-0.25,-0.10,0.70);
      \coordinate (constraintBalanceNegative) at (0.25,0.10,-0.70);
      \coordinate (constraintY)
        at (\constraintPairAlong,\constraintPairAcross,0);
      \coordinate (constraintZ)
        at (\constraintPairAlong,-\constraintPairAcross,0);
      \draw[overviewconstraintactual!35,densely dashed,line width=0.7pt]
        (constraintNegativeCenter) -- (constraintOrigin);
      \draw[overviewconstraintcenter!45,line width=0.8pt]
        (constraintOrigin) -- (constraintCenter);
      % A visible lower-right radius lies in the perpendicular bisector disk.
      \draw[black!40,line width=0.6pt]
        (constraintOrigin) --
        ({-\constraintRadius*cos(\constraintBasisTurn)},
         {\constraintRadius*sin(\constraintBasisTurn)},0)
        node[pos=0.66,above right=2pt,text=black!70,inner sep=1pt] {$r$};
      \draw[->,overviewconstraintplane!65,densely dashed,line width=0.75pt]
        (constraintOrigin) -- (\constraintEPrimeLength,0,0)
        node[above left=2pt,text=overviewconstraintplane!90,inner sep=1pt]
          {$\vect{e}'$};
      \draw[->,overviewconstraintplane!65,densely dashed,line width=0.75pt]
        (constraintOrigin) -- (0,\constraintESecondLength,0)
        node[below left=3pt,text=overviewconstraintplane!90,inner sep=1pt]
          {$\vect{e}''$};
      % The projected square marks a right angle in the target plane.
      \draw[overviewconstraintplane!80,line width=0.65pt]
        (0.45,0,0) -- (0.45,0.45,0) -- (0,0.45,0);
      \draw[black!25,densely dashed,line width=0.5pt]
        (constraintY) -- (constraintZ);
      \draw[black!40,line width=0.5pt]
        (1.285,0.325,0) -- (1.415,0.325,0)
        (1.285,-0.325,0) -- (1.415,-0.325,0)
        (1.46,0,0) -- (1.46,0.20,0) -- (1.35,0.20,0);
      \ifnum#2=0
        \draw[black!25,line width=0.6pt]
          (constraintOrigin) -- (constraintZ);
        \draw[black!25,line width=0.6pt]
          (constraintOrigin) -- (constraintY);
        \fill[black!80] (constraintY) circle[radius=2.5pt];
        \fill[black!65] (constraintZ) circle[radius=2.5pt];
        \node[anchor=north east,xshift=-3pt,yshift=-3pt,inner sep=1pt]
          at (constraintY) {$\vect{y}^{\pm}$};
        \node[anchor=south west,xshift=3pt,yshift=3pt,inner sep=1pt]
          at (constraintZ) {$\vect{z}^{\pm}$};

      \else
        \coordinate (constraintYMinus)
          at (\constraintPairAlong,\constraintPairAcross,-\constraintSplit);
        \coordinate (constraintYPlus)
          at (\constraintPairAlong,\constraintPairAcross,\constraintSplit);
        \coordinate (constraintZMinus)
          at (\constraintPairAlong,-\constraintPairAcross,-\constraintSplit);
        \coordinate (constraintZPlus)
          at (\constraintPairAlong,-\constraintPairAcross,\constraintSplit);
        \draw[black!25,line width=0.6pt]
          (constraintOrigin) -- (constraintY)
          (constraintOrigin) -- (constraintZ);
        % Negative endpoints lie behind the transparent target plane.
        \draw[black!45,densely dashed,line width=0.85pt]
          (constraintYMinus) -- (constraintY)
          (constraintZMinus) -- (constraintZ);
        \draw[black!65,line width=0.85pt]
          (constraintY) -- (constraintYPlus)
          (constraintZ) -- (constraintZPlus);
        \fill[black!60] (constraintYMinus) circle[radius=2.5pt];
        \fill[black!80] (constraintYPlus) circle[radius=2.5pt];
        \fill[black!60] (constraintZMinus) circle[radius=2.5pt];
        \fill[black!80] (constraintZPlus) circle[radius=2.5pt];
        \node[anchor=north east,xshift=-3pt,yshift=-3pt,inner sep=1pt,
          text=black!80] at (constraintYMinus) {$\vect{y}^{-}$};
        \node[anchor=west,xshift=8pt,inner sep=1pt]
          at (constraintYPlus) {$\vect{y}^{+}$};
        \node[anchor=north east,xshift=-3pt,yshift=-1pt,inner sep=1pt,
          text=black!80] at (constraintZMinus) {$\vect{z}^{-}$};
        \node[anchor=south west,xshift=3pt,yshift=3pt,inner sep=1pt]
          at (constraintZPlus) {$\vect{z}^{+}$};

      \fi
    \end{scope}
    \draw[black!40,line width=0.65pt]
      (0,0) circle[radius=\constraintRadius];
    % Fixed antipodal heavy positions lie outside the r-sphere but inside the unit shell.
    \fill[black!20]
      ({\constraintHeavyRadius*cos(\constraintCapViewAngle)},0)
      circle[radius=5.1pt];
    \fill[black!20]
      ({-\constraintHeavyRadius*cos(\constraintCapViewAngle)},0)
      circle[radius=5.1pt];
    \draw[overviewconstraintcenter!75,fill=white,line width=0.75pt]
      ([xshift=-3.3pt]constraintCenter) --
      ([yshift=3.3pt]constraintCenter) --
      ([xshift=3.3pt]constraintCenter) --
      ([yshift=-3.3pt]constraintCenter) -- cycle;
    \draw[overviewconstraintactual!75,fill=white,line width=0.75pt]
      ([xshift=-3.3pt]constraintNegativeCenter) --
      ([yshift=3.3pt]constraintNegativeCenter) --
      ([xshift=3.3pt]constraintNegativeCenter) --
      ([yshift=-3.3pt]constraintNegativeCenter) -- cycle;
    \node[anchor=south west,xshift=4pt,yshift=3pt,
      text=overviewconstraintcenter!90,inner sep=1pt]
      at (constraintCenter) {$+\hat{\vect{\mu}}$};
    \node[anchor=north east,xshift=-4pt,yshift=-3pt,
      text=overviewconstraintactual!90,inner sep=1pt]
      at (constraintNegativeCenter) {$-\hat{\vect{\mu}}$};
    % Identical black circles represent the two balance positions.
    \fill[black] (constraintBalancePositive) circle[radius=4pt];
    \fill[black] (constraintBalanceNegative) circle[radius=4pt];
    \fill[black!65] (constraintOrigin) circle[radius=1.6pt];
    \node[anchor=north,yshift=-5pt,inner sep=1pt]
      at (constraintOrigin) {$O$};
    \ifnum#2=0
      \node[font=\small] at (0,-4.95) {(#1) Non-edge case};
    \else
      \node[font=\small] at (0,-4.95) {(#1) Edge case};
    \fi
  }
  \begin{tikzpicture}[x=1cm,y=1cm,scale=0.666667,
    font=\footnotesize,>=latex,line cap=round,line join=round]
    \begin{scope}
      \constraintPanel{a}{0}
    \end{scope}
    \begin{scope}[shift={(13.27619048,0)}]
      \constraintPanel{b}{1}
    \end{scope}
  \end{tikzpicture}
  \endgroup
  \caption{Adjacency constraint and balance points for a single selector.
    $\vect{e}'$ and $\vect{e}''$ are orthogonal directions in the two corresponding mini-selector planes, each perpendicular to the projection of $\hat{\vect{\mu}}$ onto its plane.
    Adjacency constraint points are placed by different rules for non-edge and edge constraints, as shown in (a) and (b).
    The two unlabeled black points near $O$ mark symmetric balance points with the same multiplicity.
    Faint diamonds show possible center positions on two antipodal caps.
    (a) Adjacency constraints for a non-edge constraint.
    The coincident pairs $\vect{y}^{\pm}$ and $\vect{z}^{\pm}$ lie in the perpendicular bisector plane (shaded disk) of $\pm\hat{\vect{\mu}}$ and are reflections about $\vect{e}'$.
    (b) Adjacency constraints for an edge constraint.
    The two points in each pair are separated by a short distance in a direction parallel to the line joining the target centers.
    Positive and negative centers are shown in blue and orange, respectively.
    }
  \label{fig:overview-constraints}
\end{figure}

As a result, we introduce a total of $\bigO(N^{2})$ \emph{adjacency points}, such that for each pair of target vertices, we have four points $\vect{y}^{-},\vect{y}^{+},\vect{z}^{-},\vect{z}^{+}$ satisfying the following conditions:
\begin{itemize}
  \item If $v'v'' \not\in E(G)$, we set $\vect{y}^{-}=\vect{y}^{+}=\vect{y}$ and $\vect{z}^{-}=\vect{z}^{+}=\vect{z}$; both initial positions are equidistant from the target centers $\pm\hat{\vect{\mu}}$; and
  \item If $v'v'' \in E(G)$, we start from the same two positions and move the two points in each pair slightly in opposite directions, parallel to the line joining these centers.
  When both target vertices are selected, the two points in each pair are assigned to different centers, lowering their combined cost compared with assigning both to a single center (\Cref{lem:fan-routing-bounds}).
\end{itemize}
To balance the cost variations across all states, we also introduce a pair of balance points with suitable multiplicities near the origin.
See Figure~\ref{fig:overview-constraints} for an illustration of the adjacency points.
Finally, we show that the introduction of adjacency points and balance points may slightly perturb the optimal centers of the selector, but this effect can be made arbitrarily small by choosing the polynomial multiplicities of the selector points (\Cref{lem:optimal-center-distance}).

\subsubsection{Construction for general cases $k > 2$}

As discussed above, each selector is a $2b$-dimensional gadget that uses two centers, so we use $a$ selectors for general $k=2a$.
Since we have obtained a faster algorithm for \kmeans in dimension $d=2$, we seek a hardness construction in dimension $d=3$ even when $b=1$.
We therefore work in dimension $d=2b+1$ and use a common additional axis to arrange the selectors.

\input{figures/fig-overview-selector-placement}

We place the selector origins at equally spaced positions along this axis, with a fixed spacing larger than the diameter of a selector.
This keeps the selectors disjoint and their reference centers well separated (\Cref{lem:selector-distance}).
We then extend the adjacency constraint construction to the pair of vertices encoded by different selectors.
The main difficulty is to ensure that each adjacency constraint point is always served by one of its two intended centers in the corresponding selectors rather than by any other center.
We achieve this by making the $2b$-dimensional hyperplanes containing the selectors form the same small angle with the common axis and rotating the selectors through slightly different angles about it (\Cref{lem:fan-routing,lem:fan-routing-bounds}).
The balance points introduced above for each selector are also needed to cancel the cost variations of its adjacency constraint points.
See Figure~\ref{fig:overview-selector-placement} for an illustration of the selector placement.

\paragraph*{Integer and distinct coordinates}

Our construction may introduce irrational coordinates, so we use a standard rounding and perturbation argument to obtain distinct integer points in the bit-RAM model.
Following Mahajan et al.~\cite[Section~3.4]{Mahajan}, we use the inverse-polynomial gap around the decision threshold to round the points to sufficiently close rational points without changing the answer (\Cref{lem:optimal-cost,lem:integer-reduction}).

The cost of each cluster is the sum of squared distances over its unordered pairs, divided by its size.
Rounding changes these distances, and hence the clustering cost, by only a small value.
Since the number and norms of the points are polynomially bounded in $N$, a sufficiently fine rational grid makes this change smaller than the decision gap.
The same error bound holds for every clustering and for all subsequent point movements that round back to the same grid points.
We also round the decision threshold to the same grid.

To separate repeated points, we perturb their occurrences by small rational offsets so that all resulting points are distinct and still round back to their original grid points.
We choose the grid fine enough that the combined cost change and threshold error remain smaller than the decision gap (the positive lower bound of the difference between the optimum and the threshold in either case).
Finally, we multiply all coordinates by a common denominator and the threshold by its square.
This gives distinct integer points and an integer threshold with fixed polynomial magnitude bounds in $N$, and preserves the answer.
All these operations can be performed in polynomial time.

\subsubsection{Putting all together}

We can also append a zero coordinate to reach the prescribed dimension or add a sufficiently distant point to use one additional center (as in the proof of \Cref{thm:product-lower-bound}).
With these adjustments, our selector-based construction reduces \mcclique with $q$ colors to \kmeans with $n=N^{\bigO(1)}$ points and $kd=\Theta(q)$.
In addition, the reduction runs in polynomial time and produces distinct integer points with coordinate magnitudes $N^{\bigO(1)}$ (\Cref{lem:integer-reduction}).
Consequently, an $f(k,d)n^{o(kd)}L^{\bigO(1)}$-time algorithm for \kmeans as $kd\to\infty$ would yield an algorithm for \mcclique running in time
\begin{equation*}
  f(k,d)\paren{N^{\bigO(1)}}^{o(kd)}N^{\bigO(1)} +N^{\bigO(1)}
  \le F(q)N^{o(q)},
\end{equation*}
for some computable function $F(\cdot)$.
For prescribed $k,d$, a standard clique-grouping construction extends the reduction to any number $\bar{q}\ge kd$ of source colors (see the proof of \Cref{thm:product-lower-bound}).
The same reduction also shows that for every fixed $k\ge2$ (resp.\ $d\ge3$), \kmeans is $\W[1]$-hard parameterized by $d$ (resp.\ $k$).

\section{The \texorpdfstring{$n^{o(k)}$}{n\^{}o(k)} algorithm for \planarkmeans}\label{sec:simple}

This section proves \cref{thm:main} by providing an algorithm for \planarkmeans{} with running time $n^{k/(\log k)^{\Omega(1)}} \mathrm{poly}(L)$.
We first enumerate \emph{candidates}, each including a partition of $X$ into parts, the \emph{private clusters} of each part, and the \emph{shared clusters} that each part may use.
Here, a private cluster may receive points from only one part, whereas a shared cluster may receive points from several parts.
An \emph{assignment} of a part specifies which of its available clusters receives each point.
One assignment of every part therefore determines a clustering.
We ensure that one of the listed candidates admits an optimal clustering (\cref{sec:candidates}).

Clearly, for each candidate, fixing the shared centers makes the cost additive over the parts.
For each part, we compute a small \emph{representative set} of assignments containing a cheapest assignment for every choice of these centers.
We then merge parts into groups and use planarity to bound their number.
These groups also admit small representative sets, so enuramating every combination of one assignment from each set gives a cheapest clustering admitted by the candidate (\cref{sec:representative}).

Finally, an averaging argument guarantees a threshold for which an optimal clustering has a candidate of the required size.
The algorithm tries all thresholds in the prescribed range, and we bound the total running time in \cref{sec:algorithm}.
We begin with the procedure for listing arrangements in \cref{sec:regions}, which is used in the enumeration steps.

\subsection{Listing the regions of an arrangement}\label{sec:regions}

The algorithm lists three kinds of objects: the sets of points of $X$ in triangles (\cref{lem:geometric-candidates}), the assignments of a part (\cref{lem:part-table}), and the choices of assignments when parts are merged (\cref{lem:merge}).
In each case, the object is decided by the signs of finitely many functions that are linear in some unknown parameters, as in the algorithm of Inaba, Katoh, and Imai.
The simplest case shows the idea.
The points of $X$ in an open halfplane $\{\vect{y}:f(\vect{y})>0\}$ are determined by the signs of the numbers $f(\vect{x})$ for $\vect{x}\in X$, and every $f(\vect{x})$ is a linear form in the three coefficients of the affine function $f$.
So all coefficient vectors that lie on the same sides of the $n$ planes through the origin of $\mathbb{R}^{3}$ on which these forms vanish give the same set of points, and one vector for every combination of sides that occurs gives all these sets.

In general, $m$ hyperplanes through the origin of $\mathbb{R}^{p}$, each the zero set of a nonzero linear form, divide the rest of $\mathbb{R}^{p}$ into connected pieces, the \emph{regions} of their \emph{arrangement}.
Every region lies on one side of every hyperplane, where the form of the hyperplane is positive or where it is negative; conversely, all points on these sides belong to the region, because they form a convex set that meets no hyperplane.
So every outcome that depends only on the signs of the forms is the same throughout a region, and one point in every region gives all these outcomes; outcomes that need some form to vanish, such as the points of $X$ in a closed halfplane, are recovered in each use by a slight move into a region.

What matters is how many regions there are, and how fast they can be listed.
For fixed $p$, Edelsbrunner, O'Rourke, and Seidel construct the arrangement in $\bigO(m^{p})$ operations, with a constant factor that depends on $p$~\cite{EOS86}.
But for the assignments of a part, $p$ is three times the number of its clusters, which grows with $k$, so we need bounds that hold for all $p$.
Part~(a) of the next lemma is the classical bound on the number of regions, and its proof by induction is also the plan of the listing in~(b).

\begin{lemma}\label{lem:sign-patterns}
    Let $p\ge1$, and let $m$ hyperplanes through the origin of $\mathbb{R}^{p}$ be given, each as the zero set of a nonzero linear form.
    \begin{enumerate}[label=(\alph*)]
        \item The hyperplanes divide $\mathbb{R}^{p}$ into at most $(m+1)^{p}$ regions; and
        \item One can compute a point in every region in $(m+p)^{\bigO(p)}$ operations.
    \end{enumerate}
\end{lemma}

\begin{proof}
    We prove~(a) by induction on $m$, for all $p\ge0$, where $\mathbb{R}^{0}$ is a single point and one region; for $m=0$, the whole space is one region.
    For $m\ge1$, compare the regions of all $m$ hyperplanes with those of the first $m-1$.
    A region of the first $m-1$ hyperplanes that does not meet the last one is a region of all $m$, and one that meets it is divided into two, its points on the two sides of the last hyperplane.
    If one of the first $m-1$ hyperplanes is the last one, no region meets the last one.
    Otherwise, the first $m-1$ hyperplanes meet the last one, a space of dimension $p-1$, in $m-1$ hyperplanes through the origin of that space.
    By the description of the regions above, a region that meets the last hyperplane meets it in a whole region of these, the points of the last hyperplane on the same sides; different regions meet it in different ones, because the regions are disjoint.
    By induction, the first $m-1$ hyperplanes give at most $m^{p}$ regions, and at most $m^{p-1}$ of them meet the last one, so all $m$ hyperplanes give at most $m^{p}+m^{p-1}\le(m+1)^{p}$ regions.

    To prove~(b), we add the hyperplanes one at a time, and keep a point in every region of the hyperplanes added so far, together with the side of each of these hyperplanes on which the region lies.
    When a hyperplane is added, every kept region is replaced by its points on the positive side and its points on the negative side of the new hyperplane, as far as these sets are nonempty; every region of all hyperplanes lies in a region of those added before, so this gives all regions.
    By~(a), at most $(m+1)^{p}$ regions are kept at every stage, so at most $2m(m+1)^{p}$ sets are tested.
    After every form is replaced by its negative where the set lies on its negative side, a set to be tested consists of the points $\vect{u}$ with $f(\vect{u})>0$ for at most $m$ nonzero linear forms $f$.
    Consider the polytope of the points $(\vect{u},\tau)$ with $\vect{u}\in[-1,1]^{p}$ and $0\le\tau\le1$ such that $f(\vect{u})\ge\tau$ for all these forms.
    The set is nonempty exactly when the largest $\tau$ in the polytope is positive, because a point of the set can be scaled into the cube, where the forms have a positive minimum.
    On the real RAM, no strongly polynomial algorithm for linear programming is known, but the bound of~(b) allows us to try all vertices of the polytope.
    The polytope is compact and contains $(\vect{0},0)$, so its largest $\tau$ is attained at a vertex, and every vertex is the unique solution of $p+1$ of its at most $m+2p+2$ constraints, taken as equations.
    For every choice of $p+1$ constraints, Gaussian elimination decides whether their equations have a unique solution and computes it, and the solutions that satisfy all constraints include a vertex with the largest $\tau$; if this $\tau$ is positive, its point $\vect{u}$ lies in the new region.
    So a test takes $(m+p)^{\bigO(p)}$ operations, and so do all tests.
\end{proof}

\subsection{Constructing and listing candidates}\label{sec:candidates}

Candidates come from the decomposition of \cref{sec:overview-parts} (\cref{fig:decomposition}), in which the cluster of a cell that is not cut is private to the part whose region contains the cell, and the cluster of a cut cell is shared by the parts whose regions contain its fan triangles.
A candidate records the parts and names their clusters before any point is assigned.

\begin{definition}[Candidates]\label{def:candidate}
    A \emph{candidate} consists of a partition of $X$ into \emph{parts} $X_{i}$, a finite set of \emph{shared clusters}, and, for every part $X_{i}$, a finite set of \emph{private clusters} of $X_{i}$ and a set of shared clusters that $X_{i}$ \emph{may use}.
    Private clusters of different parts are different, and no private cluster is shared.
    The \emph{clusters of $X_{i}$} are its private clusters and the shared clusters that it may use.
    The following three conditions shall hold:
    \begin{enumerate}[label=(\roman*)]
        \item there are at most $k$ clusters in all;
        \item every part has a cluster;
        \item the bipartite graph between the parts and the shared clusters, in which $X_{i}$ is adjacent to the shared clusters that it may use, is planar.
    \end{enumerate}
    An \emph{assignment} $a_{i}$ of a part $X_{i}$ sends every point $\vect{x}$ of $X_{i}$ to a cluster $a_{i}(\vect{x})$ of $X_{i}$.
\end{definition}

One assignment of every part sends every point of $X$ to a cluster, and the nonempty sets of points that the clusters receive form a clustering of $X$, with at most $k$ clusters by~(i); the candidate \emph{admits} every clustering formed in this way.
By~(ii), every part has an assignment, so every candidate admits a clustering; (iii) is what lets merging leave few groups (\cref{lem:merge}).

\subsubsection{Voronoi cells and their degrees}\label{sec:clipped-cells}

The construction starts from the Voronoi cells of the means of an optimal clustering (\cref{sec:preliminaries}), in a strict form that keeps the points of $X$ off the boundaries of the cells.

\begin{lemma}\label{lem:cells}
    Some optimal clustering of $X$ has distinct means, and every point of $X$ is strictly closer to the mean of its cluster than to the other means.
\end{lemma}

\begin{proof}
    Take an optimal clustering with the fewest clusters.
    Two clusters with the same mean cost as much together as their union, by the parallel-axis theorem~\eqref{eq:centroid}, so merging them would give an optimal clustering with fewer clusters; hence the means are distinct.
    Suppose that a point $\vect{x}$ of a cluster $C$ is at least as close to the mean of another cluster as to $\bar{\vect{x}}(C)$, and move $\vect{x}$ from $C$ to that cluster.
    Measured from the old means, the clusters then cost at most the optimum, and measuring every cluster from its own mean does not increase their cost, by~\eqref{eq:centroid}.
    So the new clustering is optimal, and its optimality forces both cost changes to be zero.
    By Eq.~\eqref{eq:centroid}, the mean of the receiving cluster must therefore remain unchanged, so $\vect{x}$ equals its old mean.
    The first cost change is zero only if $\vect{x}$ is equally far from the two old means.
    Thus $\vect{x}$ also equals $\bar{\vect{x}}(C)$, contradicting that the means are distinct.
\end{proof}

Consider a clustering with distinct means in which every point of $X$ is strictly closer to the mean of its cluster than to the other means, such as the optimal clustering of \cref{lem:cells}.
Cells must be bounded to be cut into fan triangles, so we clip them to a box that contains $X$ in its interior.
For a cluster $C$, its \emph{cell} is its \emph{clipped cell}, the intersection of the box with the Voronoi cell of its mean, and its \emph{degree} $\deg(C)$ is the number of sides of its cell.
The cells are convex polygons that subdivide the box, and every point of $X$ lies in the interior of the cell of its cluster.

The degrees of the cells sum to at most $8k$.
The corners of the cells and the segments into which they divide the sides of the cells form a connected plane graph, whose faces are the at most $k$ cells and the outside of the box.
Every vertex is a corner of some cell, where the angle of that cell is less than $\pi$; since the angles of the cells at a vertex are at most $\pi$ and sum to $2\pi$, or to $\pi$ on a side of the box, every vertex other than a corner of the box is an endpoint of at least three edges, and every corner of the box of at least two.
Euler's formula says that a connected plane graph with vertex set $V$, edge set $E$, and face set $F$ satisfies $|V|-|E|+|F|=2$.
Here, $2|E|\ge3|V|-4$ and $|F|\le k+1$ give $|E|\le3k+1$; every side of a cell consists of edges, and every edge lies on at most two cells, so
\begin{equation}\label{eq:cell-side-sum}
    \sum_{C}\deg(C)\le2|E|\le6k+2\le8k.
\end{equation}

\subsubsection{A candidate from an optimal clustering}\label{sec:construction}

The next lemma makes the construction of \cref{sec:overview-parts} precise, and it shows that few triangles give the parts of its candidate.
We say that a sequence of closed triangles, each given a number between $1$ and $n$, describes the parts of a candidate if every point of $X$ lies in one of the triangles and two points lie in the same part exactly when the first triangles that contain them have the same number; since the triangles are closed, a point may lie in several, and the first one decides.
\Cref{sec:listing} lists the candidates whose parts are described by few triangles, without knowing the clustering.

\begin{lemma}\label{lem:construction}
    Take an optimal clustering as in \cref{lem:cells}, with its cells as in \cref{sec:clipped-cells}, let $t>0$, and let $\kpriv\ge1$ be an integer.
    Then some candidate admits this clustering; its shared clusters are the clusters $C$ with $\deg(C)\ge t$, its private clusters are the others, at most $\kpriv$ in every part, and its parts are described by at most
    \begin{equation*}
        288\Bigl(1+\sqrt{\frac{k}{\kpriv}\Bigl(k+\sum_{C\text{ private}}\deg(C)^{2}\Bigr)}\Bigr)
    \end{equation*}
    triangles.
\end{lemma}

\begin{proof}
    Steps~1--4 construct the candidate, as in \cref{fig:decomposition}, and Step~5 describes its parts by triangles.

    \emph{Step 1: Tiles.}
    \emph{Cut} every cell of degree at least $t$: choose a point inside it that lies on no line through a point of $X$ and a corner of the cell, which is possible because finitely many lines cannot cover the cell, and draw the segments from this point to the corners of the cell.
    By convexity, they cut the cell into one \emph{fan triangle} for every side, and no point of $X$ lies on them.
    The cells of degree less than $t$ and the fan triangles are the \emph{tiles}.
    They subdivide the box, and every point of $X$ lies in the interior of a tile.
    By~\eqref{eq:cell-side-sum}, there are at most $k+8k=9k$ tiles, and since a fan triangle has three sides, the squares of the numbers of sides of the tiles sum to at most
    \begin{equation*}
        \sum_{C\text{ private}}\deg(C)^{2}+9\sum_{\deg(C)\ge t}\deg(C)\le\sum_{C\text{ private}}\deg(C)^{2}+72k.
    \end{equation*}

    \emph{Step 2: The separator.}
    The \emph{weak dual} of the tiles has a vertex for every tile and an edge for every two tiles that share a segment of their boundaries.
    It is planar: draw a vertex inside every tile, and every edge as the two segments from the vertices inside its two tiles to the midpoint of the segment that they share; inside a tile, these segments run from one point to different points of its boundary, and the tile is convex, so no two of them cross.
    Weight every tile by its number of sides.
    \Cref{lem:weighted-division}, with $\lambda=\kpriv$, gives a \emph{separator}, a set of \emph{separator tiles} whose removal leaves \emph{components} of at most $\kpriv$ tiles each; by Step~1, and since $4\sqrt{2\cdot9\cdot72}=144$, the separator tiles have at most
    \begin{equation}\label{eq:geometric-boundary}
        4\sqrt{\frac{2\cdot9k}{\kpriv}\Bigl(\sum_{C\text{ private}}\deg(C)^{2}+72k\Bigr)}\le144\sqrt{\frac{k}{\kpriv}\Bigl(k+\sum_{C\text{ private}}\deg(C)^{2}\Bigr)}
    \end{equation}
    sides in all.

    \emph{Step 3: Parts and clusters.}
    The \emph{region} of a component is the union of its tiles, and the region of a separator tile is the tile itself.
    The points of $X$ in a region form a part, and regions without points are discarded; since every point of $X$ lies in the interior of one tile, the parts partition $X$.
    The shared clusters are the clusters of the cut cells, and a part may use the cluster of a cut cell if its region contains a fan triangle of the cell.
    The private clusters of a part are the clusters of the cells of degree less than $t$ in its region; a region has at most $\kpriv$ tiles, so a part has at most $\kpriv$ private clusters.
    Every cell of degree less than $t$ lies in exactly one region, which contains the points of its cluster; so the private clusters of different parts are different, every cluster of the optimal clustering is a shared cluster or a private cluster of exactly one part, and since the candidate has no other clusters, (i) holds.
    Every point of $X$ lies in the cell of its cluster, so its cluster is a cluster of its part; hence~(ii) holds, and the candidate admits the optimal clustering, which sends every point to its own cluster.

    \emph{Step 4: Planarity.}
    To the drawing of Step~2, add a vertex for the shared cluster of every cut cell at the point from which its fan is drawn, and join it by a segment to the vertex inside each of its fan triangles.
    Inside a fan triangle, the new segment ends at a corner, which no other segment reaches, so the drawing has no crossings.
    Contract every component to a single vertex, which is possible because it is connected and contains no vertex of a shared cluster; then delete the vertices of discarded regions and every edge between two regions, and merge parallel edges.
    What remains is the bipartite graph between the parts and the shared clusters that they may use, so it is planar, and~(iii) holds.

    \emph{Step 5: Describing the parts by triangles.}
    The corners of the separator tiles and of the box, and the segments into which they divide the sides of the separator tiles and of the box, form a plane straight-line graph.
    A tile has as many corners as sides, so by~\eqref{eq:geometric-boundary}, the graph has at most $4+144\sqrt{(k/\kpriv)(k+\sum_{C\text{ private}}\deg(C)^{2})}$ vertices.
    The interior of a separator tile is a face of the graph.
    Within any other face, a path between the interiors of two tiles can avoid all corners of tiles, so it passes from one tile to the next only through a segment that both share; these tiles are not separator tiles, so they lie in one component.
    Hence all points of $X$ in one face belong to one part.

    A \emph{constrained triangulation} of the graph divides the box into triangles whose corners are vertices of the graph and whose interiors meet no edge of the graph.
    To obtain such a triangulation, first connect distinct boundary components of each face by noncrossing segments between vertices visible within that face.
    Then add diagonals until every bounded face is a triangle.
    These operations introduce no new vertices.

    The interior of every resulting triangle lies in one face of the original graph.
    Let $V$ be the vertex set of the graph.
    Each interior edge belongs to two triangles, and each boundary edge belongs to one.
    Since the box has at least four boundary edges, Euler's formula gives at most $2\card{V}-6$ triangles.
    The vertex bound above therefore gives at most
    \begin{equation*}
    2+288\sqrt{\frac{k}{\kpriv}\paren[\Big]{k+\sum_{C\text{ private}}\deg(C)^{2}}}
    \end{equation*}
    triangles.
    Number the parts, give every triangle of the triangulation that contains points of $X$ the number of the part of its face, and discard the other triangles.
    No point of $X$ lies on a side of a separator tile or of the box, and a point on a diagonal lies only in triangles of one face; so the kept triangles, in any order, describe the parts.
\end{proof}

\subsubsection{Listing candidates}\label{sec:listing}

    The algorithm does not know the optimal clustering, so it lists every candidate whose parts are described by few triangles.

\begin{lemma}\label{lem:geometric-candidates}
    Let $\ksh$, $\kpriv$, and $T$ be positive integers.
    In $n^{\bigO(\ksh+T)}$ operations, one can list candidates, each with at most $\ksh$ shared clusters and at most $\kpriv$ private clusters in every part, such that, up to the names of its clusters, every candidate with these bounds whose parts are described by at most $T$ triangles is listed.
\end{lemma}

\begin{proof}
    \emph{The points in triangles.}
    For a closed halfplane $\{\vect{y}:f(\vect{y})\ge0\}$, with $f$ an affine function, and a sufficiently small $\varepsilon>0$, the function $f+\varepsilon$ is nonzero at every point of $X$ and positive exactly at the points of $X$ in the halfplane.
    So the coefficients of $f+\varepsilon$ lie in a region of the arrangement of the $n$ planes of the example in \cref{sec:regions}, and the points of $X$ in the halfplane are those at which every function with coefficients in this region is positive.
    By \cref{lem:sign-patterns}, the algorithm computes, in $n^{\bigO(1)}$ operations, at most $(n+1)^{3}$ subsets of $X$ among which are the points of $X$ in every closed halfplane, and the intersections of three of them are $n^{\bigO(1)}$ subsets of $X$ among which are the points of $X$ in every closed triangle.

    \emph{The choices.}
    By Euler's formula, every simple planar graph with vertex set $V$ and edge set $E$ has $|E|\le3|V|$, and $|E|\le2|V|$ if it is bipartite.
    The algorithm lists every choice of the following data:
    \begin{itemize}
    \item a sequence of at most $T$ of these sets, each with a number between $1$ and $n$; the choice is rejected if some point of $X$ lies in none of them, and otherwise it gives the partition of $X$ in which two points lie in the same part exactly when the first sets that contain them have the same number;
    \item a number of shared clusters, at most $\ksh$ and at most $k$;
    \item for every part, a number of private clusters, at most $\kpriv$ and at most $k$;
    \item a set of pairs, each of a part and a shared cluster, which says which parts may use which shared clusters, with at most as many pairs as this bound allows in a planar bipartite graph on these parts and shared clusters.
    \end{itemize}
    For every choice, the algorithm creates the clusters, and it keeps the resulting candidate if it satisfies conditions~(i)--(iii) of \cref{def:candidate}; planarity is tested in polynomially many operations.
    Every kept candidate has at most $\ksh$ shared clusters and at most $\kpriv$ private clusters in every part.
    A candidate with these bounds whose parts are described by at most $T$ triangles occurs among the choices, with the points of $X$ in its triangles, because its graph is planar and so has no more edges than Euler's formula allows; so, up to the names of its clusters, it is kept.

    \emph{Counting.}
    The sequence of triangle point sets and their part numbers has $n^{\bigO(T)}$ choices.
    It determines at most $T$ parts.
    Since there are at most $k\le n$ clusters, the number of shared clusters and the numbers of private clusters of all parts together have $n^{\bigO(T)}$ choices.
    By Euler's formula, the incidence graph has $\bigO(T+\ksh)$ edges.
    Each edge joins one of at most $n$ parts to one of at most $n$ shared clusters, so these edges have $n^{\bigO(T+\ksh)}$ choices.
    Multiplying these bounds gives
    \begin{equation*}
        n^{\bigO(T)}\cdot n^{\bigO(T)}\cdot n^{\bigO(T+\ksh)}
        =n^{\bigO(T+\ksh)}.
    \end{equation*}
    Each choice can be generated and checked in $n^{\bigO(1)}T$ operations.
\end{proof}

\subsection{Representative sets}\label{sec:representative}

Fix a candidate.
As \cref{sec:overview-planarity} explains, the costs separate over the parts once the shared clusters are measured from fixed centers, and fixing the centers at the means of a cheapest admitted clustering loses nothing (\cref{lem:lloyd}).
So let $\vect{\mu}=(\vect{\mu}_{C})$ consist of a point $\vect{\mu}_{C}\in\mathbb{R}^{2}$ for every shared cluster $C$, its \emph{center}.
For an assignment $a_{i}$ of a part $X_{i}$ and a cluster $C$ of $X_{i}$, let $a_{i}^{-1}(C)$ be the set of points that $a_{i}$ sends to $C$.
The \emph{cost of $a_{i}$ at the centers $\vect{\mu}$} measures the private clusters from their means and the shared clusters from their centers:
\begin{equation}\label{eq:cost-at-centers}
\cost(a_{i};\vect{\mu})=\sum_{C\text{ private}}\cost\bigl(a_{i}^{-1}(C)\bigr)+\sum_{C\text{ shared}}\cost\bigl(a_{i}^{-1}(C);\vect{\mu}_{C}\bigr),
\end{equation}
where $C$ ranges over the clusters of $X_{i}$.
An assignment of a set of parts consists of an assignment of every part in it, and its cost at $\vect{\mu}$ is the sum of their costs at $\vect{\mu}$.

\begin{definition}[Representative sets]\label{def:representative}
    Let a set of parts of a candidate be given.
    A set of assignments of these parts is \emph{representative} if, for every choice of the centers $\vect{\mu}$, it contains an assignment whose cost at $\vect{\mu}$ is minimum among all assignments of these parts.
\end{definition}

\begin{lemma}\label{lem:lloyd}
    Suppose that the parts of a candidate are partitioned into sets, and that every set of parts comes with a representative set of its assignments.
    Then some choice of one assignment from each of these representative sets forms a clustering that is cheapest among all clusterings that the candidate admits.
\end{lemma}

\begin{proof}
    Choose assignments of the parts that form a cheapest clustering admitted by the candidate.
    For every shared cluster $C$, let $\vect{\mu}_{C}$ be the mean of the points sent to it, or any point if it receives none.
    The sum of the part costs at these centers equals the cost of the chosen clustering.

    For each set of parts in the given partition, replace its assignment by a cheapest assignment at $\vect{\mu}$ from its representative set.
    This does not increase the sum of the part costs at $\vect{\mu}$.
    Measuring the new nonempty shared clusters from their own means can only decrease the cost, by Eq.~\eqref{eq:centroid}.
    The resulting clustering is still admitted by the candidate and costs no more than the chosen cheapest clustering.
    It is therefore also cheapest.
\end{proof}

\subsubsection{Representative sets of a part}\label{sec:part-tables}

The next lemma applies the method of Inaba, Katoh, and Imai to a single part (\cref{sec:overview-planarity}); for a candidate with a single part and no shared cluster, it is their algorithm.

\begin{lemma}\label{lem:part-table}
    Let $X_{i}$ be a part of a candidate, with at most $\kpriv$ private clusters and at most $\ksh$ shared clusters that it may use.
    Then one can compute a representative set of at most $n^{\bigO(\kpriv+\ksh)}$ assignments of $X_{i}$ in $n^{\bigO(\kpriv+\ksh)}$ operations.
\end{lemma}

\begin{proof}
    For a center $\vect{\mu}'$, we have
    \begin{equation*}
        \norm{\vect{x}-\vect{\mu}'}^{2}
        =\norm{\vect{x}}^{2}-\paren{2\angles{\vect{\mu}',\vect{x}}-\norm{\vect{\mu}'}^{2}}.
    \end{equation*}
    Thus a center is nearest to $\vect{x}$ exactly when its affine function $2\angles{\vect{\mu}',\vect{x}}-\norm{\vect{\mu}'}^{2}$ is largest at $\vect{x}$.
    The three coefficients of this function are determined by the lifted center $\paren{\vect{\mu}',\norm{\vect{\mu}'}^{2}}$.
    We therefore give every cluster of $X_{i}$ an affine function on the plane whose three coefficients are free parameters, and assign each point to a cluster whose function is largest at that point.
    The parameters form a vector of $\mathbb{R}^{p}$ with $p\le3(\kpriv+\ksh)$, and for a point $\vect{x}$ of $X_{i}$ and two clusters, the difference of their functions at $\vect{x}$ is a nonzero linear form in this vector.
    There are fewer than $nk^{2}\le n^{3}$ such forms, since $X_{i}$ has at most $k\le n$ clusters by condition~(i) of \cref{def:candidate}, and by \cref{sec:regions}, all vectors in one region of their arrangement give the same assignment.
    By \cref{lem:sign-patterns}, the algorithm computes a point in every region, at most $(n^{3})^{3(\kpriv+\ksh)}$ of them, in $n^{\bigO(\kpriv+\ksh)}$ operations, and it records the assignment of every region.

    These assignments are representative.
    Fix the centers $\vect{\mu}$, take an assignment of $X_{i}$ that is cheapest at $\vect{\mu}$, and give every private cluster $C$ of $X_{i}$ the mean of the points that it sends to $C$ as its center $\vect{\mu}_{C}$, or any point if it sends none.
    Now every cluster of $X_{i}$ has a center, and by~\eqref{eq:centroid}, every assignment $a_{i}$ of $X_{i}$ satisfies
    \begin{equation*}
        \cost(a_{i};\vect{\mu})\le\sum_{\vect{x}\in X_{i}}\|\vect{x}-\vect{\mu}_{a_{i}(\vect{x})}\|^{2},
    \end{equation*}
    with equality for the cheapest assignment.
    Choose a point in a region sufficiently close to the coefficients of these centers that every strict comparison between their affine functions at an input point is preserved.
    A cluster whose center was strictly farther than a nearest center therefore cannot be selected by the recorded assignment.
    The perturbation only resolves ties between nearest centers.
    Thus the recorded assignment sends every point to one of its nearest original centers and minimizes the sum of squared distances to these fixed centers.
    This sum is no greater than it is for the chosen cheapest assignment.
    By the displayed inequality and its equality for the chosen assignment, the recorded assignment is also cheapest at $\vect{\mu}$.
\end{proof}

\subsubsection{Merging parts that may use the same shared clusters}\label{sec:merge}

A candidate may have many more parts than shared clusters.
Planarity leaves few parts that may use three or more shared clusters, and the parts that may use the same set of at most two are merged, as in \cref{sec:overview-planarity}: their merged representative set has size polynomial in the sum of the sizes of their representative sets, not in their product.
So the parts that may use the same set of at most two shared clusters form a \emph{group}, and every part that may use three or more shared clusters forms a group by itself.

\begin{lemma}\label{lem:merge}
    Let a candidate have at most $\ksh$ shared clusters, and suppose that every part comes with a representative set of at most $D$ of its assignments, where $D\ge n$.
    Then there are at most $6\ksh+1$ groups, and in $D^{\bigO(1)}$ operations one can compute for every group a representative set of at most $D^{21}$ of its assignments.
\end{lemma}

\begin{proof}
    \emph{The graph of the groups.}
    The bipartite graph between the groups and the shared clusters, in which a group is adjacent to the shared clusters that its parts may use, is planar: all parts of a group may use the same shared clusters, so it arises from the planar graph of condition~(iii) of \cref{def:candidate} by keeping one part of every group.
    In it, every group of a part that may use three or more shared clusters is adjacent to at least three shared clusters, so Euler's formula, applied to the subgraph that these groups span with the shared clusters, leaves at most $2\ksh$ of them.
    At most one group may use no shared cluster, and at most $\ksh$ groups may use one.
    Replacing every group that may use two shared clusters, together with its two edges, by an edge between these two clusters gives a planar graph on the shared clusters, which is simple because no two groups may use the same set; so there are at most $3\ksh$ such groups, and at most $6\ksh+1$ groups in all.
    Forming the groups takes polynomially many operations.

    \emph{Groups of parts that may use at most two shared clusters.}
    Consider such a group, and let $C$ and $C'$ be the shared clusters that its parts may use; with fewer, the coordinates below that belong to the missing ones are left out.
    We compare the representative assignments of all parts in one arrangement, so that each region determines one choice for every part.
    This lets us combine the parts without enumerating all combinations of their representative assignments.
    Expanding the squares shows that every finite set $S$ of points has
    \begin{equation*}
        \cost(S;\vect{y})
        =\sum_{\vect{x}\in S}\|\vect{x}\|^{2}-2\angles[\Big]{\vect{y},\sum_{\vect{x}\in S}\vect{x}}+|S|\cdot\|\vect{y}\|^{2}
    \end{equation*}
    at every center $\vect{y}$, a linear function of $(1,\vect{y},\|\vect{y}\|^{2})$.
    So by~\eqref{eq:cost-at-centers}, the cost at $\vect{\mu}$ of an assignment of a part of the group is a linear function of the vector
    \begin{equation*}
        \bigl(1,\vect{\mu}_{C},\|\vect{\mu}_{C}\|^{2},\vect{\mu}_{C'},\|\vect{\mu}_{C'}\|^{2}\bigr)\in\mathbb{R}^{7}
    \end{equation*}
    of $1$ and the lifted centers of $C$ and $C'$.
    The constant coefficient consists of the private-cluster costs and the sums of squared norms of the points sent to shared clusters.
    The coefficient of each center is minus twice the vector sum of the points sent to its cluster, and the coefficient of its squared norm is their number.
    For two assignments of the same part whose linear functions differ, the two functions agree on a hyperplane through the origin of $\mathbb{R}^{7}$.
    The group has at most $n\le D$ parts, each with fewer than $D^{2}$ pairs of assignments, so there are fewer than $D^{3}$ such hyperplanes.
    By \cref{lem:sign-patterns}, the algorithm computes a point in every region of their arrangement, at most $(D^{3})^{7}=D^{21}$ of them, in $D^{\bigO(1)}$ operations.
    At the point of every region, it takes for every part of the group an assignment from its representative set whose linear function is smallest there, and it records the assignment of the group formed by these assignments.

    We now show that the recorded assignments are representative.
    Within a region, every comparison between two distinct linear cost functions of the same part has a fixed sign.
    Hence the recorded assignment chooses a minimum linear function for every part throughout that region.

    Fix the shared centers $\vect{\mu}$.
    Choose a point in a region sufficiently close to their lifted vector that every strict cost comparison at these centers is preserved.
    An assignment that is more expensive at $\vect{\mu}$ therefore cannot be chosen in this region.
    The recorded assignment consequently chooses a cheapest representative assignment of every part at $\vect{\mu}$.
    Each representative set contains a cheapest assignment of its part, and the costs add over the parts.
    Thus the recorded assignment is cheapest for the whole group at $\vect{\mu}$.

    \emph{Groups of a single part that may use three or more shared clusters.}
    Such a group keeps the given representative set of its part.
\end{proof}

\subsection{Choosing the threshold, and the algorithm}\label{sec:algorithm}

\Cref{sec:overview-averaging} explains why the threshold is chosen by averaging; the algorithm uses the thresholds between $\sqrt k$ and $k^{5/8}$.
At the lower end, the shared clusters are few enough for the search, whose exponent grows with the square of their number, and a part may have $\sqrt k$ private clusters, enough for a short separator; at the upper end, the bound on the number of shared clusters is still well above one, so that taking its ceiling costs nothing.

\subsubsection{Choosing the threshold by averaging}\label{sec:cell-threshold}

\begin{lemma}\label{lem:cell-threshold}
    Let $k\ge2^{16}$, and take the cells of a clustering as in \cref{sec:clipped-cells}.
    Some power of two $t$ with $\sqrt k\le t\le k^{5/8}$ satisfies
    \begin{equation*}
        \bigl|\{C:\deg(C)\ge t\}\bigr|\le\frac{512k}{t\log k}
        \qquad\text{and}\qquad
        \sum_{C:\,\deg(C)<t}\deg(C)^{2}\le\frac{512kt}{\log k}.
    \end{equation*}
\end{lemma}

\begin{proof}
    It suffices to find a threshold $t$ for which
    \begin{equation*}
    t\card{\set{C:\deg(C)\ge t}}+\frac{1}{t}\sum_{C:\deg(C)<t}\deg(C)^{2}\le\frac{512k}{\log k}.
    \end{equation*}
    The two nonnegative terms then give the two claimed bounds.

    View each cluster's contribution as a charge at threshold $t$.
    For $t=1,2,4,\ldots$ with $t\le\deg(C)$, its charges sum to at most $2\deg(C)$.
    For the remaining thresholds, its charges $\deg(C)^{2}/t$ sum to less than $2\deg(C)$.
    Thus the total charge over all thresholds and clusters is at most
    \begin{equation*}
    4\sum_{C}\deg(C)\le32k,
    \end{equation*}
    by Eq.~\eqref{eq:cell-side-sum}.
    There are at least $(\log k)/8-1\ge(\log k)/16$ power-of-two thresholds between $\sqrt{k}$ and $k^{5/8}$.
    At one of these thresholds, the charge is therefore at most
    \begin{equation*}
        \frac{32k}{(\log k)/16}=\frac{512k}{\log k}.
    \end{equation*}
\end{proof}

\subsubsection{The algorithm}\label{sec:simple-proof}

We now prove \cref{thm:main}, which we restate.

\planaralgorithm*

\begin{proof}[Proof of \cref{thm:main}]
    For $k<2^{16}$, the algorithm of Inaba, Katoh, and Imai takes $n^{\bigO(1)}$ operations, so let $k\ge2^{16}$.
    The algorithm proceeds as follows.
    \begin{enumerate}
        \item For every power of two $t$ with $\sqrt k\le t\le k^{5/8}$, set
        \begin{equation*}
            \ksh=\Bigl\lceil\frac{512k}{t\log k}\Bigr\rceil,\qquad
            \kpriv=\bigl\lceil t(\log k)^{1/3}\bigr\rceil,\qquad
            T=\Biggl\lceil288\Bigl(1+\sqrt{\frac{k}{\kpriv}\Bigl(k+\frac{512kt}{\log k}\Bigr)}\Bigr)\Biggr\rceil,
        \end{equation*}
        and list the candidates of \cref{lem:geometric-candidates}.
        On the real RAM, these integers are found by binary search, since every comparison with a logarithm or a root becomes a comparison of powers of integers.
        \item For every listed candidate, compute a representative set of every part by \cref{lem:part-table}, and the groups with their representative sets by \cref{lem:merge}.
        Try every choice of one assignment from the representative set of each group, and keep a cheapest clustering formed in this way.
        \item Return a cheapest clustering kept for all thresholds and candidates, together with the means of its clusters.
    \end{enumerate}

    \emph{Correctness.}
    Every kept clustering is admitted by a candidate, so it is a clustering of $X$.
    Take an optimal clustering as in \cref{lem:cells}, with its cells as in \cref{sec:clipped-cells}, and a threshold $t$ as in \cref{lem:cell-threshold}.
    At this threshold, at most $\ksh$ clusters $C$ have $\deg(C)\ge t$, and the others satisfy $\sum\deg(C)^{2}\le512kt/\log k$.
    So the candidate of \cref{lem:construction} has at most $\ksh$ shared clusters and at most $\kpriv$ private clusters in every part, and its parts are described by at most $T$ triangles.
    By \cref{lem:geometric-candidates}, it is listed up to the names of its clusters, so some listed candidate admits the optimal clustering, and by \cref{lem:lloyd}, Step~2 keeps a clustering of at most its cost for this candidate.
    So the algorithm returns an optimal clustering.

    \emph{Operations.}
    At every threshold in the range, $512k/(t\log k)\ge512k^{3/8}/\log k\ge1$, so $\ksh=\Theta(k/(t\log k))$, and $\kpriv=\Theta(t(\log k)^{1/3})$ with $\sqrt k\le\kpriv\le k$.
    By \cref{lem:geometric-candidates}, listing the candidates takes $n^{\bigO(\ksh+T)}$ operations, and there are as many candidates, where
    \begin{equation*}
        \begin{aligned}
            \ksh+T
            ={}&\bigO\paren[\Big]{\frac{k}{t\log k}
                +\sqrt{\frac{k}{\kpriv}\paren[\Big]{k+\frac{kt}{\log k}}}}\\
            ={}&\bigO\paren[\Big]{\frac{k}{t\log k}
                +\frac{k}{\sqrt{\kpriv}}
                +k\sqrt{\frac{t}{\kpriv\log k}}}\\
            ={}&\bigO\paren[\Big]{\frac{\sqrt{k}}{\log k}
                +k^{3/4}+\frac{k}{(\log k)^{2/3}}}
            =\bigO\paren{\frac{k}{(\log k)^{2/3}}}.
        \end{aligned}
    \end{equation*}
    For a candidate, \cref{lem:part-table} gives representative sets of at most $D=n^{\bigO(\kpriv+\ksh)}$ assignments, computed in as many operations for each of the at most $n$ parts, and we may take $D\ge n$.
    Merging takes $D^{\bigO(1)}$ operations, and the search tries at most $(D^{21})^{6\ksh+1}$ choices, each in $n^{\bigO(1)}$ operations.
    Since $\ksh\ge1$, a candidate takes $n^{\bigO((\kpriv+\ksh)\ksh)}$ operations, where
    \begin{equation*}
        \begin{aligned}
            (\kpriv+\ksh)\ksh
            ={}&\bigO\paren[\Big]{
                t(\log k)^{1/3}\cdot\frac{k}{t\log k}
                +\frac{k^{2}}{t^{2}(\log k)^{2}}}\\
            ={}&\bigO\paren[\Big]{
                \frac{k}{(\log k)^{2/3}}
                +\frac{k^{2}}{t^{2}(\log k)^{2}}}\\
            ={}&\bigO\paren[\Big]{
                \frac{k}{(\log k)^{2/3}}
                +\frac{k}{(\log k)^{2}}}
            =\bigO\paren{\frac{k}{(\log k)^{2/3}}}.
        \end{aligned}
    \end{equation*}
    The bound on the squared term uses $t\ge\sqrt{k}$.
    Multiplying by the number of candidates and by the $\bigO(\log k)$ thresholds gives $n^{\bigO(k/(\log k)^{2/3})}$ operations, and the means of the returned clusters take $\bigO(n)$ more.

    \emph{Bit lengths.}
    For rational coordinates whose binary encoding has length $L$, so that $n\le L$, the algorithm, including that of Inaba, Katoh, and Imai for $k<2^{16}$, performs the same operations with exact arithmetic on reduced fractions, and it suffices to show that every number that it computes has $L^{\bigO(1)}$ bits.
    Let $Q$ be the product of the denominators of the coordinates; then $\log Q\le L$, and every coordinate is an integer multiple of $1/Q$ of absolute value at most $2^{L}$.
    For every nonempty set $S\subseteq X$, the parallel-axis theorem gives
    \begin{equation*}
    \cost(S)=\sum_{\vect{x}\in S}\norm{\vect{x}}^{2}-\frac{1}{\card{S}}\norm[\Big]{\sum_{\vect{x}\in S}\vect{x}}^{2}.
    \end{equation*}
    Since $\card{S}\le n$, its size divides $n!$.
    Hence the costs and means of these sets have denominators dividing $Q^{2}n!$.
    The sizes, sums, sums of squared norms, costs, and means of sets of points, the sums of such costs over disjoint sets, and the coefficients of the linear functions in the proof of \cref{lem:merge} are then integer multiples of $1/(Q^{2}n!)$ of absolute value $2^{\bigO(L)}$, so they have $\bigO(L\log L)$ bits.
    In every use of \cref{lem:sign-patterns}, the linear forms have as coefficients $0$, $\pm1$, coordinates and their doubles with either sign, or differences of the coefficients of these linear functions; multiplied by $Q^{2}n!$, the constraints of the linear programs have integer coefficients with $\bigO(L\log L)$ bits.
    Gaussian elimination can be implemented so that all intermediate values have $\bigO(p(L\log L+\log p))$ bits.
    This follows from Hadamard's inequality; here $p\le3k\le3L$, and the values at the computed points of the forms and functions that the algorithm compares have $(pL)^{\bigO(1)}$ bits as well.
    The integers $t$, $\ksh$, $\kpriv$, and $T$ are found by comparisons of integers with $k^{\bigO(1)}$ bits, and register indices and the integers that number and count objects have $\bigO(k\log n)$ bits.
    So every operation takes time $L^{\bigO(1)}$ in the bit-RAM model, and the algorithm takes time $n^{\bigO(k/(\log k)^{2/3})}L^{\bigO(1)}$.
\end{proof}

\section{Hardness for \texorpdfstring{$k \ge 2$ and $d \ge 3$}{k >= 2 and d >= 3}}
\label{sec:xp-hardness-general}

In this section we prove \Cref{thm:product-lower-bound}, which we restate here for the reader's convenience. 
Recall that $L$ is the total binary input length, including the decision threshold.

\producthardness*

We prove \Cref{thm:product-lower-bound} by reducing from \mcclique with $q = ab \ge 2$ colors.
Without loss of generality, we assume that each color class has the same odd number $t \ge 3$ of vertices by enlarging the smaller color classes with isolated vertices.
Therefore, the number of vertices is $N = \card{V(G)} = tab \geq 6$.
Throughout this section, input points may coincide.
The multiplicity of a position is the number of input points located there, and unions add multiplicities.

For each color, we introduce a two-dimensional mini-selector containing two opposite short arcs, with $t$ two-cluster partitions to encode the $t$ choices of vertices.
To save the budget of centers, we combine the $b$ mini-selectors in a $2b$-dimensional subspace by taking their orthogonal direct sum and allowing them to share two centers.
A selector is a collection of $b$ mutually orthogonal mini-selectors as well as two groups of repeated points.
The large number of repeated points at the two opposite positions ensures that the selector has exactly $t^{b}$ optimal two-cluster partitions, with each mini-selector in one of its $t$ states.
We then place the selector origins at equally spaced points on a common line with a different rotation for each selector.
Overall, the construction uses $k = 2a$ centers in dimension $d = 2b + 1$.

To encode the adjacency constraints, for each pair of vertices in different color classes, we introduce four \emph{adjacency constraint points} served by the two centers of their common selector, or one center from each of their two selectors.
The adjacency constraint points are assigned to whichever of these two centers is closer.
Under the nearest-center assignment, the family's total cost gives a positive \emph{reward}, up to a small error, when the selected states of the two mini-selectors correspond to adjacent vertices.
The rewards have a common inverse-polynomial lower bound.

The introduction of adjacency constraint points may shift a selector's two centers away from their intended locations.
We then add symmetric balance points to cancel the unwanted state-dependent costs and take sufficiently many copies of each selector to keep the optimal centers close to their intended locations.
Finally, we preserve the resulting decision gap when rounding and separating the points to obtain distinct integer inputs.

\subsection{Equal-cost selectors}
\label{sec:selectors}

Recall that in the \mcclique instance $(G, q)$, there are $N = \card{V(G)} \geq 6$ vertices, and $q = ab \geq 2$ colors, and each color has $t = \frac{N}{q} \geq 3$ vertices.
We will reduce $(G, q)$ to a \kmeans instance $(X, k)$ with $\card{X} = n$ points and $k = 2a$ centers in dimension $d = 2b + 1$.
The Euclidean space $\mathbb{R}^{d}$ can be decomposed into the direct sum of $b$ mutually orthogonal two-dimensional planes with orthonormal bases $\vect{e}_{j},\vect{e}_{j}^{\perp}$ ($j \in [b]$), and one additional direction $\hat{\vect{e}}$ perpendicular to all of them.

We first construct a selector for $b$ colors in a $2b$-dimensional subspace perpendicular to the $\hat{\vect{e}}$ axis, and we will eventually place $a$ isometric copies of the selector at different origins with small rotations.
The selector consists of $b$ mini-selectors, one for each color.
For each $j \in [b]$, the $j$th mini-selector is contained in the plane $\span\paren{\vect{e}_{j},\vect{e}_{j}^{\perp}}$.
Let $\alpha \in \mathbb{R}^{+}$ be a sufficiently small angle whose exact value $\alpha$ will be specified later.
To express the rotations, for any $s \in \mathbb{R}$, define $\vect{e}_{j}\paren{s}$ by rotating $\vect{e}_{j}$ toward $\vect{e}_{j}^{\perp}$ through the angle $2s\alpha$
\begin{equation*}
    \vect{e}_{j}\paren{s} \coloneq \cos\paren[\big]{2s\alpha} \cdot \vect{e}_{j} + \sin\paren[\big]{2s\alpha} \cdot \vect{e}_{j}^{\perp},
  \end{equation*}
and $\vect{e}_{j}^{\perp}\paren{s}$ by rotating $\vect{e}_{j}^{\perp}$ toward $-\vect{e}_{j}$ through the angle $2s\alpha$
\begin{equation*}
    \vect{e}_{j}^{\perp}\paren{s} \coloneq -\sin\paren[\big]{2s\alpha} \cdot \vect{e}_{j} + \cos\paren[\big]{2s\alpha} \cdot \vect{e}_{j}^{\perp}.
  \end{equation*}
Clearly, $\vect{e}_{j}^{\perp}\paren{s} = \vect{e}_{j}\paren[\big]{s + \frac{\pi}{4\alpha}}$ and $\vect{e}_{j} = \vect{e}_{j}\paren{0}$.
Thus, we let the normalized average of the $b$ unit vectors be
\begin{equation*}
    \bar{\vect{e}} \coloneq \frac{1}{\sqrt{b}} \cdot \sum_{j = 1}^{b}\vect{e}_{j}, \qquad \bar{\vect{e}}^{\perp} \coloneq \frac{1}{\sqrt{b}} \cdot \sum_{j = 1}^{b}\vect{e}^{\perp}_{j}
  \end{equation*}
and thus $\norm{\bar{\vect{e}}} = \norm{\bar{\vect{e}}^{\perp}} = 1$.

\subsubsection{Construction of the selector}

Based on the definition of the rotated unit vectors, we can define the mini-selector in a plane.
For the $j$th color among the $b$ colors, we construct a mini-selector consisting of the points 
\begin{equation*}
    \pm\vect{e}_{j}^{\perp}\paren{\ell},\qquad \ell \in \mathcal{L} \coloneq \set[\Big]{1 - \frac{t}{2},2 - \frac{t}{2},\ldots,\frac{t}{2} - 1}.
  \end{equation*}
They lie on two opposite short arcs of the unit circle, each containing $t - 1$ points with an angle of $2\alpha$ radians between consecutive points.
In total, the $b$ mini-selectors contain $2b\paren{t - 1}$ points, and they are mutually orthogonal.

To make all $b$ mini-selectors share two centers, we set a large integer $\lambda = N^{12} - t + 1$ and add $b\lambda$ copies at each of the two opposite positions
\begin{equation*}
    \pm\frac{1}{\sqrt{b}} \cdot \bar{\vect{e}}.
  \end{equation*}
These two positions are separately called positive and negative \emph{heavy positions}, and the points at these positions are called \emph{heavy points}.

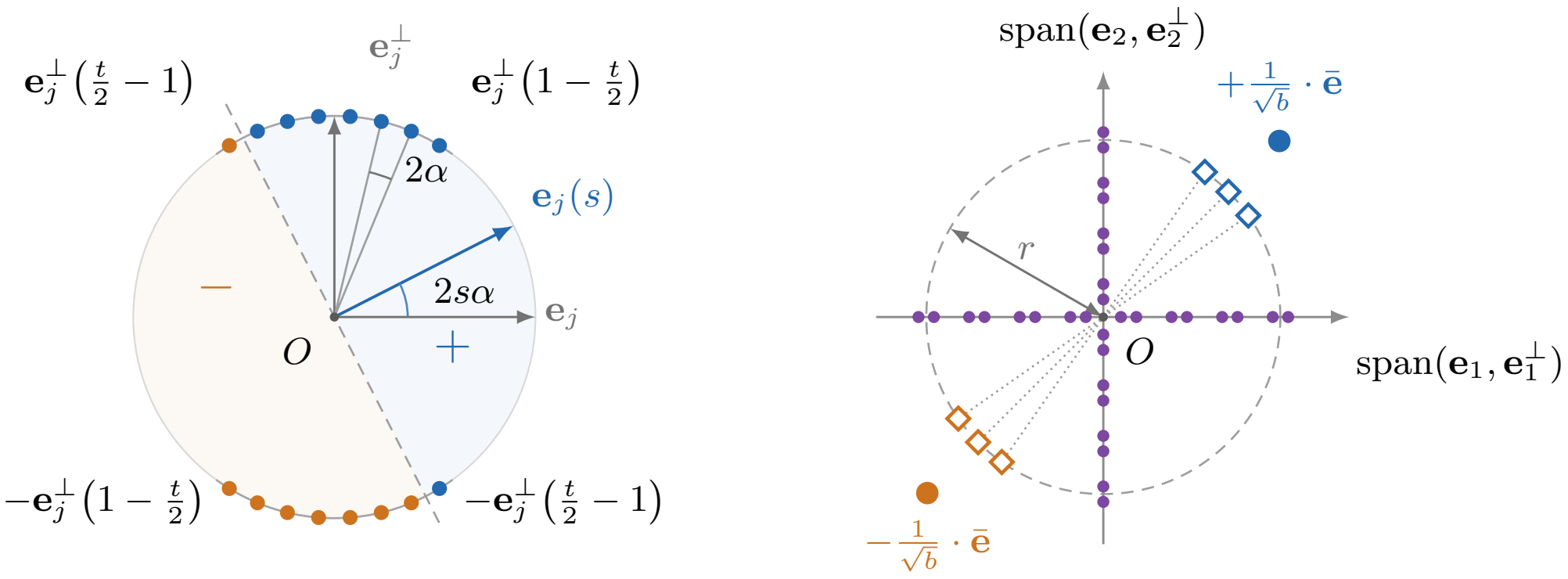
\begin{figure}[htbp]
  \centering
  \begingroup
  \definecolor{miniplus}{RGB}{35,105,175}
  \definecolor{miniminus}{RGB}{205,115,30}
  \definecolor{combinationSelector}{RGB}{124,72,160}
  \def\miniAngle{4}
  \def\miniVertexCount{9}
  \begin{tikzpicture}[x=1cm,y=1cm,font=\footnotesize,>=latex,
    guide/.style={black!38,line width=0.5pt}]
    % (a) Eight points on each of two opposite short arcs, with t=9.
    \begin{scope}
      \def\miniAngle{4.5}
      \def\miniRadius{1.70}
      \def\miniState{3}
      \pgfmathsetmacro{\miniStateAngle}{2*\miniState*\miniAngle}
      \fill[miniplus!5]
        (0,0) -- ({\miniStateAngle-90}:\miniRadius)
        arc[start angle=\miniStateAngle-90,end angle=\miniStateAngle+90,radius=\miniRadius]
        -- cycle;
      \fill[miniminus!5]
        (0,0) -- ({\miniStateAngle+90}:\miniRadius)
        arc[start angle=\miniStateAngle+90,end angle=\miniStateAngle+270,radius=\miniRadius]
        -- cycle;
      \draw[black!15,line width=0.4pt] (0,0) circle[radius=\miniRadius];
      \draw[black!35,line width=0.5pt]
        (54:\miniRadius) arc[start angle=54,end angle=126,radius=\miniRadius]
        (234:\miniRadius) arc[start angle=234,end angle=306,radius=\miniRadius];
      \draw[guide,densely dashed]
        ({\miniStateAngle+90}:2.02) -- ({\miniStateAngle-90}:2.02);
      \draw[->,black!55,line width=0.55pt]
        (0,0) -- (\miniRadius,0)
        node[anchor=west,inner sep=2pt] {$\vect{e}_{j}$};
      \draw[->,black!55,line width=0.55pt]
        (0,0) -- (0,\miniRadius)
        node[anchor=south west,xshift=6pt,yshift=9pt,inner sep=2pt]
        {$\vect{e}_{j}^{\perp}$};
      \draw[->,miniplus,line width=0.7pt]
        (0,0) -- (\miniStateAngle:\miniRadius)
        node[anchor=south west,xshift=2pt,inner sep=2pt]
        {$\vect{e}_{j}\paren{s}$};
      \draw[miniplus!80,line width=0.5pt]
        (0.62,0) arc[start angle=0,end angle=\miniStateAngle,radius=0.62];
      \node[text=black,inner sep=1pt]
        at (1.10,0.22) {$2s\alpha$};
      \node[text=miniplus,font=\large,inner sep=1pt] at (1.00,-0.25) {$+$};
      \node[text=miniminus,font=\large,inner sep=1pt] at (-1.00,0.25) {$-$};
      \draw[guide]
        (0,0) -- (67.5:\miniRadius)
        (0,0) -- (76.5:\miniRadius);
      \draw[black!55,line width=0.5pt]
        (67.5:1.26) arc[start angle=67.5,end angle=76.5,radius=1.26];
      \node[anchor=west,inner sep=2pt] at (67.5:1.35) {$2\alpha$};
      \foreach \miniIndex in {1,...,8} {
        \pgfmathsetmacro{\miniPointIndex}{\miniIndex-\miniVertexCount/2}
        \pgfmathsetmacro{\miniPointAngle}{90+2*\miniPointIndex*\miniAngle}
        \ifdim\miniPointIndex pt<\miniState pt
          \def\miniPositiveColor{miniplus}
          \def\miniNegativeColor{miniminus}
        \else
          \def\miniPositiveColor{miniminus}
          \def\miniNegativeColor{miniplus}
        \fi
        \fill[\miniPositiveColor]
          (\miniPointAngle:\miniRadius) circle[radius=1.8pt];
        \fill[\miniNegativeColor]
          ({\miniPointAngle+180}:\miniRadius) circle[radius=1.8pt];
      }
      \node[anchor=south west,xshift=6pt,yshift=8pt,inner sep=1.5pt]
        at (58.5:\miniRadius) {$\vect{e}_{j}^{\perp}\paren[\big]{1 - \frac{t}{2}}$};
      \node[anchor=south east,xshift=-6pt,yshift=8pt,inner sep=1.5pt]
        at (121.5:\miniRadius) {$\vect{e}_{j}^{\perp}\paren[\big]{\frac{t}{2} - 1}$};
      \node[anchor=east,xshift=-4pt,yshift=-3pt,inner sep=1.5pt]
        at (238.5:\miniRadius) {$-\vect{e}_{j}^{\perp}\paren[\big]{1 - \frac{t}{2}}$};
      \node[anchor=west,xshift=4pt,yshift=-3pt,inner sep=1.5pt]
        at (301.5:\miniRadius) {$-\vect{e}_{j}^{\perp}\paren[\big]{\frac{t}{2} - 1}$};
      \fill[black!65] (0,0) circle[radius=1.1pt];
      \node[anchor=north east,xshift=-4pt,yshift=-4pt,inner sep=1pt]
        at (0,0) {$O$};
    \end{scope}
    % (b) Schematically compress each mini-selector to one axis.
    % Arrange its sixteen ordinary points in eight evenly spaced close pairs about O.
    % Show three alternative center pairs schematically on the common-radius circle.
    \begin{scope}[xshift=6.50cm]
      \def\combinationContraction{0.93}
      \pgfmathsetmacro{\combinationScale}{3.20*\combinationContraction}
      \pgfmathsetmacro{\combinationWeight}{cos((\miniVertexCount-1)*\miniAngle)/sin(\miniAngle)}
      \pgfmathsetmacro{\combinationMean}{\combinationScale/(2*(\combinationWeight+\miniVertexCount-1)*sin(\miniAngle))}
      \pgfmathsetmacro{\combinationCenterRadius}{sqrt(2)*\combinationMean}
      \draw[guide,densely dashed]
        (0,0) circle[radius=\combinationCenterRadius];
      \draw[<->,black!55,line width=0.55pt]
        (0,0) -- (150:\combinationCenterRadius)
        node[midway,above=2pt,inner sep=1pt] {$r$};
      \foreach \combinationCenterAngle in {35,45,55} {
        \draw[guide,densely dotted]
          (\combinationCenterAngle:\combinationCenterRadius) --
          ({\combinationCenterAngle+180}:\combinationCenterRadius);
      }
      \draw[->,black!45,line width=0.55pt]
        (-1.92,0) -- (2.08,0);
      \draw[->,black!45,line width=0.55pt]
        (0,-1.92) -- (0,2.08);
      \node[anchor=north west,inner sep=1.5pt]
        at (2.08,-0.14)
        {$\span\paren{\vect{e}_{1},\vect{e}_{1}^{\perp}}$};
      \node[anchor=south,inner sep=1.5pt] at (0,2.20)
        {$\span\paren{\vect{e}_{2},\vect{e}_{2}^{\perp}}$};
      \foreach \combinationSign in {-1,1} {
        \ifnum\combinationSign>0
          \def\combinationClusterColor{miniplus}
        \else
          \def\combinationClusterColor{miniminus}
        \fi
        \foreach \combinationIndex in {1,...,4} {
          \foreach \combinationPairOffset in {-0.07,0.07} {
            \pgfmathsetmacro{\combinationPosition}{\combinationContraction*(0.46*(\combinationIndex-0.5)+\combinationPairOffset)}
            \fill[combinationSelector]
              ({\combinationSign*\combinationPosition},0) circle[radius=1.45pt];
            \fill[combinationSelector]
              (0,{\combinationSign*\combinationPosition}) circle[radius=1.45pt];
          }
        }
        \coordinate(combinationHeavy) at
          ({\combinationScale*\combinationSign/2},{\combinationScale*\combinationSign/2});
        \fill[\combinationClusterColor]
          (combinationHeavy) circle[radius=2.7pt];
        \foreach \combinationCenterAngle in {35,45,55} {
          \coordinate(combinationCenter) at
            ({\combinationSign*\combinationCenterRadius*cos(\combinationCenterAngle)},
             {\combinationSign*\combinationCenterRadius*sin(\combinationCenterAngle)});
          \draw[\combinationClusterColor,fill=white,line width=0.85pt]
            ([xshift=-2.7pt]combinationCenter) --
            ([yshift=2.7pt]combinationCenter) --
            ([xshift=2.7pt]combinationCenter) --
            ([yshift=-2.7pt]combinationCenter) -- cycle;
        }
        \ifnum\combinationSign>0
          \node[text=\combinationClusterColor,anchor=south,yshift=5pt,inner sep=1.5pt]
            at (combinationHeavy) {$+\frac{1}{\sqrt{b}} \cdot \bar{\vect{e}}$};
        \else
          \node[text=\combinationClusterColor,anchor=north,yshift=-5pt,inner sep=1.5pt]
            at (combinationHeavy) {$-\frac{1}{\sqrt{b}} \cdot \bar{\vect{e}}$};
        \fi
      }
      \fill[black!65] (0,0) circle[radius=1.1pt];
      \node[anchor=north west,xshift=4pt,yshift=-4pt,inner sep=1pt]
        at (0,0) {$O$};
    \end{scope}
    \node[font=\small] at (0,-2.70) {(a) A mini-selector};
    \node[font=\small] at (6.50,-2.70) {(b) A selector};
  \end{tikzpicture}
  \endgroup
  \caption{A mini-selector and a selector.
    Blue and orange show the positive and negative clusters, with centers $+\hat{\vect{\mu}}$ and $-\hat{\vect{\mu}}$, respectively.
    (a) The two opposite short arcs contain $t-1$ points each; the three arrows have unit length.
    (b) A selector with $b=2$ and $t=9$, each mini-selector is compressed to a line, with its $16$ points shown in purple.
    Large filled circles mark the heavy points at the common positions $\pm\frac{1}{\sqrt{b}} \cdot \bar{\vect{e}}$.
    Hollow diamonds show three possible optimal center pairs, and all are located on the dashed circle of radius $r \leq \frac{1}{\sqrt{b}}$.}
  \label{fig:mini-selector-partition}
\end{figure}

A selector therefore has $2bN^{12}$ points located at $2b\paren{t - 1} + 2$ positions, all in the direct-sum subspace.
See \Cref{fig:mini-selector-partition} for an illustration.
Now, we can define the small angle $\alpha$ with $\alpha \lambda \in \paren{\frac{1}{2}, 1}$ satisfying
\begin{equation*}
    \lambda\sin\paren{\alpha} = \cos\paren{\paren{t - 1}\alpha}.
  \end{equation*}
Note that such an $\alpha$ always exists by continuity, since the left-hand side is smaller than the right-hand side at $\alpha = \frac{1}{2\lambda}$ and larger at $\alpha = \frac{1}{\lambda}$.

% !TeX root = ../main.tex

\begin{definition}[Selectors]
  \label{def:selector}
  Fix $2b$ orthonormal basis vectors $\vect{e}_{j},\vect{e}_{j}^{\perp}$ ($j \in [b]$) of $\mathbb{R}^{2b}$.
  A \emph{mini-selector} $j$ is the set of points at $\pm \vect{e}_{j}^{\perp}\paren{\ell}$ for $\ell \in \mathcal{L}$.
  A \emph{selector} $X_{0}$ is the union of $b$ mini-selectors and $2b\lambda$ copies of the heavy positions $\pm\frac{1}{\sqrt{b}} \cdot \bar{\vect{e}}$, i.e.,
  \begin{equation}\label{eq:selector-points}
    X_{0} \coloneq \bigcup_{j = 1}^{b}\set[\Big]{\pm \vect{e}_{j}^{\perp}\paren{\ell} : \ell \in \mathcal{L}} \cup \set[\Big]{\pm\frac{1}{\sqrt{b}} \cdot \bar{\vect{e}}}^{\uplus b\lambda}.
  \end{equation}
\end{definition}

Clearly, the selector is symmetric about the origin, so its optimal one-center solution places the center there.
The mini-selector points have squared norm one, and the heavy points have squared norm $\frac{1}{b}$, giving one-center cost
\begin{equation*}
    B_{1} = 2b\paren{t - 1} + 2b\lambda \cdot \frac{1}{b} = 2\paren[\big]{N^{12} + \paren{b - 1}\paren{t - 1}}.
  \end{equation*}

We next examine two-center solutions for one selector.
Denote the state set by $\mathcal{S} \coloneq \set{-\frac{t-1}{2},\ldots,\frac{t-1}{2}}$, and for $\vect{s} = (s_{1}, s_{2},\ldots, s_{b}) \in \mathcal{S}^{b}$, define
\begin{equation*}
    \hat{C} = \hat{C}\paren{\vect{s}} \coloneq \set[\Big]{\vect{e}_{j}^{\perp}\paren{\ell} : \ell \in \mathcal{L}, j \in [b], \ell < s_{j}} \cup \set[\Big]{- \vect{e}_{j}^{\perp}\paren{\ell} : \ell \in \mathcal{L}, j \in [b],\ell > s_{j}} \cup \set[\Big]{ \frac{1}{\sqrt{b}} \cdot \bar{\vect{e}} }^{\uplus b\lambda}.
  \end{equation*}
We call the above two-center clusters \emph{prefix-suffix partitions}, since the two short arcs of each mini-selector are split into a prefix and a suffix, with symmetric cluster assignments. 

We will show that the optimal two-center clusters are exactly $(+\hat{C}, -\hat{C})$ with centers
\begin{equation}\label{eq:selector-means}
    \pm\hat{\vect{\mu}}\paren{\vect{s}} \coloneq \pm \frac{r}{\sqrt{b}} \cdot \sum_{j = 1}^{b}\vect{e}_{j}\paren{s_{j}},
  \end{equation}
for some $\vect{s} \in\mathcal{S}^{b}$, where each center has the same norm $r = \frac{1}{\sqrt{b}N^{12}\sin\paren{\alpha}} \in (\frac{1}{2\sqrt{b}}, \frac{1}{\sqrt{b}})$.

\begin{definition} [Prefix-suffix partitions]
  A \emph{prefix-suffix partition} of a selector is a partition $(+\hat{C}, -\hat{C})$ for some $\vect{s} \in\mathcal{S}^{b}$, where $\hat{C}$ and $-\hat{C}$ are called \emph{positive} and \emph{negative} clusters, respectively.
  We call the tuple $\vect{s}$ the \emph{state} of the prefix-suffix partition, and we say that the $j$th mini-selector is in state $s_{j}$.
\end{definition}

The following \Cref{lem:two-cluster-partition} shows that the prefix-suffix partitions have the same total cost, and \Cref{lem:two-center} shows that they are the only optimal two-center partitions.

\begin{lemma}[Cost and means]\label{lem:two-cluster-partition}
  For any state $\vect{s} \in \mathcal{S}^{b}$, the partition $(\hat{C}, -\hat{C})$ of a selector has means $\pm\hat{\vect{\mu}}\paren{\vect{s}}$.
  Moreover, both clusters have size $bN^{12}$, and the partition has total cost $B_{2} = B_{1} - 2bN^{12}r^{2} < 4N$.
\end{lemma}

\begin{proof}
  We first compute the means of $\hat{C}$ and $-\hat{C}$.
  The definitions of $\vect{e}_{j}(\cdot)$ and $\vect{e}_{j}^{\perp}(\cdot)$ give
  \begin{equation*}
    \begin{aligned}
      &2 \sin\paren{\alpha} \cdot \vect{e}_{j}^{\perp}\paren{\ell}\\
      ={}& -2 \sin\paren[\big]{2\ell\alpha} \sin\paren{\alpha} \cdot \vect{e}_{j} + 2 \cos\paren[\big]{2\ell\alpha} \sin\paren{\alpha} \cdot \vect{e}_{j}^{\perp}\\
      ={}& \paren[\big]{\cos\paren{\paren{2\ell + 1}\alpha} - \cos\paren[\big]{\paren{2\ell - 1}\alpha}}\cdot \vect{e}_{j} + \paren[\big]{\sin\paren{\paren{2\ell + 1}\alpha} - \sin\paren[\big]{\paren{2\ell - 1}\alpha}}\cdot \vect{e}_{j}^{\perp}\\
      ={}&\vect{e}_{j}\paren[\big]{\ell + \frac{1}{2}} - \vect{e}_{j}\paren[\big]{\ell - \frac{1}{2}}.
    \end{aligned}
  \end{equation*}
  By using the equality $\lambda\sin\paren{\alpha} = \cos\paren[\big]{\paren{t - 1}\alpha}$, summing all the points in $\hat{C}\paren{\vect{s}}$ gives
  \begin{equation*}
    \begin{aligned}
      &b\lambda \frac{1}{\sqrt{b}} \cdot \bar{\vect{e}} + \sum_{j = 1}^{b}\paren[\Bigg]{ \sum_{\ell = 1 - \frac{t}{2}}^{s_{j} - \frac{1}{2}}\vect{e}_{j}^{\perp}\paren{\ell} - \sum_{\ell = s_{j} + \frac{1}{2}}^{\frac{t}{2} - 1}\vect{e}_{j}^{\perp}\paren{\ell}}\\
      ={}& \lambda \sum_{j = 1}^{b}\vect{e}_{j} + \frac{1}{2\sin\paren{\alpha}} \cdot \sum_{j = 1}^{b}\paren[\Bigg]{ \vect{e}_{j}\paren{s_{j}} - \vect{e}_{j}\paren[\big]{-\frac{t - 1}{2}} - \vect{e}_{j}\paren[\big]{\frac{t - 1}{2}} + \vect{e}_{j}\paren{s_{j}}}\\
      ={}& \lambda \sum_{j = 1}^{b}\vect{e}_{j} + \frac{1}{2\sin\paren{\alpha}} \cdot \sum_{j = 1}^{b}\paren[\Big]{2 \cdot \vect{e}_{j}\paren{s_{j}} - 2\cos\paren[\big]{\paren{t - 1}\alpha} \cdot \vect{e}_{j}}\\
      ={}& \paren[\Big]{\lambda - \frac{\cos\paren[\big]{\paren{t - 1}\alpha}}{\sin\paren{\alpha}}} \sum_{j = 1}^{b}\vect{e}_{j} + \frac{1}{\sin\paren{\alpha}} \cdot \sum_{j = 1}^{b}\vect{e}_{j}\paren{s_{j}}\\
      ={}& \frac{1}{\sin\paren{\alpha}} \cdot \sum_{j = 1}^{b}\vect{e}_{j}\paren{s_{j}},
    \end{aligned}
  \end{equation*}
  where the second equality uses the fact that the components of $\vect{e}_{j}\paren[\big]{-\frac{t - 1}{2}}$ and $\vect{e}_{j}\paren[\big]{\frac{t - 1}{2}}$ along $\vect{e}_{j}^{\perp}$ cancel.
  Clearly, each cluster contains $b\lambda + b\paren{t - 1} = bN^{12}$ points.
  Dividing the displayed sum by this number gives $\hat{\vect{\mu}}\paren{\vect{s}}$; the other cluster $-\hat{C}$ has the opposite mean by symmetry.
  Thus, the first claim is correct.
  
  Observe that $\norm{\hat{\vect{\mu}}\paren{\vect{s}}} = r = \frac{1}{\sqrt{b}N^{12} \sin(\alpha)}$.
  By orthogonality of the mini-selector planes, each mean has squared norm $r^{2}$.
  The parallel-axis theorem then yields the total cost
  \begin{equation*}
    \begin{aligned}
      B_{2} = {}&B_{1}-\card{\hat{C}} \cdot \norm[\bigg]{\frac{1}{\card{\hat{C}}}\sum_{\vect{x}\in \hat{C}}\vect{x}}^{2} -\card{-\hat{C}} \cdot \norm[\bigg]{\frac{1}{\card{-\hat{C}}}\sum_{\vect{x}\in -\hat{C}}\vect{x}}^{2}\\
      ={}&B_{1} -\frac{1}{\card{\hat{C}}}\norm[\bigg]{\sum_{\vect{x}\in \hat{C}}\vect{x}}^{2} -\frac{1}{\card{\hat{C}}}\norm[\bigg]{-\sum_{\vect{x}\in \hat{C}}\vect{x}}^{2}\\
      ={}&B_{1} -\paren[\bigg]{\frac{1}{\card{\hat{C}}}+\frac{1}{\card{-\hat{C}}}} \norm[\bigg]{\sum_{\vect{x}\in \hat{C}}\vect{x}}^{2}\\
      ={}&B_{1} - 2bN^{12}r^{2}.
    \end{aligned}
  \end{equation*}
  We further obtain the upper bound
  \begin{equation*}
    B_{2} = B_{1} - 2bN^{12}r^{2} < 2b\paren{t - 1} + 2\lambda - \frac{2\lambda^{2}}{N^{12}} = 2(t - 1)\paren[\big]{b + \frac{\lambda}{N^{12}}} < 2(t - 1)\paren{b + 1} < 4N.
  \end{equation*}
  This proves the lemma.
\end{proof}

\begin{lemma}[optimal two-center clusters]\label{lem:two-center}
  There are exactly $t^{b}$ optimal two-cluster partitions which are prefix-suffix partitions $(+\hat{C}, -\hat{C})$ for some $\vect{s} \in\mathcal{S}^{b}$, and each cluster contains $bN^{12}$ points.
  Furthermore, every other two-cluster partition has cost at least $B_{2} + \frac{1}{bN^{24}}$.
\end{lemma}

\begin{proof}
  Let $(C^{+}, C^{-})$ be any two-cluster partition that is not a prefix-suffix partition, and let $\eta = \frac{1}{bN^{24}}$.
  We will show that the partition $(C^{+}, C^{-})$ can always be modified to decrease its cost by at least $\eta$.

  We suppose that the cost of $(C^{+}, C^{-})$ is no larger than $B_{2} + \eta$; otherwise, replacing the partition by any prefix-suffix partition decreases its cost by at least $\eta$.
  Thus, each heavy position must then have a center within distance $\frac{1}{\sqrt{2b}}$, since its $b\lambda$ copies alone would otherwise cost at least 
  \begin{equation*}
    b\lambda \cdot \paren[\Big]{\frac{1}{\sqrt{2b}}}^{2} = \frac{\lambda}{2}> 4N + 1 > B_{2} + \eta.
  \end{equation*}
  These two nearby centers are distinct since the two heavy positions are at distance $\frac{2}{\sqrt{b}} > \frac{2}{\sqrt{2b}}$.
  If there is a copy assigned to the center near the opposite heavy position, moving this copy to the other cluster, while keeping the centers fixed, decreases the cost by more than
  \begin{equation*}
    \paren[\Big]{\frac{2}{\sqrt{b}} - \frac{1}{\sqrt{2b}}}^{2} - \frac{1}{2b} = \frac{4-2\sqrt{2}}{b} > \eta.
  \end{equation*}
  Replacing the centers by the new cluster means can only decrease the cost further.
  Thus, it remains to consider partitions in which each heavy position belongs entirely to one cluster, with one heavy position in each cluster.
  Without loss of generality, we assume that $\frac{1}{\sqrt{b}} \cdot \bar{\vect{e}} \in C^{+}$ and $-\frac{1}{\sqrt{b}} \cdot \bar{\vect{e}} \in C^{-}$.

  Consider the points in a mini-selector $j \in [b]$.
  Suppose there is some $\ell \in \set[\big]{1 - \frac{t}{2},2 - \frac{t}{2},\ldots,\frac{t}{2} - 2}$ such that $\vect{e}_{j}^{\perp}\paren{\ell}\in C^{-}$ and $\vect{e}_{j}^{\perp}\paren{\ell + 1}\in C^{+}$.
 Exchanging the two points preserves both cluster sizes and increases the sum of the points in $C^{+}$ by 
 \begin{equation*}
    \vect{e}_{j}^{\perp}\paren{\ell}-\vect{e}_{j}^{\perp}\paren{\ell + 1} ={} 2 \sin\alpha \paren[\big]{\cos((2\ell+1)\alpha) \cdot \vect{e}_{j} + \sin((2\ell+1)\alpha) \cdot \vect{e}_{j}^{\perp}} ={}2\sin\alpha \cdot \vect{e}_{j}\paren[\big]{\ell + \frac{1}{2}}.
  \end{equation*}
  In the mini-selector plane $\span(\vect{e}_{j}, \vect{e}_{j}^{\perp})$, the heavy points contribute $\lambda\cdot\vect{e}_{j}$ to this sum, while the mini-selector points contribute a vector of norm at most $t-1$, after canceling opposite pairs.
    Since the sum of all selector points is zero, the exchange increases the squared norm of the sum by
    \begin{equation*}
    \begin{aligned}
      &\norm[\bigg]{ \sum_{\vect{x}\in C^{+}}\vect{x} +\vect{e}_{j}^{\perp}\paren{\ell} -\vect{e}_{j}^{\perp}\paren{\ell + 1} }^{2} -\norm[\bigg]{\sum_{\vect{x}\in C^{+}}\vect{x}}^{2}\\
      ={}&\norm[\bigg]{ \sum_{\vect{x}\in C^{+}}\vect{x} +2\sin\paren{\alpha}\cdot\vect{e}_{j}\paren[\big]{\ell + \frac{1}{2}} }^{2} -\norm[\bigg]{\sum_{\vect{x}\in C^{+}}\vect{x}}^{2}\\
      ={}&4\sin\paren{\alpha}\cdot \ \sum_{\vect{x}\in C^{+}}\angles[\big]{\vect{x}, \vect{e}_{j}\paren[\big]{\ell + \frac{1}{2}} } +4\sin^{2}\paren{\alpha}\\
      \ge{}& 4\sin\paren{\alpha}\cdot \paren[\big]{\lambda\cos\paren{\paren{t-1}\alpha}-\paren{t-1}}\\
      ={}& 4\cos^{2}\paren{\paren{t-1}\alpha} -4\paren{t-1}\sin\paren{\alpha} \ge4-8t\alpha >4-\frac{8t}{\lambda} >1.
    \end{aligned}
  \end{equation*}
    Here, we use $\sin \alpha < \alpha < 1/\lambda$, $\cos^{2}\alpha > 1 -\alpha^{2}$, and $\lambda\sin(\alpha)=\cos((t-1)\alpha)$.
    It follows that the cost decreases by at least
    \begin{equation*}
    \paren[\bigg]{\frac{1}{\card[\big]{C^{+}}}+\frac{1}{\card[\big]{C^{-}}}} \paren[\Bigg]{ \norm[\bigg]{ \sum_{\vect{x}\in C^{+}}\vect{x} +\vect{e}_{j}^{\perp}\paren{\ell} -\vect{e}_{j}^{\perp}\paren{\ell + 1} }^{2} -\norm[\bigg]{\sum_{\vect{x}\in C^{+}}\vect{x}}^{2} } >{} \frac{1}{\card[\big]{C^{+}}}+\frac{1}{\card[\big]{C^{-}}} \ge\frac{2}{bN^{12}}>\eta.
  \end{equation*}
  According to the symmetry of the mini-selector, the same argument applies if $-\vect{e}_{j}^{\perp}\paren{\ell}\in C^{+}$ and $-\vect{e}_{j}^{\perp}\paren{\ell + 1}\in C^{-}$.
  It therefore remains to consider partitions in which $C^{+}$ contains a prefix of the positive arc and a suffix of the negative arc of every mini-selector.

  Suppose that, in some mini-selector, the prefix assigned to $C^{+}$ on the positive arc and the prefix assigned to $C^{-}$ on the negative arc contain different numbers of points.
  Let $s_{j}$ and $s_{j}+\ell$ be the cutoffs of these two prefixes, respectively, where $\ell\ne0$ may be negative.
  \begin{equation*}
    \begin{aligned}
      & \lambda\cdot\vect{e}_{j} +\sum_{s=1 - \frac{t}{2}}^{s_{j}-\frac{1}{2}}\vect{e}_{j}^{\perp}\paren{s} -\sum_{s=s_{j}+\ell+\frac{1}{2}}^{\frac{t}{2} - 1}\vect{e}_{j}^{\perp}\paren{s}\\
      ={}&\lambda\cdot\vect{e}_{j} +\frac{ \vect{e}_{j}\paren{s_{j}} +\vect{e}_{j}\paren{s_{j} + \ell} -\vect{e}_{j}\paren[\big]{-\frac{t - 1}{2}} -\vect{e}_{j}\paren[\big]{\frac{t - 1}{2}} }{2\sin\paren{\alpha}}\\
      ={}&\frac{ \vect{e}_{j}\paren{s_{j}} +\vect{e}_{j}\paren{s_{j} + \ell} }{2\sin\paren{\alpha}}.
    \end{aligned}
  \end{equation*}
  The two unit vectors have inner product $\cos\paren{2\ell\alpha}$, so the squared norm is
  \begin{equation*}
    \norm[\bigg]{ \frac{ \vect{e}_{j}\paren{s_{j}} +\vect{e}_{j}\paren{s_{j} + \ell} }{2\sin\paren{\alpha}} }^{2} =\frac{2+2\cos\paren{2\ell\alpha}}{4\sin^{2}\paren{\alpha}} =\frac{\cos^{2}\paren{\ell\alpha}}{\sin^{2}\paren{\alpha}}.
  \end{equation*}
  As a result, this mini-selector contributes $\cos^{2}\paren{\ell\alpha}/\sin^{2}\paren{\alpha}$ to the squared norm of the sum of the points in $C^{+}$, and contributes $-\ell$ to $\card{C^{+}}-bN^{12}$.

  For $1\le\abs{\ell}\le t-1$, we have $\abs{\sin\paren{\ell\alpha}}\ge\abs{\ell}\alpha\cos\paren{(t-1)\alpha}$.
  Using $\lambda\sin\paren{\alpha}=\cos\paren{(t-1)\alpha}$, $2(t-1)N^{12}=2(t-1)\paren{\lambda+t-1}<\lambda^{2}$ gives
  \begin{equation*}
    N^{24}\sin^{2}\paren{\ell\alpha}
      \ge\frac{N^{24}}{\lambda^{2}} \paren[\Big]{1-\frac{2(t-1)^{2}}{\lambda^{2}}}\ell^{2}
      \ge\frac{N^{24}}{\lambda^{2}} \paren[\Big]{1-\frac{t-1}{N^{12}}}\ell^{2}
      \ge\frac{N^{12}}{\lambda}\ell^{2}
      \ge\paren[\Big]{1+\frac{1}{N^{12}}}\ell^{2}.
  \end{equation*}

  Write $\ell_{j}$ for the cutoff difference in mini-selector $j$.
  Then $\card{C^{\pm}}=bN^{12}\mp\sum_{j=1}^{b}\ell_{j}$.
  Since some $\ell_{j}$ is nonzero, we have $\sum_{j=1}^{b}\ell_{j}^{2}\ge1$.
  Cauchy--Schwarz and the preceding sine bound give
  \begin{equation*}
    \sum_{j=1}^{b}\sin^{2}\paren{\ell_{j}\alpha}\ge\frac{1+N^{-12}}{N^{24}}\sum_{j=1}^{b}\ell_{j}^{2}\ge\frac{\paren[\big]{\sum_{j=1}^{b}\ell_{j}}^{2}}{bN^{24}}+\frac{1}{N^{36}}.
  \end{equation*}
  By orthogonality,
  \begin{equation*}
    \norm[\Big]{\sum_{\vect{x}\in C^{+}}\vect{x}}^{2}
    =\sum_{j=1}^{b}\frac{\cos^{2}\paren{\ell_{j}\alpha}}{\sin^{2}\paren{\alpha}}
    =\frac{b-\sum_{j=1}^{b}\sin^{2}\paren{\ell_{j}\alpha}}{\sin^{2}\paren{\alpha}}
    \le\frac{\card{C^{+}}\card{C^{-}}}{bN^{24}\sin^{2}\paren{\alpha}}-\frac{1}{N^{36}\sin^{2}\paren{\alpha}}.
  \end{equation*}
  The parallel-axis theorem therefore gives total cost
  \begin{equation*}
      B_{1}-\paren[\Big]{\frac{1}{\card{C^{+}}}+\frac{1}{\card{C^{-}}}}\norm[\Big]{\sum_{\vect{x}\in C^{+}}\vect{x}}^{2}
      \ge{}B_{2}+\frac{1}{N^{36}\sin^{2}\paren{\alpha}}\paren[\Big]{\frac{1}{\card{C^{+}}}+\frac{1}{\card{C^{-}}}}\\
      \ge{}B_{2}+\frac{2\eta}{N^{24}\sin^{2}\paren{\alpha}}>B_{2}+\eta,
  \end{equation*}
  where we use $\frac{1}{\card{C^{+}}}+\frac{1}{\card{C^{-}}}\ge\frac{2}{bN^{12}}$ and $N^{24}\sin^{2}\paren{\alpha}<\paren[\big]{\frac{5}{4}}^{2}<2$.

  Finally, according to \Cref{lem:two-cluster-partition}, the $t^{b}$ prefix-suffix partitions have cost $B_{2}$.
  Repeatedly applying the above modifications therefore shows that every other partition has cost at least $B_{2}+\eta$.
  Combining the above arguments, we derive that these are exactly the optimal two-center partitions, proving \Cref{lem:two-center}.
\end{proof}

\subsubsection{The placement of selectors}

Now, we place $a$ copies of the selector in $\mathbb{R}^{d}$.
Since we will add adjacency constraint points to encode the edge constraints between vertices of different colors in the next subsection, we place the selectors at different origins and rotate them slightly to ensure that these points are served by their designated centers.
Specifically, their origins are equally spaced along the $\hat{\vect{e}}$ axis, and their $2b$-dimensional hyperplanes make the same angle with this axis and differ by small rotations about it.

The selector origins lie on the $\hat{\vect{e}}$ axis at distance $h=4$ between consecutive origins.
Each selector hyperplane makes an angle $\beta=\arcsin\frac{1}{ha^{2}\sqrt{b}}$ with this axis.
Besides, we rotate the hyperplane of selector $i$ by $\theta_{i} = \arcsin\frac{i}{a^{2}}$ about the $\hat{\vect{e}}$ axis.
See \Cref{fig:selector-combination} for an illustration of the placement of selectors.

\input{figures/fig-selector-combination}

Geometrically, fix the $d = 2b + 1$ orthonormal basis vectors $\vect{e}_{1}, \vect{e}_{1}^{\perp}, \ldots, \vect{e}_{b}, \vect{e}_{b}^{\perp}, \hat{\vect{e}}$, and also let $\bar{\vect{e}}$ and $\bar{\vect{e}}^{\perp}$ be the normalized averages of $\{\vect{e}_{j}\}_{j \in [b]}$ and $\{\vect{e}_{j}^{\perp}\}_{j \in [b]}$, respectively.
Recall from \Cref{def:selector} that $X_{0}$ is a selector defined in the $2b$-dimensional subspace perpendicular to $\hat{\vect{e}}$.
For each $i \in [a]$, we take a copy $X_{i}$ of $X_{0}$, index all its local vectors by $i$, and apply the following transformations to the copy and these vectors:
\begin{enumerate}
  \item rotate $X_{i}$ from $\bar{\vect{e}}^{\perp}_{i}$ toward $\bar{\vect{e}}_{i}$ by $\theta_{i}$; and
  \item rotate $X_{i}$ from $\bar{\vect{e}}^{\perp}_{i}$ toward $\hat{\vect{e}}$ by $\pi/2-\beta$; and
  \item translate its origin to $\vect{O}_{i} = h i \cdot \hat{\vect{e}}$.
\end{enumerate}
Formally, we define the transformed averaged and local basis vectors as follows:
\begin{equation}\label{eq:selector-average-vectors}
    \bar{\vect{e}}_{i} ={} \cos\theta_{i} \cdot \bar{\vect{e}} - \sin\theta_{i} \cdot \bar{\vect{e}}^{\perp}, \qquad \bar{\vect{e}}_{i}^{\perp} ={} \sin\beta \cdot \paren[\big]{ \sin\theta_{i} \cdot \bar{\vect{e}} + \cos\theta_{i} \cdot \bar{\vect{e}}^{\perp}} + \cos\beta \cdot \hat{\vect{e}},
  \end{equation}
and its local basis vectors are
\begin{equation*}
  \begin{aligned}
    \vect{e}_{i,j} ={}& \cos\theta_{i} \cdot \paren[\Big]{ \vect{e}_{j} - \frac{1}{\sqrt{b}} \cdot \bar{\vect{e}}} + \sin\theta_{i} \cdot \paren[\Big]{ \vect{e}_{j}^{\perp} - \frac{1}{\sqrt{b}} \cdot \bar{\vect{e}}^{\perp}} + \frac{\bar{\vect{e}}_{i}}{\sqrt{b}}\\
    ={}& \cos\theta_{i} \cdot \vect{e}_{j} + \sin\theta_{i} \cdot \vect{e}_{j}^{\perp} - \frac{2\sin\theta_{i}}{\sqrt{b}} \cdot \bar{\vect{e}}^{\perp},
  \end{aligned}
\end{equation*}
and
\begin{equation*}
  \begin{aligned}
    \vect{e}_{i,j}^{\perp} ={}& -\sin\theta_{i} \cdot \paren[\Big]{ \vect{e}_{j} - \frac{1}{\sqrt{b}} \cdot \bar{\vect{e}}} + \cos\theta_{i} \cdot \paren[\Big]{ \vect{e}_{j}^{\perp} - \frac{1}{\sqrt{b}} \cdot \bar{\vect{e}}^{\perp}} + \frac{1}{\sqrt{b}} \cdot \bar{\vect{e}}_{i}^{\perp}\\
    ={}& -\sin\theta_{i} \cdot \vect{e}_{j} + \cos\theta_{i} \cdot \vect{e}_{j}^{\perp} + \frac{1}{\sqrt{b}} \cdot \paren[\big]{ \bar{\vect{e}}_{i}^{\perp} + \sin\theta_{i} \cdot \bar{\vect{e}} - \cos\theta_{i} \cdot \bar{\vect{e}}^{\perp}}\\
    ={}& -\sin\theta_{i} \cdot \vect{e}_{j} + \cos\theta_{i} \cdot \vect{e}_{j}^{\perp} +\frac{1}{\sqrt{b}} \cdot \paren[\big]{ \paren{1+\sin\beta}\sin\theta_{i} \cdot \bar{\vect{e}} - \paren{1-\sin\beta}\cos\theta_{i} \cdot \bar{\vect{e}}^{\perp} + \cos\beta \cdot \hat{\vect{e}}}.
  \end{aligned}
\end{equation*}
The heavy points of $X_{i}$ are 
\begin{equation*}
    \hat{\vect{e}}_{i}^{\pm} = \vect{O}_{i} \pm \frac{1}{\sqrt{b}} \cdot \bar{\vect{e}}_{i}.
  \end{equation*}
Here, we decompose each basis vector into its projection onto $\span(\bar{\vect{e}},\bar{\vect{e}}^{\perp})$ and its orthogonal component, since the two rotations act differently on these parts.
By the definitions of $\bar{\vect{e}}$ and $\bar{\vect{e}}^{\perp}$ and the orthonormality of the original bases, these projections are $\frac{1}{\sqrt{b}} \cdot \bar{\vect{e}}$ and $\frac{1}{\sqrt{b}} \cdot \bar{\vect{e}}^{\perp}$, respectively.
Subtracting them therefore gives the two orthogonal components in parentheses.
The first rotation rotates the first component toward the second by $\theta_{i}$, giving the cosine and sine terms in the first equalities.
The second rotation fixes these components, so only the transformed projections remain to be added.

Thus, based on the above construction, the set of all selectors is defined as
\begin{equation}\label{eq:selector-union}
    X_{\sel} = \bigcup_{i = 1}^{a} X_{i} = \bigcup_{i = 1}^{a} \paren[\bigg]{\set[\Big]{ \vect{O}_{i} \pm \vect{e}_{i,j}^{\perp}(\ell) : j \in [b],~\ell \in \mathcal{L} } \cup \set[\Big]{ \vect{O}_{i} \pm \frac{1}{\sqrt{b}} \cdot \bar{\vect{e}}_{i} }^{\uplus b\lambda}}.
  \end{equation}
Note that the original selector $X_{0}$ is not included in our construction $X_{\sel}$.
Moreover, the reference centers of selector $X_{i}$ are
\begin{equation}\label{eq:selector-reference-centers}
    \hat{\vect{\mu}}_{i}^{\pm}\paren{\vect{s}} ={} \vect{O}_{i} \pm \frac{r}{\sqrt{b}} \cdot \sum_{j = 1}^{b}\vect{e}_{i,j}\paren{s_{j}}
  \end{equation}
for every state $\vect{s} \in \mathcal{S}^{b}$.

We now show that our placements of the selectors make sure that the reference centers of different selectors are far apart, and the reference centers of the same selector are close to each other.
We use the zero-state $\vect{0} = (0,0,\ldots,0)$ of the prefix-suffix partition as a base to capture the above property.
Note that the zero-state is always a valid state of any selector, as $t$ is an odd integer.

\begin{lemma}
\label{lem:selector-distance}
    For any reference center $\hat{\vect{\mu}}_{i}^{\pm}\paren{\vect{s}}$ at states $\vect{s} \in \mathcal{S}^{b}$, we have
  \begin{itemize}
    \item the distance between $\hat{\vect{\mu}}_{i}^{\pm}\paren{\vect{s}}$ and the zero-state $\hat{\vect{\mu}}_{i}^{\pm}\paren{\vect{0}}$ is at most $rt\alpha$;
    \item the distance between $\hat{\vect{\mu}}_{i}^{\pm}\paren{\vect{s}}$ and any other zero-state-reference center of the different selector $i'$ is at least $\abs{i - i'} h-rt\alpha$.
  \end{itemize}
\end{lemma}

\begin{proof}
  By the definition in Eq.~\eqref{eq:selector-reference-centers} and orthogonality of the mini-selector planes, we have
  \begin{equation*}
    \norm[\Big]{\hat{\vect{\mu}}_{i}^{\pm}\paren{\vect{s}} -\hat{\vect{\mu}}_{i}^{\pm}\paren{\vect{0}}}_{2}^{2} ={}\frac{r^{2}}{b}\cdot \sum_{j = 1}^{b}\norm[\big]{\vect{e}_{i,j}\paren{s_{j}}-\vect{e}_{i,j}}^{2} ={}\frac{4r^{2}}{b}\cdot \sum_{j = 1}^{b}\sin^{2}\paren{\alpha s_{j}} \le r^{2}t^{2}\alpha^{2},
  \end{equation*}
  where we use $\abs{s_{j}}\le\frac{t - 1}{2}$.
  Thus, the first claim follows.

  For the second claim, the zero-state reference centers of selectors $i$ and $i'$ have heights $i h$ and $i' h$, respectively, since $\bar{\vect{e}}_{i}$ and $\bar{\vect{e}}_{i'}$ are perpendicular to $\hat{\vect{e}}$.
  By the first claim, the height of $\hat{\vect{\mu}}_{i}^{\pm}\paren{\vect{s}}$ differs from $i h$ by at most $rt\alpha$.
  Its distance to either zero-state reference center of selector $i'$ is therefore at least
  \begin{equation*}
    \abs{i - i'} h-rt\alpha,
  \end{equation*}
  which proves the second claim.
\end{proof}

Using the structure of the selectors, every vertex in the \mcclique instance can be represented as a state of a mini-selector.
Specifically, we index the vertices of each color $c=(i,j)$ by $\mathcal{S}$.
The vertex with index $s$ is represented by state $s_{j}=s$ of mini-selector $j$ in selector $i$.

\subsection{Adjacency constraints}
\label{sec:adjacency-constraints}

In this subsection, we will add adjacency constraint points to encode the edge constraints between vertices of different colors.
We first observe that every color $c$ can be represented as a pair $(i,j)$, where $i\in[a]$ and $j\in[b]$ are the indices of the selector and mini-selector, respectively.
This means that $c$ is encoded by the $j$th mini-selector of the $i$th selector.

In the instance $(G, q)$ of \mcclique, for each pair of vertices $(v', v'') \in \binom{V(G)}{2}$ with endpoints of different colors $c' = (i', j')$ and $c'' = (i'', j'')$, we will place four points in $\mathbb{R}^{d}$ to encode the adjacency constraint depending on whether $v'$ and $v''$ are adjacent in $G$ or not.
Suppose $v'$ and $v''$ have indices $s'$ and $s''$ in their respective color classes.
Throughout this subsection, we order the two colors lexicographically, i.e., $i' \leq i''$ and $j' < j''$ if $i' = i''$, and fix the pair $(v', v'')$, so that all introduced parameters in the following construction may depend on these two colors $c'$ and $c''$ and their corresponding states $s'$ and $s''$.

Recall that $\hat{\vect{\mu}}_{i'}^{-}(\cdot)$ and $\hat{\vect{\mu}}_{i''}^{+}(\cdot)$ are the negative reference center of selector $i'$ and the positive reference center of selector $i''$, respectively.
We simply denote the two reference centers as $\vect{\mu}^{-}$ and $\vect{\mu}^{+}$ in this subsection.
Our main idea is to place two pairs of points $(\vect{y}^{-}, \vect{y}^{+})$ and $(\vect{z}^{-}, \vect{z}^{+})$ such that, for each pair,
\begin{itemize}
  \item if $v'v'' \notin E(G)$, the two points are coincident and can be assigned together to a nearest designated center, which is either $\vect{\mu}^{-}$ or $\vect{\mu}^{+}$;
  \item if $v'v'' \in E(G)$, the two points are separated by a small distance.
  They are assigned to different designated centers if and only if the two target mini-selectors are in states $s'$ and $s''$, respectively.
  In this case, separating the two points decreases their total cost by $\frac{\gamma}{2}$, up to a small error.
\end{itemize}
Here, we call the two mini-selectors $j'$ of selector $i'$ and $j''$ of selector $i''$ \emph{target mini-selectors} of the adjacency constraint.
The total cost of the four points may still vary by more than $\gamma$ across selector states.
To address this, we place some additional points, called \emph{balance points}, near each selector to cancel the remaining changes in cost as its states vary, up to a small error.
Consequently, the total cost of all adjacency constraint and balance points equals a state-independent constant minus $\gamma$ for each edge between the chosen vertices, up to a small error.

\subsubsection{Key positions for adjacency constraint points}

For ease of presentation, we first introduce a pair of key positions $\vect{y},\vect{z} \in\mathbb{R}^{d}$, such that the two adjacency constraint points $\vect{y}^{\pm}$ will be placed close to $\vect{y}$, and the remaining two points $\vect{z}^{\pm}$ will be placed close to $\vect{z}$.

\begin{itemize}
  \item for any states of the selectors, $\vect{y}$ and $\vect{z}$ are served by either the negative reference center $\vect{\mu}^{-}$ or the positive reference center $\vect{\mu}^{+}$; and
  \item each position's squared distances to these two centers differ by at most a positive $\gamma$, if and only if the two target mini-selectors are in states $s'$ and $s''$, respectively.
\end{itemize}

Based on the above properties, we can define the key positions.

When defining the key positions and the four-point displacements, we evaluate the designated centers at the two target states, with all other mini-selectors in state zero.
\begin{definition}[Key positions]\label{def:key-position}
  Let $\delta=N^{-5}$.
  We call $\vect{y},\vect{z}\in\mathbb{R}^{d}$ \emph{key positions} if they satisfy the following conditions:
  \begin{enumerate}
    \item For the two target mini-selectors,
    \begin{equation}\label{eq:key-first-selector}
      \begin{cases}
        \angles[\big]{\vect{y}-\vect{O}_{i'},\vect{e}_{i',j'}^{\perp}\paren{s'}} = \delta; \\
        \angles[\big]{\vect{z}-\vect{O}_{i'},\vect{e}_{i',j'}^{\perp}\paren{s'}} = -\delta;\\
        \angles[\big]{\vect{y}-\vect{O}_{i''},\vect{e}_{i'',j''}^{\perp}\paren{s''}} =\angles[\big]{\vect{z}-\vect{O}_{i''},\vect{e}_{i'',j''}^{\perp}\paren{s''}} = -t\delta-h\paren{i''-i'}\sqrt{b}\cos\beta;
      \end{cases}
    \end{equation}
    \item For every other mini-selector $(i,j)$ in selectors $i'$ and $i''$,
    \begin{equation}\label{eq:key-other-mini-selectors}
    \angles[\big]{\vect{y}-\vect{O}_{i},\vect{e}_{i,j}^{\perp}}=0, \qquad \angles[\big]{\vect{z}-\vect{O}_{i},\vect{e}_{i,j}^{\perp}}=0;
  \end{equation}
    \item Both key positions are equidistant from the two reference centers:
    \begin{equation}\label{eq:key-equidistance}
    \norm[\big]{\vect{y}-\vect{\mu}^{-}}^{2} =\norm[\big]{\vect{y}-\vect{\mu}^{+}}^{2}, \qquad \norm[\big]{\vect{z}-\vect{\mu}^{-}}^{2} =\norm[\big]{\vect{z}-\vect{\mu}^{+}}^{2};
  \end{equation}
    \item Both key positions have bounded norms:
    \begin{equation}\label{eq:key-distance-axis}
      \begin{cases}
        \norm[\big]{\vect{y}-\angles[\big]{\vect{y},\hat{\vect{e}}}\cdot\hat{\vect{e}}} \le N^{3}\paren{\delta+i''-i'}; \\
        \norm[\big]{\vect{z}-\angles[\big]{\vect{z},\hat{\vect{e}}}\cdot\hat{\vect{e}}} \le N^{3}\paren{\delta+i''-i'},\\
        \abs[\big]{\angles[\big]{\vect{y},\hat{\vect{e}}}-\frac{h}{2}\paren{i'+i''}} \le\frac{1}{N}; \\
        \abs[\big]{\angles[\big]{\vect{z},\hat{\vect{e}}}-\frac{h}{2}\paren{i'+i''}} \le\frac{1}{N}.
      \end{cases}
    \end{equation}
  \end{enumerate}
\end{definition}

Under the prescribed placement, the first two conditions are designed to ensure that the key positions are served by either $\vect{\mu}^{-}$ or $\vect{\mu}^{+}$.
Specifically, the two inner-product conditions ensure that the key positions are close to the two target mini-selectors, and far from all other mini-selectors.
The coefficients $\delta$ and $t\delta$ provide a positional representation of the two states at different scales, so that their contributions cannot cancel when either state is incorrect.
Moreover, the term $h\paren{i''-i'}\sqrt{b}\cos\beta$ accounts for the height difference between the two selectors.
Together with the inclination $\beta$, it prevents either key position from being served by any other reference center.
The third condition ensures that each key position has the same cost for both reference centers.
This indicates that when the corresponding vertices are adjacent, we can put two points at each key position, and shifting each pair slightly in opposite directions yields a total reward of $\gamma$, up to a small error, when both target states are selected.
The fourth condition ensures that both key positions have polynomially bounded coordinates.

\begin{lemma}[Existence of key positions]\label{lem:fan-routing}
  There exists a pair of key positions $\vect{y},\vect{z}$ with $\norm{\vect{y}},\norm{\vect{z}}\le N^{3}$.
  Given the defining coefficients, such a pair can be found using polynomially many arithmetic operations.
  If $i'<i''$, then, for each $i\in\set{i',i''}$,
  \begin{equation*}
    \norm{\vect{y}-\vect{O}_{i}},\, \norm{\vect{z}-\vect{O}_{i}} \le13a^{2}\sqrt{b}\paren{i''-i'}.
  \end{equation*}
  If $i'=i''$, then both quantities are at most $N\delta$.
\end{lemma}

\begin{proof}
  When the two target mini-selectors belong to the same selector, i.e., $i'=i''$, their planes are orthogonal.
  Thus, the positions
  \begin{equation*}
    \vect{y} ={}\vect{O}_{i'}+\delta\cdot\vect{e}_{i',j'}^{\perp}\paren{s'} -t\delta\cdot\vect{e}_{i',j''}^{\perp}\paren{s''}, \qquad \vect{z} ={}\vect{O}_{i'}-\delta\cdot\vect{e}_{i',j'}^{\perp}\paren{s'} -t\delta\cdot\vect{e}_{i',j''}^{\perp}\paren{s''}
  \end{equation*}
  satisfy the first two conditions in Eqs.~\eqref{eq:key-first-selector}--\eqref{eq:key-other-mini-selectors} in \Cref{def:key-position}.
  Both displacements from $\vect{O}_{i'}$ are orthogonal to $\vect{\mu}^{\pm}-\vect{O}_{i'}$.
  Consequently, either position has distance $\sqrt{r^{2}+(1+t^{2})\delta^{2}}$ from either reference center, and
  \begin{equation*}
    \norm{\vect{y}-\vect{O}_{i'}} =\norm{\vect{z}-\vect{O}_{i'}} =\delta\sqrt{1+t^{2}}\le N\delta.
  \end{equation*}
  The distance from either position to the $\hat{\vect{e}}$ axis and their height difference from $hi'$ are therefore at most $N\delta$.
  These bounds imply the fourth condition in Eq.~\eqref{eq:key-distance-axis}, since $N\delta=N^{-4}\le1/N$, and they give the asserted bounds relative to the designated origins.
  Moreover, $\norm{\vect{y}},\norm{\vect{z}}\le ha+N\delta<N^{3}$.

  We now consider distinct selectors, so that $i'<i''$ and $a\ge2$.
  We temporarily set $\delta=s'=s''=0$, so that the two equation systems for $\vect{y}$ and $\vect{z}$ coincide.
  We first solve this simplified system and then restore the prescribed states and $\delta$ by a perturbation argument.
  The first two inner-product conditions in Eqs.~\eqref{eq:key-first-selector}--\eqref{eq:key-other-mini-selectors} give
  \begin{equation*}
    \angles{\vect{y}-\vect{O}_{i'},\vect{e}_{i',j}^{\perp}}=0,\qquad
    \angles{\vect{y}-\vect{O}_{i''},\vect{e}_{i'',j}^{\perp}}
      =\begin{cases}
        0,&j\ne j'',\\
        -h\paren{i''-i'}\sqrt{b}\cos\beta,&j=j'',
      \end{cases}
    \qquad j\in[b].
  \end{equation*}
  Since $\vect{\mu}^{-}=hi'\cdot\hat{\vect{e}}-r\cdot\bar{\vect{e}}_{i'}$ and $\vect{\mu}^{+}=hi''\cdot\hat{\vect{e}}+r\cdot\bar{\vect{e}}_{i''}$, the equal-distance condition in Eq.~\eqref{eq:key-equidistance} is equivalent to
  \begin{equation*}
    \angles[\big]{\vect{y}, h\paren{i''-i'}\cdot\hat{\vect{e}} +r\cdot\paren{\bar{\vect{e}}_{i'}+\bar{\vect{e}}_{i''}}} =\frac{h^{2}}{2}\paren[\big]{i''^{2}-i'^{2}}.
  \end{equation*}

  To show existence, replace the $b$ equations for each selector by their normalized sum and their $b-1$ normalized difference combinations.
  This is an orthogonal row transformation, and the difference pairs involve mutually orthogonal two-dimensional coordinate spaces.
  Specifically, we use the following orthonormal basis
  \begin{equation*}
    \set[\bigg]{ \frac{\sum_{\ell=1}^{j}\vect{e}_{\ell}-j\cdot\vect{e}_{j+1}}{\sqrt{j(j+1)}}, \frac{\sum_{\ell=1}^{j}\vect{e}_{\ell}^{\perp}-j\cdot\vect{e}_{j+1}^{\perp}}{\sqrt{j(j+1)}}:j\in[b-1]} \cup\set{\bar{\vect{e}},\bar{\vect{e}}^{\perp},\hat{\vect{e}}},
  \end{equation*}
  consisting of $b-1$ pairs of difference vectors and a group of the last three vectors $\bar{\vect{e}},\bar{\vect{e}}^{\perp},\hat{\vect{e}}$.
  Each difference vector in the first $b - 1$ pairs has norm one, since the squared norm of its numerator is $j+j^{2}=j(j+1)$.

  Distinct difference vectors within either family are orthogonal by cancellation.
  Vectors formed from $\vect{e}_{\ell}$ are orthogonal to those formed from $\vect{e}_{\ell}^{\perp}$.
  The coefficients of each difference sum to zero, so it is also orthogonal to its corresponding averaged vector.
  All difference vectors are perpendicular to $\hat{\vect{e}}$, and the last three basis vectors are orthonormal.

  Write the transformed system in this basis as $\vect{A}\vect{y}=\vect{c}$, identifying $\vect{y}$ with its coordinate vector.
  By the local basis formulas, the averaged-vector terms cancel in each difference combination, leaving only the corresponding two basis directions.
  The two normalized sum equations and the equal-distance equation involve only the last three basis vectors.
  Ordering the equations accordingly, we obtain
  \begin{equation*}
    \vect{A}=\operatorname{diag}\paren{\vect{A}_{1},\vect{A}_{2},\ldots,\vect{A}_{b}}.
  \end{equation*}
  The first $b-1$ blocks are $2\times2$ matrices corresponding to the difference pairs, and the last block is a $3\times3$ matrix corresponding to the last three basis vectors.
  We partition $\vect{c}$ into the corresponding column blocks $\vect{c}_{1},\vect{c}_{2},\ldots,\vect{c}_{b}$.
  
  By the construction of each selector and the definition of $\vect{e}_{i,j}$ and $\vect{e}_{i,j}^{\perp}$, the first $b-1$ blocks are
  \begin{equation*}
    \vect{A}_{i} = \begin{bmatrix}
      -\sin\theta_{i'}&\cos\theta_{i'}\\
      -\sin\theta_{i''}&\cos\theta_{i''}
    \end{bmatrix}, \quad \forall i \in [b-1],
  \end{equation*}
  whose determinant is $\sin\paren{\theta_{i''}-\theta_{i'}}>0$.
  The remaining three conditions involve only $\bar{\vect{e}},\bar{\vect{e}}^{\perp},\hat{\vect{e}}$ and have coefficient matrix
  \begin{equation*}
    \vect{A}_{b} = 
    \begin{bmatrix}
      \sin\beta\sin\theta_{i'}&\sin\beta\cos\theta_{i'}&\cos\beta\\
      \sin\beta\sin\theta_{i''}&\sin\beta\cos\theta_{i''}&\cos\beta\\
      r\paren{\cos\theta_{i'}+\cos\theta_{i''}}&
        -r\paren{\sin\theta_{i'}+\sin\theta_{i''}}&h\paren{i''-i'}
    \end{bmatrix}.
  \end{equation*}
  The first two entries of the last row can be eliminated using the difference of the first two rows.
  Expanding along the last row gives determinant
  \begin{equation*}
    -h\paren{i''-i'}\sin^{2}\beta\sin\paren{\theta_{i''}-\theta_{i'}}.
  \end{equation*}
  Thus every block is nonsingular, and hence so is $\vect{A}$.
  Since the transformations are invertible, the original system has a unique solution.

  From now on, we bound the norm of the simplified solution $\vect{y}=\vect{z}$ (with $\delta=s'=s''=0$).
  Specifically, we bound 
  \begin{equation*}
    \norm{\vect{y}}^{2} = \sum_{j = 1}^{b} \norm[\big]{\vect{A}_{j}^{-1} \vect{c}_{j}}^{2}.
  \end{equation*}

  We first consider the norm of $\vect{c}_{j}$ for $j \in [b-1]$.
  By the definition of key positions in~\Cref{def:key-position}, we have
  \begin{equation*}
    \norm{\vect{c}_{j}}
        =\begin{cases}
         \frac{h\paren{i''-i'}\sqrt{b}\cos\beta}{\sqrt{j(j+1)}},&j''\le j;\\
         j \cdot \frac{h\paren{i''-i'}\sqrt{b}\cos\beta}{\sqrt{j(j+1)}},&j''=j+1;\\
        0,&j''>j+1.
      \end{cases}
  \end{equation*}
  It follows that
  \begin{equation*}
    \sum_{j = 1}^{b - 1} \norm[\big]{\vect{A}_{j}^{-1}\vect{c}_{j}}^{2}
    = \sum_{j=1}^{b-1} \frac{\norm{\vect{c}_{j}}^{2}}{\sin^{2}\paren{\theta_{i''}-\theta_{i'}}}
    = \frac{h^{2}\paren{i''-i'}^{2}(b-1)\cos^{2}\beta}{\sin^{2}\paren{\theta_{i''}-\theta_{i'}}}.
  \end{equation*}

  We next consider the last block.
  Summing the equations for either selector and dividing by $\sqrt{b}$ gives
  \begin{equation*}
    \angles{\vect{y},\bar{\vect{e}}_{i'}^{\perp}}
    =\angles{\vect{y},\bar{\vect{e}}_{i''}^{\perp}}
    =hi'\cos\beta.
  \end{equation*}
  Using the expressions for the rotated vectors in Eq.~\eqref{eq:selector-average-vectors}, we obtain
  \begin{equation*}
    \bar{\vect{e}}_{i''}^{\perp}-\bar{\vect{e}}_{i'}^{\perp}
    =\sin\beta\tan\paren[\big]{\frac{\theta_{i''}-\theta_{i'}}{2}}
      \cdot\paren{\bar{\vect{e}}_{i'}+\bar{\vect{e}}_{i''}}.
  \end{equation*}
  Hence $\angles{\vect{y},\bar{\vect{e}}_{i'}+\bar{\vect{e}}_{i''}}=0$, and the equal-distance equation gives
  \begin{equation*}
    \angles{\vect{y},\hat{\vect{e}}}
    =\frac{h}{2}\paren{i'+i''}.
  \end{equation*}
  For the inverse bounds and the perturbation argument, we divide both sides of the equal-distance equation by the norm of its coefficient vector.
  Since $\sin^{2}\beta=1/(h^{2}a^{4}b)$, $r<1$, and $i''-i'\ge1$, the absolute determinant of the normalized three-dimensional block satisfies
  \begin{equation*}
      \frac{h\paren{i''-i'}\sin^{2}\beta
        \sin\paren{\theta_{i''}-\theta_{i'}}}
        {\norm[\big]{
          h\paren{i''-i'}\cdot\hat{\vect{e}}
          +r\cdot\paren{\bar{\vect{e}}_{i'}+\bar{\vect{e}}_{i''}}}}
      \ge{}\frac{\sin\paren{\theta_{i''}-\theta_{i'}}}
        {h\sqrt{h^{2}+4}a^{4}b}
      >\frac{\sin\paren{\theta_{i''}-\theta_{i'}}}{20a^{4}b}.
  \end{equation*}
  We also have
  \begin{equation*}
      \sin\paren{\theta_{i''}-\theta_{i'}}
      ={}\frac{\sin\theta_{i''}
        -\sin\theta_{i'}\cos\paren{\theta_{i''}-\theta_{i'}}}
        {\cos\theta_{i'}}
      \ge{}\sin\theta_{i''}-\sin\theta_{i'}
      =\frac{i''-i'}{a^{2}}
      \ge\frac{1}{a^{2}}.
  \end{equation*}
  Each entry of the inverse of a two-dimensional block has absolute value at most $1/\sin\paren{\theta_{i''}-\theta_{i'}}$, so its inverse norm is at most $2/\sin\paren{\theta_{i''}-\theta_{i'}}\le2a^{2}$.
  The three-dimensional block has unit rows, so every two-by-two submatrix has determinant of absolute value at most $1$.
  Thus, each entry of its inverse has absolute value at most the reciprocal of the absolute value of its determinant.
  Its inverse norm is therefore at most $60a^{4}b/\sin\paren{\theta_{i''}-\theta_{i'}}\le60a^{6}b$.
  Consequently, the inverse norm of the full coefficient matrix is at most $60a^{6}b$.

  The vector $\vect{y}-\frac{h}{2}\paren{i'+i''}\cdot\hat{\vect{e}}$ is orthogonal to both $\hat{\vect{e}}$ and $\bar{\vect{e}}_{i'}+\bar{\vect{e}}_{i''}$.
  Thus, the projection of $\vect{y}$ onto $\span\paren{\bar{\vect{e}},\bar{\vect{e}}^{\perp}}$ points in the direction of $-\paren{\bar{\vect{e}}_{i'}^{\perp}+\bar{\vect{e}}_{i''}^{\perp}-2\cos\beta\cdot\hat{\vect{e}}}$.
  Since $a\ge2$, we have $0<\theta_{i''}-\theta_{i'}\le\frac{\pi}{6}$.
  Using $h=4$ and $\sin\beta=1/(4a^{2}\sqrt{b})$, the normalized sum equations give the norm of this projection as
  \begin{equation*}
    \frac{\abs[\big]{\angles[\big]{\vect{y},\bar{\vect{e}}_{i'}^{\perp}+\bar{\vect{e}}_{i''}^{\perp}-2\cos\beta\cdot\hat{\vect{e}}}}}
        {\norm[\big]{\bar{\vect{e}}_{i'}^{\perp}+\bar{\vect{e}}_{i''}^{\perp}-2\cos\beta\cdot\hat{\vect{e}}}}
      %={}\frac{h\paren{i''-i'}\cos\beta}{2\sin\beta\cos\paren[\big]{\frac{\theta_{i''}-\theta_{i'}}{2}}}
      ={}\frac{2ha^{2}\sqrt{b}\paren{i''-i'}\cos\beta}{\cos\paren[\big]{\frac{\theta_{i''}-\theta_{i'}}{2}}}
      <9a^{2}\sqrt{b}\paren{i''-i'}.
  \end{equation*}
  By orthogonality, we obtain
  \begin{equation*}
    \norm[\big]{\vect{A}_{b}^{-1}\vect{c}_{b}}^{2}
    <\frac{h^{2}\paren{i'+i''}^{2}}{4}+81a^{4}b\paren{i''-i'}^{2}.
  \end{equation*}
  Hence,
  \begin{equation*}
    \norm{\vect{y}}^{2} < 100a^{4}b\paren{i''-i'}^{2} + \frac{h^{2}\paren{i'+i''}^{2}}{4}.
  \end{equation*}
  We have shown that the height of $\vect{y}$ is $\angles{\vect{y},\hat{\vect{e}}}=\frac{h}{2}\paren{i'+i''}$.
  Its squared distance from the midpoint of the two origins is bounded by
  \begin{equation*}
    \norm[\Big]{\vect{y}-\frac{h}{2}\paren{i'+i''}\cdot\hat{\vect{e}}}^{2} 
    <\paren[\big]{\paren{9a^{2}\sqrt{b}}^{2}+16a^{4}b}\paren{i''-i'}^{2} <100a^{4}b\paren{i''-i'}^{2}.
  \end{equation*}
  
  We now restore $\delta$ and the prescribed states $s',s''$.
  Only the two target inner-product equations in Eq.~\eqref{eq:key-first-selector} and the normalized equal-distance equation obtained from Eq.~\eqref{eq:key-equidistance} change.
  Each target normal changes by norm at most $t\alpha$, and the vector joining the reference centers changes by norm at most $2rt\alpha$, by \Cref{lem:selector-distance}.
  Its original norm is at least $h\paren{i''-i'}$, so its normalized direction changes by at most $4rt\alpha/\paren{h\paren{i''-i'}}\le t\alpha$.
  The full coefficient matrix therefore changes by norm at most $2t\alpha$.
  The product of this bound and the inverse bound is less than $1/2$, since $120a^{6}bt\alpha<N^{6}\alpha<\frac{1}{2}$.
  Thus the restored system is nonsingular, with inverse norm at most $120a^{6}b$.

  To bound the change in its solution, center both systems at $\frac{h}{2}\paren{i'+i''}\cdot\hat{\vect{e}}$.
  The right-hand side of either target equation changes by its prescribed $\delta$ term and by at most $h\paren{i''-i'}t^{2}\alpha^{2}/\paren{4\sqrt{b}}$.
  This follows because $\vect{e}_{i,j}$ is horizontal and the height component of $\vect{e}_{i,j}^{\perp}\paren{s}$ is $\cos(2s\alpha)\cos\beta/\sqrt{b}$.
  The centered equal-distance equation is
  \begin{equation*}
    \angles[\Big]{\vect{y}-\frac{h}{2}\paren{i'+i''}\cdot\hat{\vect{e}}, \vect{\mu}^{+}-\vect{\mu}^{-}} =\frac{h\paren{i''-i'}}{2} \cdot\angles[\big]{\vect{\mu}^{+}+\vect{\mu}^{-} -\vect{O}_{i'}-\vect{O}_{i''},\hat{\vect{e}}}.
  \end{equation*}
  Its normalized right-hand side changes from zero by at most $2rt\alpha$.
  Using $t\alpha<1/2$ and the simplified solution bound above, the norm of the residual obtained by substituting that solution into the restored system is therefore at most
  \begin{equation*}
    2t\delta+ \paren[\big]{20a^{2}\sqrt{b}\paren{i''-i'}+ \frac{i''-i'+2}{\sqrt{b}}}t\alpha \le2t\delta+21a^{2}\sqrt{b}\paren{i''-i'}t\alpha.
  \end{equation*}
  Multiply this residual by the restored inverse bound and divide by $a^{2}\sqrt{b}\paren{i''-i'}$.
  Using $N=abt$ and $t\ge3$, the relative displacement is at most
  \begin{equation*}
    120a^{6}b\paren[\bigg]{\frac{2t\delta}{a^{2}\sqrt{b}\paren{i''-i'}}+21t\alpha} <11\paren[\big]{N^{4}\delta+N^{6}\alpha} <\frac{11}{N}+\frac{22}{N^{6}}<2.
  \end{equation*}
  Combining this estimate with the simplified bound $10a^{2}\sqrt{b}\paren{i''-i'}$ gives
  \begin{equation*}
    \norm[\Big]{\vect{y}-\frac{h}{2}\paren{i'+i''}\cdot\hat{\vect{e}}} <12a^{2}\sqrt{b}\paren{i''-i'}.
  \end{equation*}

  For the height, we use the equations directly rather than the full displacement bound.
  Solving the two target equations in Eq.~\eqref{eq:key-first-selector} for their unrotated inner products and using
  $1/\cos(2s\alpha)\le2$, $\abs{\tan(2s\alpha)}\le2t\alpha$, and
  $1/\cos(2s\alpha)-1\le t^{2}\alpha^{2}$ gives
  \begin{equation*}
    \begin{aligned}
      &\abs[\big]{\angles{\vect{y}-\vect{O}_{i'},\vect{e}_{i',j'}^{\perp}}} +\abs[\Big]{\angles{\vect{y}-\vect{O}_{i''},\vect{e}_{i'',j''}^{\perp}} +h\paren{i''-i'}\sqrt{b}\cos\beta}\\
      \le{}&2(t+1)\delta+48a^{2}\sqrt{b}\paren{i''-i'}t\alpha +4\paren{i''-i'}\sqrt{b}\,t^{2}\alpha^{2}\\
      \le{}&4t\delta+50a^{2}\sqrt{b}\paren{i''-i'}t\alpha.
    \end{aligned}
  \end{equation*}
  All other unrotated equations in Eq.~\eqref{eq:key-other-mini-selectors} are unchanged.
  Subtracting the two normalized sum equations therefore yields
  \begin{equation*}
    \abs[\Bigg]{\angles[\Bigg]{ \vect{y}-\frac{h}{2}\paren{i'+i''}\cdot\hat{\vect{e}}, \frac{\bar{\vect{e}}_{i'}+\bar{\vect{e}}_{i''}}{2\cos\paren[\big]{\frac{\theta_{i''}-\theta_{i'}}{2}}}}} \le{}\frac{4t\delta+50a^{2}\sqrt{b}\paren{i''-i'}t\alpha}{2\sqrt{b}\sin\beta\sin\paren[\big]{\frac{\theta_{i''}-\theta_{i'}}{2}}} \le{}\frac{16a^{4}t\delta}{i''-i'}+200a^{6}\sqrt{b}\,t\alpha.
  \end{equation*}
  In the centered equal-distance equation, replacing the joining vector by its simplified value changes the left-hand side by at most
  $2rt\alpha\cdot12a^{2}\sqrt{b}\paren{i''-i'}$.
  Dividing that equation by $h\paren{i''-i'}$ consequently shows that
  \begin{equation*}
    \begin{aligned}
      \abs[\Big]{\angles[\big]{\vect{y},\hat{\vect{e}}}-\frac{h}{2}\paren{i'+i''}} &\le\frac{8a^{4}t\delta}{\sqrt{b}\paren{i''-i'}^{2}} +\frac{100a^{6}t\alpha}{i''-i'}+rt\alpha+6a^{2}t\alpha\\
      &\le\frac{8a^{4}t\delta}{\sqrt{b}\paren{i''-i'}^{2}} +\frac{102a^{6}t\alpha}{i''-i'}\\
      &<\frac{N^{4}\delta}{3}+\frac{N^{6}\alpha}{2} <\frac{1}{3N}+\frac{1}{N^{6}}<\frac{1}{N}.
    \end{aligned}
  \end{equation*}
  This is the required height bound in Eq.~\eqref{eq:key-distance-axis}.
  The horizontal bound in Eq.~\eqref{eq:key-distance-axis} follows from
  \begin{equation*}
    \norm[\big]{\vect{y}-\angles[\big]{\vect{y},\hat{\vect{e}}}\cdot\hat{\vect{e}}} <12a^{2}\sqrt{b}\paren{i''-i'} \le\frac{4N^{3}}{9}\paren{i''-i'} <N^{3}\paren{\delta+i''-i'}.
  \end{equation*}
  The same argument applies to $\vect{z}$, whose first target equation has the opposite sign of $\delta$.

  For either designated origin, the centered bound gives
  \begin{equation*}
    \norm{\vect{y}-\vect{O}_{i}},\, \norm{\vect{z}-\vect{O}_{i}} \le\paren[\big]{12a^{2}\sqrt{b}+2}\paren{i''-i'} \le13a^{2}\sqrt{b}\paren{i''-i'}.
  \end{equation*}
  Finally, we derive that
  \begin{equation*}
    \norm{\vect{y}},\norm{\vect{z}} <12a^{2}\sqrt{b}\paren{i''-i'}+ha \le\frac{4}{9}N^{3}+\frac{4}{3}N<N^{3}.
  \end{equation*}
  The positions within one selector are explicit, and Gaussian elimination solves the two systems for distinct selectors, with their common coefficient matrix, in polynomial time.
\end{proof}

\subsubsection{Adjacency constraint points}

Using the key positions constructed above, we now place four adjacency constraint points $\vect{y}^{-}$, $\vect{y}^{+}$, $\vect{z}^{-}$, and $\vect{z}^{+}$ depending on whether the corresponding vertices are adjacent in $G$ or not.
Let $\mathbbm{1}_{\set{v'v''\in E(G)}}$ be the indicator function of whether $v'v''$ is an edge in $G$.
We define the four points as
\begin{equation}\label{eq:adjacency-points}
    \left\{
    \begin{aligned}
      &\vect{y}^{\pm} = \vect{y} \pm \mathbbm{1}_{\set{v'v''\in E(G)}} \cdot \frac{\gamma}{4} \cdot\frac{\vect{\mu}^{+}-\vect{\mu}^{-}}{\norm[\big]{\vect{\mu}^{+}-\vect{\mu}^{-}}^{2}};\\
      &\vect{z}^{\pm} = \vect{z} \pm \mathbbm{1}_{\set{v'v''\in E(G)}} \cdot \frac{\gamma}{4} \cdot\frac{\vect{\mu}^{+}-\vect{\mu}^{-}}{\norm[\big]{\vect{\mu}^{+}-\vect{\mu}^{-}}^{2}},
    \end{aligned}
    \right.,
  \end{equation}
where 
\begin{equation}\label{eq:reward-scale}
    \gamma=\frac{\alpha r\delta}{\sqrt{b}}.
  \end{equation}
In the above formulas defining these four points, we mention that the reference centers rely on the  states $s'$ and $s''$, respectively.
Two pairs of points are placed at the key positions, and they are separated by a small distance if and only if the corresponding vertices are adjacent.
Thus, each candidate vertex pair contributes exactly four points, independently of whether it is an edge.
See \Cref{fig:constraint-lines} for an illustration.

\input{figures/fig-constraint-lines}

After defining the adjacency constraint points, we analyze their assignments among the reference centers.
We use $\vect{S}=(s_{i,j})_{i\in[a],j\in[b]} \in \mathcal{S}^{a \times b}$ to denote the states of all selectors, where $\vect{s}_{i}=(s_{i,1},s_{i,2},\ldots,s_{i,b})$ is the state of selector $i$.
The corresponding reference centers are $M(\vect{S})=\set[\big]{\hat{\vect{\mu}}_{i}^{\pm}\paren{\vect{s}_{i}}:i\in[a]}$.

\begin{lemma}[Assignments of adjacency constraint points]\label{lem:fan-routing-bounds}
  For any state $\vect{S}\in \mathcal{S}^{a \times b}$ of all selectors, the four adjacency constraint points $\vect{y}^{\pm}, \vect{z}^{\pm}$ have the following assignments.
  \begin{itemize}
    \item Each of the four adjacency constraint points is assigned to either $\vect{\mu}^{-}$ or $\vect{\mu}^{+}$.
    \item If $v'v''\notin E(G)$, the two points in each pair are assigned together to a nearest designated center.
    \item If $v'v''\in E(G)$, the two points in each pair are assigned to different designated centers if and only if the target mini-selectors of colors $c'$ and $c''$ are in states $s'$ and $s''$, respectively.
  \end{itemize}
\end{lemma}

\begin{proof}
  Let $\vect{\mu}^{-}$ and $\vect{\mu}^{+}$ denote the negative and positive reference centers of selectors $i'$ and $i''$ at the states $\vect{S}\in \mathcal{S}^{a \times b}$, respectively.
  We assign the two points of each coincident pair together, breaking nearest-center ties consistently.
  Every reference center is within distance $r\le1$ of its origin, and changing its states from zero moves it by at most $rt\alpha$, by \Cref{lem:selector-distance}.

  First suppose that the two target mini-selectors belong to the same selector.
  Their explicit key positions satisfy
  \begin{equation*}
    \norm{\vect{y}-\vect{O}_{i'}}= \norm{\vect{z}-\vect{O}_{i'}}= \delta\sqrt{1+t^{2}}\le\frac{4}{3}t\delta<\frac{1}{4}.
  \end{equation*}
  Their distances to either of their own reference centers are at most $5/4$, whereas their distances to reference centers of other selectors exceed $h-5/4$.
  The squared-distance gap is therefore at least $(h-5/4)^{2}-(5/4)^{2}=6$.

  Now suppose that $i'<i''$.
  For the following comparison, temporarily set $\delta=s'=s''=0$ and put all reference centers in state zero.
  The two key positions then coincide.
  Summing the inner-product equations over each selector and dividing by $\sqrt{b}$ gives
  \begin{equation*}
    \angles{\vect{y},\bar{\vect{e}}_{i'}^{\perp}} =\angles{\vect{y},\bar{\vect{e}}_{i''}^{\perp}} =hi'\cos\beta.
  \end{equation*}
  The equal-distance equation is
  \begin{equation*}
    \angles[\big]{\vect{y},h(i''-i')\cdot\hat{\vect{e}} +r\cdot(\bar{\vect{e}}_{i'}+\bar{\vect{e}}_{i''})} =\frac{h^{2}}{2}\paren[\big]{i''^{2}-i'^{2}}.
  \end{equation*}
  Only the component in $\span(\bar{\vect{e}},\bar{\vect{e}}^{\perp},\hat{\vect{e}})$ enters comparisons between zero-state centers.
  The radius bound and the definition of $\beta$ give
  \begin{equation*}
    1-\frac{1}{2a^{2}}\le\frac{r\cot\beta}{ha^{2}}\le1.
  \end{equation*}
  Also, for every $i\in[a]$, we have $0 < \theta_{i} \leq \theta_{a} = \arcsin\paren{\frac{1}{a}}\leq \frac{\pi}{6}$.
  The two denominator cosines satisfy
  \begin{equation*}
    \cos\paren[\big]{\frac{\theta_{i''}-\theta_{i'}}{2}}\cos\paren[\big]{\frac{\theta_{i}+\theta_{i'}}{2}}\ge\cos\paren[\big]{\frac{\theta_{i}+\theta_{i''}}{2}}\ge\cos\theta_{a}=\sqrt{1-\frac{1}{a^{2}}}.
  \end{equation*}
  The numerator cosine satisfies
  \begin{equation*}
    \cos\paren[\big]{\frac{\theta_{i}-\theta_{i''}}{2}}\ge\cos\paren[\big]{\frac{\theta_{a}}{2}}\ge\cos^{2}\paren[\big]{\frac{\theta_{a}}{2}}=\frac{1+\cos\theta_{a}}{2}\ge1-\frac{1}{2a^{2}}.
  \end{equation*}
  Since the product of the denominator cosines is at most $1$, the radius bound gives
  \begin{equation*}
    1-\frac{1}{a^{2}}\le\paren[\Big]{1-\frac{1}{2a^{2}}}^{2}\leq \frac{r\cot\beta\cos\paren[\bigg]{\frac{\theta_{i}-\theta_{i''}}{2}}}{ha^{2}\cos\paren[\big]{\frac{\theta_{i''}-\theta_{i'}}{2}} \cos\paren[\big]{\frac{\theta_{i}+\theta_{i'}}{2}}}\leq\frac{1}{\sqrt{1-\frac{1}{a^{2}}}}\le1+\frac{1}{a^{2}}.
  \end{equation*}
  By definition of the average vectors, $\bar{\vect{e}}_{i}-\bar{\vect{e}}_{i'}=-2\sin(\frac{\theta_{i}-\theta_{i'}}{2}) \cdot (\sin(\frac{\theta_{i}+\theta_{i'}}{2})\cdot \bar{\vect{e}}+\cos(\frac{\theta_{i}+\theta_{i'}}{2})\cdot\bar{\vect{e}}^{\perp})$.
  Thus, solving these three equations and using the average-vector formulas yields
  \begin{equation*}
    2r\angles[\big]{\vect{y},\bar{\vect{e}}_{i}-\bar{\vect{e}}_{i'}} =h(i''-i')(i-i') \frac{r\cot\beta\cos\paren[\big]{\frac{\theta_{i}-\theta_{i''}}{2}}}{a^{2}\cos\paren[\big]{\frac{\theta_{i''}-\theta_{i'}}{2}} \cos\paren[\big]{\frac{\theta_{i}+\theta_{i'}}{2}}}.
  \end{equation*}
  The fraction belongs to $[h(1-\frac{1}{a^{2}}),h(1+\frac{1}{a^{2}})]$.
  Expanding the squared distances consequently gives, for $i\ne i'$,
  \begin{equation*}
    \norm[\big]{\vect{y}-hi\cdot\hat{\vect{e}}+r\cdot\bar{\vect{e}}_{i}}^{2} -\norm[\big]{\vect{y}-hi'\cdot\hat{\vect{e}}+r\cdot\bar{\vect{e}}_{i'}}^{2} \ge16(i-i')^{2}-4\abs{i-i'}.
  \end{equation*}
  Here $\frac{i''-i'}{a^{2}}\le \frac{1}{4}$.
  Positive-center comparisons similarly have lower bound $16(i-i'')^{2}-4\abs{i-i''}$.

  Restore $\delta$ and the prescribed target states $s',s''$.
  For either actual key position, the sum of the absolute errors in the two average-vector equations is at most
  \begin{equation*}
    \frac{(t+1)\delta}{\sqrt{b}} +26a^{2}(i''-i')t\alpha.
  \end{equation*}
  Indeed, the prescribed changes $\pm\delta$ and $-t\delta$ contribute at most $\frac{\delta}{\sqrt{b}}+\frac{t\delta}{\sqrt{b}}=\frac{(t+1)\delta}{\sqrt{b}}$ after averaging.
  Each target direction changes by norm at most $t\alpha$, while the key position is within $13a^{2}\sqrt{b}(i''-i')$ of its corresponding origin.
  Thus the first target contributes at most
  \begin{equation*}
    \frac{1}{\sqrt{b}}\cdot\norm[\big]{\vect{y}-\vect{O}_{i'}}\cdot\norm[\big]{\vect{e}_{i',j'}^{\perp}\paren{s'}-\vect{e}_{i',j'}^{\perp}}\le13a^{2}(i''-i')t\alpha.
  \end{equation*}
  The second target satisfies the same bound, giving a total of $26a^{2}(i''-i')t\alpha$.
  The argument for $\vect{z}$ is identical.
  By \Cref{def:key-position}, the height changes by at most $\frac{1}{N}$.
  The vectors $\bar{\vect{e}}_{i'}+\bar{\vect{e}}_{i''}$ and $\bar{\vect{e}}_{i'}^{\perp}+\bar{\vect{e}}_{i''}^{\perp}-2\cos\beta\cdot\hat{\vect{e}}$ are perpendicular and span $\span\paren{\bar{\vect{e}},\bar{\vect{e}}^{\perp}}$.
  Subtracting and adding the two average-vector equations bounds the sum of the absolute coordinate changes along their normalized directions by
  \begin{equation*}
    4a^{2}\sqrt{b}\paren[\Big]{\frac{a^{2}}{i''-i'}+1}\paren[\Big]{\frac{(t+1)\delta}{\sqrt{b}}+26a^{2}(i''-i')t\alpha}+\frac{8a^{2}\sqrt{b}}{N}.
  \end{equation*}
  Here we use $\sin\paren{\frac{\theta_{i''}-\theta_{i'}}{2}}\ge\frac{i''-i'}{2a^{2}}$, $\cos\paren{\frac{\theta_{i''}-\theta_{i'}}{2}}\ge\frac{1}{2}$, and $\sin\beta=\frac{1}{4a^{2}\sqrt{b}}$.
  Since $r\le\frac{1}{\sqrt{b}}$ and $\norm{\bar{\vect{e}}_{i}-\bar{\vect{e}}_{i'}}\le\frac{2\abs{i-i'}}{a^{2}}$, expanding the squared distances bounds the change in a negative-center comparison by
  \begin{equation*}
    \begin{aligned}
      &\abs{i-i'}\paren[\bigg]{\frac{40}{N}+16\paren[\Big]{\frac{a^{2}}{i''-i'}+1}\paren[\Big]{\frac{(t+1)\delta}{\sqrt{b}}+26a^{2}(i''-i')t\alpha}}\\
      \le{}&\abs{i-i'}\paren[\bigg]{\frac{40}{N}+11N^{2}\delta+24N^{4}\alpha},
    \end{aligned}
  \end{equation*}
  where we use $N=abt$, $t\ge3$, and $\frac{a^{2}}{i''-i'}\ge2$.
  The positive-center bound has $\abs{i-i''}$ instead of $\abs{i-i'}$.
  Restoring the chosen states $\vect{S}$ adds at most $7N^{3}\alpha$ to each comparison: each center moves by at most $rt\alpha$, and its distance to a key position is at most $13a^{2}\sqrt{b}(i''-i')+ha$.
  Since $\delta=N^{-5}$ and $\alpha<\frac{2}{N^{12}}$, the total change is less than
  \begin{equation*}
    \abs{i-i'}\paren[\bigg]{\frac{40}{N}+11N^{2}\delta+26N^{4}\alpha}<7\abs{i-i'}.
  \end{equation*}
  For every $i\ne i'$, the squared distance from either key position to the negative center of selector $i$ exceeds that to $\vect{\mu}^{-}$ by more than $5$, since
  \begin{equation*}
    16(i-i')^{2}-4\abs{i-i'}-7\abs{i-i'}=\abs{i-i'}\paren{16\abs{i-i'}-11}\ge5.
  \end{equation*}
  The same argument applies to positive centers, with $i''$ in place of $i'$.
  The two designated squared distances themselves differ by less than $1$, by the defining equality and the center-movement estimate.
  Every other center is consequently farther than both designated centers by more than $4$ in squared distance.

  The center difference used to define the four points has norm at least $\frac{1}{\sqrt{b}}$.
  Within one selector this follows from $2r\sqrt{b}>1$; between selectors its height difference is at least $h(i''-i')-2rt\alpha>3(i''-i')$.
  Each displacement thus has norm at most $\frac{\gamma\sqrt{b}}{4}$.
  The center diameter is less than $2N+2rt\alpha$, so moving by this distance changes any squared-distance comparison by less than $2\gamma N\sqrt{b}<1$.
  Thus each of $\vect{y}^{-},\vect{y}^{+},\vect{z}^{-},\vect{z}^{+}$ is assigned to $\vect{\mu}^{-}$ or $\vect{\mu}^{+}$.
  If $v'v''\notin E(G)$, the two points in each pair coincide and are assigned together to a nearest designated center.

  It remains to consider $v'v''\in E(G)$.
  Suppose first that the two target mini-selectors are in states $s'$ and $s''$, respectively.
  Other mini-selectors have zero perpendicular readings, so their sine terms vanish.
  The bound $\abs{1-\cos(2\alpha s)}\le2\alpha^{2}s^{2}$ gives
  \begin{equation*}
    \abs[\Big]{\norm[\big]{\vect{y}-\vect{\mu}^{+}}^{2} -\norm[\big]{\vect{y}-\vect{\mu}^{-}}^{2}} \le rt^{2}\alpha^{2} \paren[\big]{\norm{\vect{y}-\vect{O}_{i'}} +\norm{\vect{y}-\vect{O}_{i''}}} \le26a^{2}(i''-i')t^{2}\alpha^{2}<\frac{\gamma}{4}
  \end{equation*}
  between different selectors; within one selector the explicit key positions make the difference zero.
  The same holds at $\vect{z}$.
  The center difference changes by at most $2rt\alpha$ when both target states match, and its relative change is at most $t\alpha$.
  The opposite displacements therefore change the squared-distance difference by opposite amounts between $\frac{\gamma(1-t\alpha)}{2}$ and $\frac{\gamma(1+t\alpha)}{2}$.
  Since $t\alpha<\frac{1}{2}$, each pair is assigned to different designated centers.

  Now suppose that the two target mini-selectors are not both in their prescribed states, and let their chosen states be $\tau'$ and $\tau''$.
  Expand their rotation formulas at $s'$ and $s''$.
  Each reading is counted once for each designated center in its selector.
  The first target contributes with opposite signs at $\vect{y}$ and $\vect{z}$; the second contributes with the same sign.
  The second coefficient has magnitude at least $t$ times the first, and its height term is nonnegative.
  Since a nonzero state difference has magnitude at least one and $\abs{\tau'-s'}\le t-1$, both linear terms have the sign of $\tau''-s''$ when $\tau''\ne s''$.
  If $\tau''=s''$ and $\tau'\ne s'$, their signs are those of $-(\tau'-s')$ and $\tau'-s'$.
  Their magnitudes are at least $4\gamma$.

  For any two states, the rotation formula satisfies
  \begin{equation*}
    \norm[\big]{\vect{e}_{i,j}(\tau)-\vect{e}_{i,j}(s) -2\alpha(\tau-s)\cdot\vect{e}_{i,j}^{\perp}(s)} \le2\alpha^{2}(\tau-s)^{2}.
  \end{equation*}
  Orthogonality bounds each center's remainder by $2r\alpha^{2}t^{2}$.
  Hence the error in each squared-distance difference is at most $4rt^{2}\alpha^{2}\cdot26a^{2}\sqrt{b}(i''-i') \leq 104a^{2}(i''-i')t^{2}\alpha^{2}$ between selectors, and $4rt^{2}\alpha^{2}\cdot2\cdot\frac{4}{3}t\delta = \frac{32}{3}rt^{3}\delta\alpha^{2}$ within one selector.
  Both errors, and the matching error above, are less than $\frac{\gamma}{4}$.
  Indeed, $r\sqrt{b}\ge\frac{9}{10}$, $i''-i'\le a$, and $N=abt$ with $t\ge3$ give
  \begin{equation*}
    \frac{104a^{2}(i''-i')t^{2}\alpha^{2}}{\gamma}\le40\cdot\frac{N^{3}\alpha}{\delta}<\frac{1}{4}.
  \end{equation*}
  Within one selector, the error divided by $\gamma$ is at most
  \begin{equation*}
    \frac{32}{3}\sqrt{b}\,t^{3}\alpha\le12N^{3}\alpha<\frac{1}{4}.
  \end{equation*}
  These errors preserve the signs.
  For arbitrary states the center difference changes relatively by at most $2t\alpha$, so each displacement changes the corresponding difference by at most $\frac{\gamma(1+2t\alpha)}{2}<\gamma$.
  Both points of each pair remain assigned to the same designated center.
  The assignments for $v'v''\in E(G)$ are summarized below.
  \begin{center}
    \begin{tabular}{lcccc}
      \toprule
      Condition & $\vect{y}^{-}$ & $\vect{y}^{+}$ & $\vect{z}^{-}$ & $\vect{z}^{+}$ \\
      \midrule
      $\tau''<s''$ & \multicolumn{2}{c}{$\vect{\mu}^{+}$} & \multicolumn{2}{c}{$\vect{\mu}^{+}$} \\
      $\tau''>s''$ & \multicolumn{2}{c}{$\vect{\mu}^{-}$} & \multicolumn{2}{c}{$\vect{\mu}^{-}$} \\
      $\tau''=s'',\ \tau'<s'$ & \multicolumn{2}{c}{$\vect{\mu}^{-}$} & \multicolumn{2}{c}{$\vect{\mu}^{+}$} \\
      $\tau''=s'',\ \tau'>s'$ & \multicolumn{2}{c}{$\vect{\mu}^{+}$} & \multicolumn{2}{c}{$\vect{\mu}^{-}$} \\
      $\tau'=s',\ \tau''=s''$ & $\vect{\mu}^{-}$ & $\vect{\mu}^{+}$ & $\vect{\mu}^{-}$ & $\vect{\mu}^{+}$ \\
      \bottomrule
    \end{tabular}
  \end{center}
\end{proof}

Having established their assignments, we collect all adjacency constraint points into the set
\begin{equation*}
  X_{\adj} = \set[\big]{\vect{y}_{v',v''}^{-},\vect{y}_{v',v''}^{+},\vect{z}_{v',v''}^{-},\vect{z}_{v',v''}^{+} : \text{$v'$ and $v''$ are in different colors}},
\end{equation*}
with size $\card{X_{\adj}} \leq 2N^{2}$.

\subsubsection{Removing the remaining state dependence}

The costs of the adjacency constraint points above still depend on the selector states.
After summing over all candidate vertex pairs, we cancel the remaining variation by adding two \emph{balance points} at symmetric positions near each selector.
Specifically, for each selector $i$, we initialize $\vect{x}_{i}^{\dag}=\vect{0}$.
For every color pair $(c', c'')$ with $i' \leq i''$ and $j' < j''$ when $i' = i''$, we process all its candidate vertex pairs, whether or not they are edges.
For each such pair with states $s'$ and $s''$, we move $\vect{x}_{i'}^{\dag}$ and $\vect{x}_{i''}^{\dag}$, respectively, by
\begin{equation*}
    \frac{1}{2\lambda}\cdot\paren{\vect{y}+\vect{z}-2\cdot\vect{O}_{i'}},\qquad-\frac{1}{2\lambda}\cdot\paren{\vect{y}+\vect{z}-2\cdot\vect{O}_{i''}}.
  \end{equation*}
After processing all candidate vertex pairs of these colors, we further move $\vect{x}_{i'}^{\dag}$ and $\vect{x}_{i''}^{\dag}$, respectively, by
\begin{equation*}
    \frac{\delta}{\lambda\alpha}\cdot\vect{e}_{i',j'},\qquad\frac{t}{\lambda\alpha}\paren[\big]{t\delta+h\paren{i''-i'}\sqrt{b}\cos\beta}\cdot\vect{e}_{i'',j''}.
  \end{equation*}
Each update is counted once if the selector contains one designated center, and twice if it contains both.
These movements compensate for the cost differences between states.
Apart from the edge reward, when a change of state makes the four adjacency constraint points cheaper, the points near the selector become correspondingly more expensive, and conversely.
After summing over all candidate vertex pairs, these changes cancel, up to a small error, while the reward for each selected edge remains.
After processing all color pairs and combining the contributions within each selector, we obtain
\begin{equation*}
  \begin{aligned}
    \vect{x}_{i}^{\dag} \coloneq{}& \frac{1}{\lambda\alpha} \paren[\bigg]{ \frac{htb^{2}i(i-1)\cos\beta}{2} +\delta\sqrt{b}\paren[\big]{ b(a-i)+t^{2}b(i-1)+2(b-1)}} \cdot\bar{\vect{e}}_{i}\\
    &+\frac{2\delta(t^{2}-1)}{\lambda\alpha} \sum_{j=1}^{b}(j-1)\cdot\vect{e}_{i,j}\\
    &+\frac{1}{2\lambda} \sum_{i''=i+1}^{a} \sum_{\substack{j',j''\in[b]\\ c'=(i,j'),\,c''=(i'',j'')}} \sum_{s',s''\in\mathcal{S}} \paren{\vect{y}_{c',c''}+\vect{z}_{c',c''}-2\cdot\vect{O}_{i}}\\
    &-\frac{1}{2\lambda} \sum_{i'=1}^{i-1} \sum_{\substack{j',j''\in[b]\\c'=(i',j'),\,c''=(i,j'')}} \sum_{s',s''\in\mathcal{S}} \paren{\vect{y}_{c',c''}+\vect{z}_{c',c''}-2\cdot\vect{O}_{i}},
  \end{aligned}
\end{equation*}
where $\vect{y}_{c',c''}$ and $\vect{z}_{c',c''}$ are the key positions for candidate states $s',s''$.
For each selector $i$, we then place $\lambda$ balance points at each of the two positions $\vect{O}_{i} \pm \vect{x}_{i}^{\dag}$, so that we have
\begin{equation}\label{eq:constraint-symmetric-positions}
    X_{\bal} \coloneq \set[\big]{\vect{O}_{i} + \vect{x}_{i}^{\dag}, \vect{O}_{i} - \vect{x}_{i}^{\dag} : i \in [a]}^{\uplus\lambda}.
  \end{equation}
These balance points contribute $2a\lambda$ occurrences and are separate from the four points for each candidate vertex pair.

Now, we analyze the cost of the balance points.
Recall that we use $\vect{S}\in \mathcal{S}^{a \times b}$ to denote the states of all selectors, where $\vect{s}_{i}$ is the state of selector $i$.
Define $M(\vect{S}) \coloneq \set{\hat{\vect{\mu}}_{i}^{\pm}\paren{\vect{s}_{i}} : i \in [a]}$ to be the set of reference centers at the states $\vect{S}$.

\begin{lemma}[Cost of balance points]\label{lem:balance-points}
  Every balance point has norm $\norm{\vect{O}_{i}\pm\vect{x}_{i}^{\dag}}<3N^{2}$.
  For every choice of states $\vect{S}\in \mathcal{S}^{a \times b}$, the positions $\vect{O}_{i}\pm\vect{x}_{i}^{\dag}$ are served by $\hat{\vect{\mu}}_{i}^{\pm}(\vect{s}_{i})$, respectively, and
  \begin{equation*}
    \cost(X_{\bal};M(\vect{S})) =2\lambda\sum_{i=1}^{a}\paren[\big]{\norm{\vect{x}_{i}^{\dag}}^{2}+r^{2}} -4\lambda\sum_{i=1}^{a} \angles[\big]{\vect{x}_{i}^{\dag},\hat{\vect{\mu}}_{i}^{+}(\vect{s}_{i})-\vect{O}_{i}}.
  \end{equation*}
  Their total cost is less than $a\lambda N^{4}$.
\end{lemma}
\begin{proof}
  Fix the states $\vect{S}\in \mathcal{S}^{a \times b}$.
  The first coefficient in $\vect{x}_{i}^{\dag}$ is positive, since
  \begin{equation*}
    1\le b(a-i)+t^{2}b(i-1)+2(b-1)\le abt^{2}.
  \end{equation*}
  Since $\lambda>N>a(t-1)$ and $\alpha<\frac{1}{\lambda}$, we have
  \begin{equation*}
    \lambda\alpha>\lambda\sin\alpha=\cos\paren{(t-1)\alpha}>1-(t-1)\alpha>1-\frac{1}{a}.
  \end{equation*}
  Thus $i(i-1)\le a(a-1)<a^{2}\lambda\alpha$, and
  \begin{equation*}
    \frac{htb^{2}i(i-1)\cos\beta}{2\lambda\alpha}<\frac{htb^{2}a^{2}}{2}\le\frac{2}{3}N^{2}.
  \end{equation*}
  The part of the first coefficient involving $\delta$ is less than $2N^{2}\delta$, since $\lambda\alpha>\frac{1}{2}$.
  The norm of the second term is less than $2N^{2}\delta$.
  For the last two sums,
  \begin{equation*}
    \norm{\vect{y}+\vect{z}-2\cdot\vect{O}_{i}}\le\norm{\vect{y}-\vect{O}_{i}}+\norm{\vect{z}-\vect{O}_{i}}\le2\cdot13a^{2}\sqrt{b}\abs{i''-i'}.
  \end{equation*}
  Since $\sum_{i'\ne i}\abs{i-i'}\le\frac{a^{2}}{2}$, those sums together have norm at most
  \begin{equation*}
    \frac{13a^{4}b^{5/2}t^{2}}{2\lambda}\le\frac{13N^{4}}{18\lambda}<\frac{N^{4}}{\lambda}.
  \end{equation*}
  Consequently,
  \begin{equation*}
    \norm{\vect{x}_{i}^{\dag}}<\frac{2}{3}N^{2}+4N^{2}\delta+\frac{N^{4}}{\lambda}<\frac{2}{3}N^{2}+1.
  \end{equation*}
  The balance-point norm bound follows from
  \begin{equation*}
    \norm[\big]{\vect{O}_{i}\pm\vect{x}_{i}^{\dag}}<ha+\frac{2}{3}N^{2}+1<3N^{2}.
  \end{equation*}

  Temporarily omit the last two sums and put all selectors in state zero.
  By the formulas for the local basis vectors, the projection of the first two terms onto $\span\paren{\bar{\vect{e}},\bar{\vect{e}}^{\perp}}$ is a positive multiple of $\bar{\vect{e}}_{i}$, and the remaining component is perpendicular to every zero-state center.
  For another selector, the squared-distance comparison with the intended center has height contribution $h^{2}(i-i')^{2} \ge 2$ and a nonnegative remaining contribution.
  The first coefficient is at least $\frac{\delta\sqrt{b}}{\lambda\alpha}$, and all coefficients in the second term are nonnegative.
  Hence the squared-distance gap to the opposite center of the same selector is at least
  \begin{equation*}
    \frac{4r\delta\sqrt{b}}{\lambda\alpha}>2\delta,
  \end{equation*}
  using $r\sqrt{b}>\frac{1}{2}$ and $\lambda\alpha<1$.
  The opposite center of the same selector has gap greater than $2\delta$, while every center of another selector has gap at least $2>2\delta$.
  Restoring the last two sums changes any comparison by less than $\frac{4N^{5}}{\lambda}$, since their norm is less than $\frac{N^{4}}{\lambda}$ and the zero-state center diameter is less than $2N$.
  By \Cref{lem:selector-distance}, each center moves by at most $rt\alpha\le\frac{N\alpha}{2}$ when the states are restored.
  The center norms are less than $2N$, so the balance-point norm bound gives an additional comparison error less than $2(6N^{2}+4N)\cdot\frac{N\alpha}{2}<9N^{3}\alpha$.
  The total change is less than
  \begin{equation*}
    \frac{4N^{5}}{\lambda}+9N^{3}\alpha<\paren[\bigg]{\frac{8}{N^{2}}+\frac{18}{N^{4}}}\delta<\delta.
  \end{equation*}
  The positive and negative positions are therefore served by their own positive and negative reference centers, respectively.
  Their symmetry and radius $r$ give the cost at selector $i$ as
  \begin{equation*}
    2\lambda\norm[\big]{\vect{x}_{i}^{\dag}-\paren[\big]{\hat{\vect{\mu}}_{i}^{+}(\vect{s}_{i})-\vect{O}_{i}}}^{2}=2\lambda\paren[\big]{\norm[\big]{\vect{x}_{i}^{\dag}}^{2}+r^{2}}-4\lambda\angles[\big]{\vect{x}_{i}^{\dag},\hat{\vect{\mu}}_{i}^{+}(\vect{s}_{i})-\vect{O}_{i}}.
  \end{equation*}
  Summing proves the formula.
  Comparing the two centers of selector $i$ also shows that the inner product in this formula is positive.
  The norm bound and $r<1$ therefore give
  \begin{equation*}
    \cost(X_{\bal};M(\vect{S}))<2a\lambda\paren[\Big]{\paren[\big]{\frac{2}{3}N^{2}+1}^{2}+1}<a\lambda N^{4}.
  \end{equation*}
\end{proof}

We have already clarified the assignment of the balance points and adjacency constraint points to the reference centers.
We then analyze how the balance points affect the total cost of $X_{\adj}\cup X_{\bal}$ for arbitrary selector states.
By construction, each state $\vect{S}$ of the selectors corresponds to a vertex set $S \subseteq V(G)$ that contains exactly one vertex from each color class in $G$.
We denote by $E(\vect{S}) = E(G[S])$ the edge set induced by these selected vertices.

\begin{lemma}[Cost after balancing]\label{lem:balance-cancellation}
  There is a real constant $C_{\adj} \leq N^{17}$, depending on the constructed instance but independent of $\vect{S}\in \mathcal{S}^{a \times b}$, such that every choice of states $\vect{S}$ satisfies
  \begin{equation*}
    \abs[\big]{\cost\paren{X_{\adj}\cup X_{\bal};M\paren{\vect{S}}}-C_{\adj}+\gamma\card{E\paren{\vect{S}}}}\le32a^{5}b^{2}t^{4}\alpha^{2}<\frac{\gamma}{3}.
  \end{equation*}
  Moreover, $C_{\adj}$ can be computed in polynomial time.
\end{lemma}

\begin{proof}
  Fix the states $\vect{S}\in \mathcal{S}^{a \times b}$ and evaluate all reference centers at these states unless specified otherwise.
  We cancel the state dependence using the first-order distance differences and bound all remaining errors together.
  The balance-point cost is given by \Cref{lem:balance-points}.
  For a color pair, \Cref{lem:fan-routing-bounds} allows only its designated centers $\vect{\mu}^{-},\vect{\mu}^{+}$.
  Before the edge displacements, the two-point cost at $\vect{y}$ is
  \begin{equation*}
    2\min\set[\Big]{\norm[\big]{\vect{y}-\vect{\mu}^{+}}^{2},\norm[\big]{\vect{y}-\vect{\mu}^{-}}^{2}} ={}\norm[\big]{\vect{y}-\vect{\mu}^{+}}^{2}+\norm[\big]{\vect{y}-\vect{\mu}^{-}}^{2} -\abs[\big]{\norm[\big]{\vect{y}-\vect{\mu}^{+}}^{2}-\norm[\big]{\vect{y}-\vect{\mu}^{-}}^{2}}.
  \end{equation*}
  The same identity applies at $\vect{z}$.
  Summing the squared-distance sums over all candidate states leaves the state-dependent terms
  \begin{equation*}
    2\sum_{s',s''\in\mathcal{S}} \angles[\big]{\vect{y}+\vect{z}-2\cdot\vect{O}_{i'},\vect{O}_{i'}-\vect{\mu}^{-}} -2\sum_{s',s''\in\mathcal{S}} \angles[\big]{\vect{y}+\vect{z}-2\cdot\vect{O}_{i''},\vect{\mu}^{+}-\vect{O}_{i''}}.
  \end{equation*}
  Their balance updates cancel them exactly.
  When $i'=i''$, these two terms and their balance updates cancel each other.

  Expand the squared-distance differences at the candidate states defining the key positions.
  Their constant terms vanish by the equal-distance condition.
  The first target contributes at $\vect{y}$ and $\vect{z}$, respectively,
  \begin{equation*}
    \frac{4r\alpha\delta}{\sqrt{b}} \cdot(s'-s_{i',j'}, s_{i',j'}-s'),
  \end{equation*}
  and the second contributes
  \begin{equation*}
    \frac{4r\alpha}{\sqrt{b}} \paren[\big]{t\delta+h(i''-i')\sqrt{b}\cos\beta} \cdot(s_{i'',j''}-s'', s_{i'',j''}-s'').
  \end{equation*}
  Other mini-selectors have no first-order contribution.
  Both contributions are doubled when $i'=i''$.
  The second target determines both signs unless its state matches, in which case the first determines opposite signs.
  Thus, using
  \begin{equation*}
    \sum_{s\in\mathcal{S}}\abs{s_{i,j}-s}=s_{i,j}^{2}+\frac{t^{2}-1}{4},
  \end{equation*}
  the negative absolute values have state-dependent terms
  \begin{equation*}
    -\frac{8r\alpha\delta}{\sqrt{b}}s_{i',j'}^{2}, \qquad -\frac{8rt\alpha}{\sqrt{b}} \paren[\big]{t\delta+h(i''-i')\sqrt{b}\cos\beta}s_{i'',j''}^{2}.
  \end{equation*}
  They have multiplicity one between selectors and two within a selector.
  The remaining balance updates contribute
  \begin{equation*}
    -\frac{4r\delta}{\sqrt{b}\alpha}\cos(2\alpha s_{i',j'}), \qquad -\frac{4rt}{\sqrt{b}\alpha} \paren[\big]{t\delta+h(i''-i')\sqrt{b}\cos\beta} \cos(2\alpha s_{i'',j''}),
  \end{equation*}
  with the same multiplicities.
  The bound
  \begin{equation*}
    \abs[\big]{\cos(2\alpha s)-1+2\alpha^{2}s^{2}}\le\frac{2}{3}\alpha^{4}s^{4}
  \end{equation*}
  makes their quadratic terms cancel the preceding terms.

  We bound the rotation errors after summing over candidate states, rather than taking the largest error for every pair.
  For every selected state $s_{i,j}$,
  \begin{equation*}
    \sum_{s\in\mathcal{S}}(s_{i,j}-s)^{2} =ts_{i,j}^{2}+\frac{t(t^{2}-1)}{12} \le\frac{t(t-1)(2t-1)}{6}<\frac{t^{3}}{3}.
  \end{equation*}
  Between distinct selectors, each designated center has one target mini-selector.
  Its target remainder has norm at most $\frac{2r\alpha^{2}(s_{i,j}-s)^{2}}{\sqrt{b}}$.
  For every other mini-selector the sine term has zero inner product with the key position.
  Orthogonality and $\abs{1-\cos(2\alpha s)}\le2\alpha^{2}s^{2}$ bound the combined remaining cosine terms by
  \begin{equation*}
    \frac{rt^{2}\alpha^{2}}{2}\sqrt{\frac{b-1}{b}}.
  \end{equation*}
  Average the target remainder over its $t$ candidates and use $r\norm{\vect{y}-\vect{O}_{i'}},r\norm{\vect{y}-\vect{O}_{i''}}\le13a^{2}(i''-i')$.
  Since $4+3\sqrt{b-1}\le5\sqrt{b}$, the total error in the two absolute values for one color pair is at most
  \begin{equation*}
      4\cdot26a^{2}(i''-i')t^{4}\alpha^{2}\paren[\bigg]{\frac{2}{3\sqrt{b}}+\frac{1}{2}\sqrt{\frac{b-1}{b}}}
      \le{}208a^{2}(i''-i')t^{4}\alpha^{2}\cdot\frac{5}{12}<90a^{2}(i''-i')t^{4}\alpha^{2}.
  \end{equation*}
  Here each squared-distance difference has two center terms and a factor two from its inner product, and there are two key positions.
  Taking absolute values does not increase these errors.
  Sum over $b^{2}$ mini-selector pairs and use $\sum_{1\le i'<i''\le a}(i''-i')=\frac{a(a^{2}-1)}{6}$.
  The resulting error is at most
  \begin{equation*}\sum_{1\le i'<i''\le a}\sum_{j',j''\in[b]}90a^{2}(i''-i')t^{4}\alpha^{2}
      ={}15a^{3}(a^{2}-1)b^{2}t^{4}\alpha^{2}\le15a^{5}b^{2}t^{4}\alpha^{2}.
  \end{equation*}

  Within a selector, the key positions have distance at most $\frac{4}{3}t\delta$ from its origin.
  Each squared-distance difference has error at most $\frac{32}{3}rt^{3}\delta\alpha^{2}$.
  Summing over both key positions and all candidate states gives
  \begin{equation*}
    \sum_{i=1}^{a}\sum_{1\le j'<j''\le b}\sum_{s',s''\in\mathcal{S}}2\cdot\frac{32}{3}rt^{3}\delta\alpha^{2}
      ={}\frac{32}{3}rab(b-1)t^{5}\delta\alpha^{2}\le11ab^{2}t^{5}\delta\alpha^{2},
  \end{equation*}
  using $r\le1$.

  Recall that $c'=(i',j')$ and $c''=(i'',j'')$.
  For a color pair in distinct selectors, the cosine remainders are at most
  \begin{equation*}
    \begin{aligned}
      &\frac{4r\delta}{\sqrt{b}\alpha}\abs[\big]{\cos\paren{2\alpha s_{i',j'}}-1+2\alpha^{2}s_{i',j'}^{2}}\\
      &+\frac{4rt}{\sqrt{b}\alpha}\paren[\big]{t\delta+h(i''-i')\sqrt{b}\cos\beta} \cdot \abs[\big]{\cos\paren{2\alpha s_{i'',j''}}-1+2\alpha^{2}s_{i'',j''}^{2}} \\
      \le{}&\frac{rt^{4}\alpha^{3}}{6\sqrt{b}}\paren[\big]{(1+t^{2})\delta+ht(i''-i')\sqrt{b}\cos\beta},
    \end{aligned}
  \end{equation*}
  since $\abs{s_{i,j}}\le t/2$.
  For a color pair in the same selector, this bound is doubled and $i''-i'=0$.
  Summing over all color pairs gives
  \begin{equation*}
    \begin{aligned}
      &\frac{rt^{4}\alpha^{3}}{6\sqrt{b}}\paren[\Bigg]{\binom{a}{2}b^{2}+2a\binom{b}{2}}(1+t^{2})\delta +\frac{hrt^{5}\alpha^{3}b^{2}\cos\beta}{6}\sum_{1\le i'<i''\le a}(i''-i')\\
      \le{}&\frac{1}{9}a^{3}b^{2}t^{5}\alpha^{3}+\frac{5}{18}a^{2}bt^{6}\delta\alpha^{3}\\
      \le{}&a^{3}b^{2}t^{5}\alpha^{3}+a^{2}bt^{6}\delta\alpha^{3}.
    \end{aligned}
  \end{equation*}
  Here we use $h=4$, $r\le1/\sqrt{b}$, $\sum_{i'<i''}(i''-i')=\frac{a(a^{2}-1)}{6}$, $\frac{a(a-1)b}{12}+\frac{a(b-1)}{6}\le\frac{a^{2}b}{4}$, and $1+t^{2}\le\frac{10}{9}t^{2}$.

  Restore the fixed edge displacements.
  The squared-distance averages gain only the state-independent term
  \begin{equation*}
    \frac{1}{2}\norm[\big]{\vect{y}^{+}-\vect{y}^{-}}^{2}+\frac{1}{2}\norm[\big]{\vect{z}^{+}-\vect{z}^{-}}^{2}.
  \end{equation*}
  Applying the same two-distance identity to the displaced pair replaces the absolute value at $\vect{y}$ by
  \begin{equation*}
    \frac{1}{2}\sum_{\pm}\abs[\Big]{\norm[\big]{\vect{y}-\vect{\mu}^{+}}^{2}-\norm[\big]{\vect{y}-\vect{\mu}^{-}}^{2}\pm\angles[\big]{\vect{y}^{+}-\vect{y}^{-},\vect{\mu}^{+}-\vect{\mu}^{-}}}.
  \end{equation*}
  The same holds at $\vect{z}$.
  Replace each squared-distance difference by its first-order expression above, and each displacement inner product by $\gamma/2$ on an edge and zero on a nonedge.
  The first-order differences are zero when both target states match and have absolute value at least $4\gamma$ otherwise.
  Thus the two absolute-value averages gain $\gamma/2$ each exactly when the target states match and the vertices are adjacent, reducing the total cost by $\gamma$.

  We now bound the error of these replacements uniformly over all states.
  Taking absolute values does not increase errors, and the two terms at each key position have weight $1/2$.
  Hence the earlier rotation-error bounds apply unchanged to the first replacement, including matching states.
  The displacement vectors remain fixed at their defining values as $\vect{S}$ varies.
  By \Cref{lem:selector-distance}, each chosen center is within $2rt\alpha$ of its defining position.
  The defining center difference has norm $2r$ within one selector and greater than $3$ between selectors, so its norm is at least $2r$.
  Its relative change is therefore at most $4rt\alpha/(2r)=2t\alpha$.
  Consequently, on an edge,
  \begin{equation*}
    \abs[\Big]{\angles[\big]{\vect{y}^{+}-\vect{y}^{-},\vect{\mu}^{+}-\vect{\mu}^{-}}-\frac{\gamma}{2}}\le\gamma t\alpha,
  \end{equation*}
  and the same holds at $\vect{z}$.
  Summing over both key positions and all candidate edges bounds the additional error by
  \begin{equation*}
    2\sum_{\substack{v'v''\in E(G)\\c'\ne c''}}\gamma t\alpha\le2\binom{N}{2}\gamma t\alpha\le N^{2}\gamma t\alpha.
  \end{equation*}

  All remaining terms are state independent.
  Using $\gamma=\alpha r\delta/\sqrt{b}$, $\delta=N^{-5}$, $\alpha<2N^{-12}$, $r<1$, and $3\le t\le N/2$, the total error divided by $a^{5}b^{2}t^{4}\alpha^{2}$ is at most
  \begin{equation*}
    15+\frac{11t\delta}{a^{4}}+\frac{t\alpha}{a^{2}}\paren[\big]{1+\frac{t\delta}{ab}}+\frac{r\delta}{a^{3}\sqrt{b}t}\le15+\frac{7}{N^{4}}<16.
  \end{equation*}
  Define
  \begin{equation*}
    C_{\adj}=\cost\paren{X_{\adj}\cup X_{\bal};M\paren{\vect{0}}}+\gamma\card{E\paren{\vect{0}}}.
  \end{equation*}
  Subtracting the same calculation at $\vect{0}$ doubles the error and gives the claimed bound.
  Since $N=abt$, $t\ge3$, and $r\sqrt{b}\ge\frac{\lambda}{\lambda+t-1}$,
  \begin{equation*}
    \frac{32a^{5}b^{2}t^{4}\alpha^{2}}{\gamma} <\frac{32N^{22}}{3\lambda^{2}} \le\frac{1}{3}.
  \end{equation*}

  The adjacency constraint points have norm at most $2N^{3}$, every reference center has norm less than $2N$, and $\card{X_{\adj}}\le2N^{2}$.
  Together with \Cref{lem:balance-points}, these bounds give
  \begin{equation*}
    C_{\adj}\le18N^{8}+a\lambda N^{4}+\gamma\binom{N}{2}<N^{17}.
  \end{equation*}
  To compute $C_{\adj}$, evaluate the cost at the zero-state reference centers and count the edges between the corresponding vertices.
  There are polynomially many point occurrences and centers, so this uses polynomially many squared-distance evaluations, comparisons, and sums.
\end{proof}

\subsection{Completing the reduction}

We have already constructed the selector points, adjacency constraint points, and balance points.
In this subsection, we complete the construction of the final \kmeans instance and analyze its cost.
Based on the entire construction, we show the reduction from \mcclique to \kmeans in $\mathbb{R}^{d}$, and prove the equivalence of the two instances.
To ensure that our hardness result holds in the bit-RAM model, we use the standard rounding technique to convert the constructed instance into a distinct integer point instance, and show that the reduction still holds.

\subsubsection{Construction of the \kmeans instance}
\label{sec: construction}

We now have the gadget of selectors, adjacency constraints, and balance points.
We are ready to construct the final decision version of the \kmeans instance by determining the point multiset $X$, the number of centers $k$, and the total cost budget $C_{\mathrm{tot}}$.

To keep the optimal centers close to the reference centers, we replace every selector-point occurrence by $N^{42}$ coincident copies.
As a result, the entire point multiset $X$ is
\begin{equation}\label{eq:complete-point-set}
    X \coloneq X_{\sel}^{\uplus N^{42}} \cup X_{\adj} \cup X_{\bal},
  \end{equation}
with size
\begin{equation*}
    \card{X}\le2abN^{54}+2N^{2}+2a\lambda=\bigO(N^{55}).
  \end{equation*}
Clearly, the number of centers is set as $k = 2a$.
The following cost analysis determines the budget.

\input{figures/fig-instance-reference-centers}

\begin{lemma}[Cost at the reference centers]\label{lem:grouped-cancellation}
  There is a real constant $C_{\mathrm{bas}}=\bigO(N^{43})$, depending on the constructed instance but independent of $\vect{S}$, such that every choice of states $\vect{S}$ satisfies
  \begin{equation*}
    \abs[\big]{\cost\paren{X;M\paren{\vect{S}}}-C_{\mathrm{bas}}+\gamma\card{E\paren{\vect{S}}}}\le32a^{5}b^{2}t^{4}\alpha^{2}<\frac{\gamma}{3}.
  \end{equation*}
  Moreover, $C_{\mathrm{bas}}$ can be computed in polynomial time.
\end{lemma}

\begin{proof}
  Every selector point is served within its own selector at the reference centers.
  Its distance to a center of its own selector is at most two, whereas its distance to any other selector's center is at least $h-1-rt\alpha>2$.
  Thus \Cref{lem:two-cluster-partition,lem:two-center} give selector cost $aN^{42}B_{2}$, independently of $\vect{S}$.

  Consequently,
  \begin{equation*}
    \cost\paren{X;M\paren{\vect{S}}}=aN^{42}B_{2}+\cost\paren{X_{\adj}\cup X_{\bal};M\paren{\vect{S}}}.
  \end{equation*}
  Define
  \begin{equation*}
    C_{\mathrm{bas}}=aN^{42}B_{2}+C_{\adj}=\cost\paren{X;M\paren{\vect{0}}}+\gamma\card{E\paren{\vect{0}}}.
  \end{equation*}
  By \Cref{lem:balance-cancellation}, we obtain
  \begin{equation*}
    \begin{aligned}
      &\abs[\big]{\cost\paren{X;M\paren{\vect{S}}}-C_{\mathrm{bas}}+\gamma\card{E\paren{\vect{S}}}}\\
      ={}&\abs[\big]{\cost\paren{X_{\adj}\cup X_{\bal};M\paren{\vect{S}}}-C_{\adj}+\gamma\card{E\paren{\vect{S}}}}\\
      \le{}&32a^{5}b^{2}t^{4}\alpha^{2}<\frac{\gamma}{3}.
    \end{aligned}
  \end{equation*}

  The selector-cost bound and \Cref{lem:balance-cancellation} give
  \begin{equation*}
    aB_{2}<2a(t-1)(b+1)\le4N,\qquad C_{\adj}\le N^{17}.
  \end{equation*}
  Consequently,
  \begin{equation*}
    C_{\mathrm{bas}}=aN^{42}B_{2}+C_{\adj}<4N^{43}+N^{17}<5N^{43}.
  \end{equation*}
  Its defining formula and \Cref{lem:balance-cancellation} also show that $C_{\mathrm{bas}}$ can be computed in polynomial time.
\end{proof}

The repeated selector points dominate the cluster means, so an optimal solution can be chosen in which the centers remain close to their reference centers and the selector points form prefix-suffix partitions.
The parallel-axis theorem then gives a quadratic increase in selector cost when the centers move, whereas the remaining cost can decrease only linearly.
The sum of the resulting saving and the error bound $\frac{\gamma}{3}$ in \Cref{lem:grouped-cancellation} is less than $\frac{\gamma}{2}$, so the budget can strictly separate instances with a multicolored clique from those without one.
Accordingly, we set the cost budget of the \kmeans instance $(X,k)$ to
\begin{equation}\label{eq:grouped-threshold}
  C_{\mathrm{tot}} \coloneq C_{\mathrm{bas}}-\gamma\binom{q}{2}+\frac{\gamma}{2}.
\end{equation}

\begin{lemma}[Distance to reference centers]\label{lem:optimal-center-distance}
  There is an optimal solution in which each selector is served by its own two centers and its points form a prefix-suffix partition.
  Let $\vect{S}\in \mathcal{S}^{a \times b}$ be the states of these partitions, and let $M^{*}(\vect{S}) = \set{ \vect{\mu}_{i}^{\pm}(\vect{s}_{i}) : i \in [a]}$ be the centers of this optimal solution, inducing the same partitions of the selector points as $M(\vect{S})$.
  For any selector $i$, the distance between each optimal center and its corresponding reference center is at most $\frac{1}{bN^{37}}$, i.e.,
  \begin{equation*}
    \norm[\big]{\hat{\vect{\mu}}_{i}^{+}(\vect{s}_{i})-\vect{\mu}_{i}^{+}(\vect{s}_{i})}\le\frac{1}{bN^{37}}, \qquad
    \norm[\big]{\hat{\vect{\mu}}_{i}^{-}(\vect{s}_{i})-\vect{\mu}_{i}^{-}(\vect{s}_{i})}\le\frac{1}{bN^{37}}.
  \end{equation*}
\end{lemma}

\begin{proof}
  For every choice of states $\vect{S}\in \mathcal{S}^{a \times b}$, the point counts give
  \begin{equation*}
    \card{X_{\adj}}+\card{X_{\bal}}\le2N^{2}+2a\lambda<2N^{2}+\frac{2}{3}N^{13}<N^{13}.
  \end{equation*}
  Recall that $\opt_{k}\paren{X} = \cost(X;M^{*}(\vect{S}))$.
  At the zero state, \Cref{lem:balance-cancellation} gives
  \begin{equation*}
    \opt_{k}\paren{X}\le\cost\paren{X;M\paren{\vect{0}}}=aN^{42}B_{2}+C_{\adj}-\gamma\card{E\paren{\vect{0}}}\le aN^{42}B_{2}+N^{17}.
  \end{equation*}

  Choose an optimal solution in which all occurrences at each position are assigned to one nearest center.
  We use $\lambda\ge\frac{N^{12}}{2}$ and the selector-cost bound
  \begin{equation*}
    aB_{2}<2a(t-1)(b+1)\le4N.
  \end{equation*}
  Each heavy position has $b\lambda N^{42}$ occurrences, so it has a center within distance
  \begin{equation*}
      \sqrt{\frac{\opt_{k}\paren{X}}{b\lambda N^{42}}}
      \le{}\sqrt{\frac{aN^{42}B_{2}+N^{17}}{b\lambda N^{42}}}
      <{}\sqrt{\frac{2(4N+N^{-25})}{bN^{12}}}
      <\sqrt{\frac{9}{bN^{11}}}<\frac{1}{N\sqrt{b}}.
  \end{equation*}
  The heavy positions in one selector are at distance $2/\sqrt{b}$, and those in different selectors are at distance at least $h-2=2$.
  Their $2a$ neighborhoods are therefore disjoint, and the center budget forces exactly one center into each neighborhood.
  Every selector point is within distance one of its origin.
  Its distance to a center near its own heavy positions is less than $1+\frac{1}{\sqrt{b}}+\frac{1}{N\sqrt{b}}\le2+\frac{1}{N}<\frac{5}{2}$.
  Comparing components along $\hat{\vect{e}}$, its distance to every center near another selector's heavy positions is greater than $h-1-\frac{1}{N\sqrt{b}}\ge3-\frac{1}{N}>\frac{5}{2}$.
  Thus each selector is served by its own two centers.
  Replacing these centers by the means of their selector points can only decrease the selector cost.
  If one induced partition is not a prefix-suffix partition, \Cref{lem:two-center} therefore gives selector cost at least
  \begin{equation*}
    aN^{42}B_{2}+\frac{N^{42}}{bN^{24}}>aN^{42}B_{2}+N^{17},
  \end{equation*}
  since $b\le N/3$.
  This contradicts the reference upper bound, because the cost of the adjacency constraint points and balance points is nonnegative.

  Let $\vect{S}\in \mathcal{S}^{a \times b}$ be the states of these prefix-suffix partitions, and label their serving centers in $M^{*}(\vect{S})$ as $\vect{\mu}_{i}^{\pm}(\vect{s}_{i})$.
  Choose $i$ and a sign for which the distance between $\vect{\mu}_{i}^{\pm}(\vect{s}_{i})$ and its corresponding reference center is maximum.
  Each replicated selector cluster has $N^{42}\cdot bN^{12}=bN^{54}$ occurrences and its reference center as its mean.
  The parallel-axis theorem therefore gives selector cost at least
  \begin{equation*}
    aN^{42}B_{2}+bN^{54}\norm[\big]{\vect{\mu}_{i}^{\pm}(\vect{s}_{i})-\hat{\vect{\mu}}_{i}^{\pm}(\vect{s}_{i})}^{2}.
  \end{equation*}
  Moving the reference centers to these optimal centers changes every nearest-center distance by at most this maximum distance.
  A decrease in its squared distance is at most twice its original distance times this maximum distance.
  Every adjacency constraint point and balance point has norm at most $2N^{3}$, while every reference center has norm at most $ha+r<2N$.
  The total decrease is therefore at most this maximum distance times
  \begin{equation*}
    2\paren[\big]{\card{X_{\adj}}+\card{X_{\bal}}}(2N^{3}+2N)<2N^{13}\cdot3N^{3}=6N^{16}\le N^{17}.
  \end{equation*}
  The optimal cost is at most $\cost\paren{X;M\paren{\vect{S}}}$, so the selector-cost increase is at most the decrease in the cost of the adjacency constraint points and balance points.
  Therefore,
  \begin{equation*}
    bN^{54}\norm[\big]{\vect{\mu}_{i}^{\pm}(\vect{s}_{i})-\hat{\vect{\mu}}_{i}^{\pm}(\vect{s}_{i})}^{2}\le N^{17}\norm[\big]{\vect{\mu}_{i}^{\pm}(\vect{s}_{i})-\hat{\vect{\mu}}_{i}^{\pm}(\vect{s}_{i})}.
  \end{equation*}
  If the maximum distance is zero, the conclusion is immediate; otherwise, dividing gives
  \begin{equation*}
    \norm[\big]{\vect{\mu}_{i}^{\pm}(\vect{s}_{i})-\hat{\vect{\mu}}_{i}^{\pm}(\vect{s}_{i})}\le\frac{N^{17}}{bN^{54}}=\frac{1}{bN^{37}}.
  \end{equation*}
  This also bounds the distance for every center.
\end{proof}

Based on the construction, we will show the reduction and prove the equivalence of the two instances.

\subsubsection{Real and integer coordinates}

Recall that the instance $(G, q)$ of \mcclique contains $q = ab$ colors and $N$ vertices.
We construct an instance $(X, k)$ of \kmeans with a cost budget $C_{\mathrm{tot}}$, where $X \subseteq \mathbb{R}^{d}$ is a multiset of $n$ points, $k = 2a$ is the number of centers, $d = 2b + 1$ is the dimension, and $C_{\mathrm{tot}}$ is defined in Eq.~\eqref{eq:grouped-threshold}.
We now show the equivalence of the two instances.

\begin{lemma}[Reduction to real coordinates]\label{lem:optimal-cost}
  For integers $a,b\in \mathbb{N}^{+}$, there is a reduction from an instance $(G,q)$ of \mcclique with
  \begin{equation*}
    q=ab\ge2,\qquad N=\card{V(G)}=abt, 
  \end{equation*}
  to an instance $(X,k)$ of \kmeans in $\mathbb{R}^{d}$ with cost budget $C_{\mathrm{tot}}<5N^{43}$ defined in Eq.~\eqref{eq:grouped-threshold}, and
  \begin{equation*}
    n=\card{X}\le N^{55},\qquad d=2b+1,\qquad k=2a.
  \end{equation*}
  The graph $G$ has a multicolored clique of size $q$ if and only if $\opt_{k}\paren{X}<C_{\mathrm{tot}}-\frac{\gamma}{12}$.
  If it has no such clique, then $\opt_{k}\paren{X}>C_{\mathrm{tot}}+\frac{\gamma}{12}$.
  Every point has norm at most $2N^{3}$, and $\gamma^{-1}<bN^{17}$.
  Given the defining real coefficients, the reduction uses polynomially many arithmetic operations and comparisons.
\end{lemma}

\begin{proof}
  As discussed at the beginning of \Cref{sec:xp-hardness-general}, adding isolated vertices allows us to assume that all color classes have the same odd size $t\ge3$, so that $N=abt\ge6$.
  Choose the optimal solution and its state vector $\vect{S}\in\mathcal{S}^{a \times b}$ from \Cref{lem:optimal-center-distance}.
  Its selector cost is at least $aN^{42}B_{2}$.
  Moving each reference center to its corresponding optimal center changes every nearest-center distance by at most $\frac{1}{bN^{37}}$.
  The point counts and norm bounds give the following upper bound on the decrease in the cost of the adjacency constraint points and balance points:
  \begin{equation*}
    2\paren[\big]{\card{X_{\adj}}+\card{X_{\bal}}}(2N^{3}+2N)\cdot\frac{1}{bN^{37}}<\frac{N^{17}}{bN^{37}}=\frac{1}{bN^{20}}<\frac{\gamma}{12}.
  \end{equation*}
  Here we use $\gamma>1/(bN^{17})$ and $N\ge6$.
  Combining this with the selector-cost lower bound gives
  \begin{equation*}
    \begin{aligned}
      \opt_{k}\paren{X}
      \ge{}&aN^{42}B_{2}+\cost\paren{X_{\adj}\cup X_{\bal};M^{*}\paren{\vect{S}}}\\
      >{}&aN^{42}B_{2}+\cost\paren{X_{\adj}\cup X_{\bal};M\paren{\vect{S}}}-\frac{\gamma}{12}\\
      ={}&\cost\paren{X;M\paren{\vect{S}}}-\frac{\gamma}{12}.
    \end{aligned}
  \end{equation*}

  If $G$ has a multicolored clique, its corresponding reference centers are feasible, so \Cref{lem:grouped-cancellation} and Eq.~\eqref{eq:grouped-threshold} give
  \begin{equation*}
    \opt_{k}\paren{X}<C_{\mathrm{bas}}-\gamma\binom{q}{2}+\frac{\gamma}{3}=C_{\mathrm{tot}}-\frac{\gamma}{2}+\frac{\gamma}{3}<C_{\mathrm{tot}}-\frac{\gamma}{12}.
  \end{equation*}
  Otherwise, $\card{E\paren{\vect{S}}}\le\binom{q}{2}-1$, so the preceding comparison and \Cref{lem:grouped-cancellation} give
  \begin{equation*}
    \opt_{k}\paren{X}>C_{\mathrm{bas}}-\gamma\paren[\bigg]{\binom{q}{2}-1}-\frac{\gamma}{3}-\frac{\gamma}{12}=C_{\mathrm{tot}}+\frac{\gamma}{12}.
  \end{equation*}

  The point counts give
  \begin{equation*}
    n=2abN^{54}+4t^{2}\binom{ab}{2}+2a\lambda\le\frac{2}{3}N^{55}+2N^{2}+\frac{2}{3}N^{13}\le N^{55}.
  \end{equation*}
  The point-norm bound follows from the construction and \Cref{lem:balance-points}.
  Using $\gamma N^{2}<1$, the budget and reward definitions give
  \begin{equation*}
    \abs{C_{\mathrm{tot}}}\le aN^{42}B_{2}+C_{\adj}+\gamma\paren[\bigg]{\binom{q}{2}+\frac{1}{2}}<4N^{43}+N^{17}+1<5N^{43},
  \end{equation*}
  and
  \begin{equation*}
    \gamma^{-1}=\frac{\sqrt{b}}{\alpha r\delta}=bN^{17}\cdot\frac{\sin\alpha}{\alpha}<bN^{17}.
  \end{equation*}

  The arithmetic bound follows from \Cref{lem:fan-routing}, the formulas for the remaining positions, and the zero-state cost formula in \Cref{lem:grouped-cancellation}.
  The isolated vertices used to normalize the color classes cannot belong to a multicolored clique because $q\ge2$.
\end{proof}

The reduction in \Cref{lem:optimal-cost} uses the real-RAM model.
We next convert the constructed instance into one with distinct integer points, so that the resulting $\W[1]$-hardness rules out fixed-parameter algorithms in the bit-RAM model unless $\FPT=\W[1]$.

Following Mahajan et al.~\cite[Section~3.4]{Mahajan}, we use the decision gap to round the coordinates.
A bound on the change in every partition's cost also covers the small movements used to separate coincident occurrences.
We then scale the coordinates and threshold to integers.

\begin{lemma}[Reduction to distinct integer points]\label{lem:integer-reduction}
  For integers $a,b\in\mathbb{N}^{+}$, there is a polynomial-time reduction from an instance $(G,q)$ of \mcclique with
  \begin{equation*}
    q=ab\ge2,\qquad N=\card{V(G)},
  \end{equation*}
  to an instance $(X,k)$ of \kmeans on distinct points $X\subseteq\mathbb{Z}^{d}$ with coordinates of absolute value $\bigO(N^{168})$ and an integer cost budget $\bar{C}_{\mathrm{tot}}=\bigO(N^{373})$ satisfying
  \begin{equation*}
    n=\card{X}=\bigO(N^{55}),\qquad d=2b+1,\qquad k=2a.
  \end{equation*}
  The total binary encoding length is $L = \bigO(N^{56}\log N)$.
  The graph $G$ has a multicolored clique of size $q$ if and only if $\opt_{k}\paren{X}\le \bar{C}_{\mathrm{tot}}$.
\end{lemma}

\begin{proof}
  Apply \Cref{lem:optimal-cost}, keeping its point count $n$, threshold $C_{\mathrm{tot}}$, and decision margin $\gamma/12$.
  The point norms are at most $2N^{3}$.
  Move every occurrence by distance at most $d/n^{2}$.
  Number the original occurrences as $\vect{x}_{1},\vect{x}_{2},\ldots,\vect{x}_{n}$, and write $\vect{x}^{\prime}_{i}$ for the moved position of $\vect{x}_{i}$.
  For every nonempty cluster with index set $I\subseteq[n]$, the pairwise cost identity gives
  \begin{equation*}
    \min_{\vect{c}\in\mathbb{R}^{d}}\sum_{i\in I}\norm{\vect{x}_{i}-\vect{c}}^{2}=\frac{1}{\card{I}}\sum_{\substack{i,j\in I\\i<j}}\norm{\vect{x}_{i}-\vect{x}_{j}}^{2}.
  \end{equation*}

  Each original pairwise distance is at most $4N^{3}$ and changes by at most $2d/n^{2}$.
  For the clusters of any partition, $\sum_{I}\binom{\card{I}}{2}/\card{I}\le\frac{n}{2}$.
  To bound the change in the cost of any fixed partition, we expand each squared distance and sum over its clusters to obtain
  \begin{equation*}
      \abs[\bigg]{\sum_{I}\frac{1}{\card{I}}\sum_{\substack{i,j\in I\\i<j}}\paren[\big]{\norm[\big]{\vect{x}^{\prime}_{i}-\vect{x}^{\prime}_{j}}^{2}-\norm[\big]{\vect{x}_{i}-\vect{x}_{j}}^{2}}}
      \le{}\frac{n}{2}\paren[\bigg]{2\cdot4N^{3}\cdot\frac{2d}{n^{2}}+\paren[\bigg]{\frac{2d}{n^{2}}}^{2}}
      \leq\frac{9nN^{3}d}{n^{2}}.
  \end{equation*}
  Taking the minimum over the same partitions gives the same bound for the optimum, including when original occurrences coincide.

  Take the original orthonormal basis to be the standard coordinate basis.
  The sines and cosines of $\beta$ and $\theta_{i}$ use square roots, and bisection approximates $\alpha$ because $\lambda\sin\alpha-\cos((t-1)\alpha)$ increases by at least $\lambda/2$ times the change in $\alpha$.
  The polynomial inverse-norm bounds in \Cref{lem:fan-routing} give polynomial bit time for solving the key-position systems.
  The remaining coordinates and $C_{\mathrm{tot}}$ follow from their defining formulas and the zero-state cost formula in \Cref{lem:grouped-cancellation}.
  The center difference in each displacement has norm at least $1/\sqrt{N}$.
  
  Based on the above analysis, these bounds allow every coordinate and $C_{\mathrm{tot}}$ to be approximated with error at most $1/(2n^{2})$ in polynomial bit time, using $\bigO(\log N)$ bits of precision.
  Round each approximation to a nearest multiple of $1/n^{2}$.
  Each scalar changes by at most $1/n^{2}$.
  Then add $i/n^{3}$ to the first coordinate of occurrence $i\in[n]$.
  Since $d \geq 3$, the combined movement of every occurrence satisfies
  \begin{equation*}
    \norm[\big]{\vect{x}^{\prime}_{i}-\vect{x}_{i}}\le\frac{\sqrt{d}+1}{n^{2}}<\frac{d}{n^{2}}.
  \end{equation*}
  Thus the preceding bound applies to both operations together.
  Multiply the rounded threshold by $n^{6}$ and denote the result by $\bar{C}_{\mathrm{tot}}$, so $\abs{\bar{C}_{\mathrm{tot}}-n^{6}C_{\mathrm{tot}}}\le n^{4}$.
  Since $n\ge N^{54}$, $d\le N$, and $1/\gamma<bN^{17}$, the cost change and the threshold error together satisfy
  \begin{equation*}
    \abs[\big]{\opt_{k}\paren[\big]{\set{\vect{x}^{\prime}_{i}:i\in[n]}}-\opt_{k}\paren{X}}+\abs[\bigg]{\frac{\bar{C}_{\mathrm{tot}}}{n^{6}}-C_{\mathrm{tot}}}
      \le{}\frac{9N^{3}d}{n}+\frac{1}{n^{2}}<\frac{1}{64bN^{17}}<\frac{\gamma}{64}.
  \end{equation*}
  The optimum therefore remains below the rounded threshold if the graph has a multicolored clique, and above it otherwise.

  Finally multiply all coordinates by $n^{3}$.
  The output coordinates and $\bar{C}_{\mathrm{tot}}$ are integers, and every partition cost is multiplied by $n^{6}$.
  The scaled first coordinate of occurrence $i$ is congruent to $i$ modulo $n$, so all points are distinct.
  The equivalence is therefore preserved.

  Each point originally has norm at most $2N^{3}$ and moves by less than $d/n^{2}$ before scaling, so every scaled point satisfies
  \begin{equation*}
    \norm[\big]{n^{3}\cdot\vect{x}^{\prime}_{i}}\le n^{3}\paren[\big]{\norm[\big]{\vect{x}_{i}}+\norm[\big]{\vect{x}^{\prime}_{i}-\vect{x}_{i}}}\le n^{3}\paren[\bigg]{2N^{3}+\frac{d}{n^{2}}}=\bigO(N^{168}).
  \end{equation*}
  The rounded threshold differs from $C_{\mathrm{tot}}$ by at most $1/n^{2}$, so
  \begin{equation*}
    \abs{\bar{C}_{\mathrm{tot}}}\le n^{6}\paren[\bigg]{\abs{C_{\mathrm{tot}}}+\frac{1}{n^{2}}}<n^{6}\paren[\bigg]{5N^{43}+\frac{1}{n^{2}}}=\bigO(N^{373}).
  \end{equation*}
  All output integers use $\bigO(\log N)$ bits, so the total binary encoding length is $\bigO(nd\log N)=\bigO(N^{56}\log N)$.
  All operations take polynomial time.
  Since $n\ge N$, the coordinate magnitudes and the absolute threshold also have fixed polynomial bounds in the output point count.
\end{proof}

\subsubsection{Hardness consequences}

Taking $a=q$ and $b=1$ in \Cref{lem:integer-reduction} gives $k=2q$ and $d=3$, while taking $a=1$ and $b=q$ gives $k=2$ and $d=2q+1$.
Appending zero coordinates extends the first reduction to any fixed $d\ge3$, and adding $k-2$ sufficiently distant integer points extends the second to any fixed $k\ge2$ without changing the optimum.
Both are parameterized reductions from \mcclique and preserve distinct integer points whose coordinate magnitudes are bounded by a fixed polynomial in $n$.
We therefore obtain the following two theorems.

\fixeddimensionhardness*

\fixedcenterhardness*

  More generally, for any integers $a,b\ge1$ with $ab\ge2$, the construction takes a graph with $ab$ colors and produces an instance with $2a$ centers in dimension $2b+1$.
  For prescribed parameters $k\ge2$ and $d\ge3$, suitable choices of $a,b$ give a reduction from \mcclique with $q=ab\in[kd/12,kd/4]$ colors.
  We obtain the following main theorem by extending this reduction to source instances with any number $\bar{q}\ge kd$ of colors, grouping these colors into $ab$ groups.

\producthardness*

\begin{proof}
  We use the clique-grouping construction of Ne\v{s}et\v{r}il and Poljak~\cite[Section~1.2]{NP85}.
  Fix $k,d$ and put
  \begin{equation*}
    a=\floor[\Big]{\frac{k}{2}},\qquad b=\floor[\Big]{\frac{d-1}{2}}.
  \end{equation*}
  In this proof, $\bar{q}$ denotes the number of colors of the source instance, and we allow any $\bar{q} \ge kd$.
  Notice that $\bar{q}$ does not necessarily equal $ab$.
  We may assume that every color class is nonempty, since otherwise the answer is no.

  First suppose that $ab\ge2$ and partition the $\bar{q}$ colors into $ab$ groups, each containing at most $\ceil{\bar{q}/(ab)}$ colors.
  Construct an $ab$-partite graph $H$ with one part for each group.
  The vertices in a part represent the cliques of $G$ containing exactly one vertex of every color in its group.
  Two vertices in different parts are adjacent precisely when the union of their represented cliques is a clique in $G$.
  A multicolored $ab$-clique in $H$ corresponds to a multicolored $\bar{q}$-clique in $G$, and conversely.
  Each part of $H$ has at most $N^{\ceil{\bar{q}/(ab)}}$ vertices.
  If a part is empty, we answer no; otherwise, we update $H$ by padding the parts to the same odd size at least three with isolated vertices.
  Since $\frac{kd}{12}\le ab\le\frac{kd}{4}\le\frac{N}{4}$ and $\bar{q}\ge kd$, the graph $H$ satisfies
  \begin{equation*}
    \card{V(H)}
      \le ab\paren[\big]{N^{\ceil[\big]{\frac{\bar{q}}{ab}}}+2}
      \le3abN^{\ceil[\big]{\frac{\bar{q}}{ab}}}
      \le N^{\frac{\bar{q}}{ab}+2}
      \le N^{\frac{14\bar{q}}{kd}}.
  \end{equation*}
  In addition, apply \Cref{lem:integer-reduction} to $H$ and append zero coordinates to obtain dimension $d$; if $k$ is odd, add one sufficiently distant integer point of polynomial coordinate magnitude to increase the center budget by one without changing the optimum.
  By \Cref{lem:integer-reduction}, the reduction from $H$ to the prescribed parameters $k,d$ takes time at most $\card{V(H)}^{c_{0}}$ and produces $n,L\le\card{V(H)}^{c_{0}}$, for an absolute constant $c_{0}\ge1$.
  After increasing $c_{0}$ if necessary to include the grouping, the entire reduction takes time at most $N^{14c_{0}\bar{q}/(kd)}$ and produces $n,L\le N^{14c_{0}\bar{q}/(kd)}$.

  An exact algorithm must inspect $\Omega(n)$ input points even for fixed $k,d$ and $L=\bigO(n\log n)$, since moving an unread point sufficiently far away may change the optimal centers without affecting its output; hence the assumed running time implies $\kappa kd+\nu\ge1$.
  Together with $\kappa kd>\nu$, this gives
  \begin{equation*}
    \kappa kd+\nu+1\le2\paren{\kappa kd+\nu}<4\kappa kd.
  \end{equation*}
  Including the construction time, the source instance is decided in time at most
  \begin{equation*}
      N^{14c_{0}\bar{q}/(kd)}+f\paren{k,d}n^{\kappa kd}L^{\nu}
      \le{}\paren{f\paren{k,d}+1}N^{\frac{14c_{0}\bar{q}}{kd}\paren{\kappa kd+\nu+1}}
      \le\paren{f\paren{k,d}+1}N^{56c_{0}\kappa \bar{q}}.
  \end{equation*}
  Choose a computable function $g(\cdot)$ that bounds $f(k,d)+1$ over all $k\ge2,d\ge3$ with $kd\le \bar{q}$ and absorbs the fixed overheads, and take $c\ge56c_{0}$.
  This proves the claimed running time when $ab\ge2$.
  If $ab=1$, then $kd\le12$ and the same input bound gives $\kappa>1/24$.
  Direct enumeration solves the source instance in time $\bigO(N^{2\bar{q}})$, which is also bounded by $g(\bar{q})N^{c\kappa \bar{q}}$ after increasing the absolute constant $c$ if necessary.
  If a clustering instance is required in this case, output $k$ distinct integer points with budget zero for a yes-instance and $k+1$ such points with budget zero for a no-instance.

  For the final assertion, use the single assumed clustering algorithm to run the preceding source algorithms for all parameter pairs $k\ge2,d\ge3$ with $kd\le \bar{q}$ in parallel, interleaving their steps, including the reductions.
  Every simulation decides the same source instance, so return the first answer.
  Their number and parameter-dependent factors are bounded by one computable function $g(\cdot)$.
  For every $\varepsilon>0$, the little-$o$ bound supplies a fixed pair with exponent at most $\varepsilon kd$ and $\nu+1\le\varepsilon kd$.
  For all sufficiently large $\bar{q}$, this pair is available and its simulation takes time at most $g(\bar{q})N^{c\varepsilon \bar{q}}$.
  The minimum of the available normalized exponents therefore tends to zero, giving time $g(\bar{q})N^{o(\bar{q})}$.
  Small values of $\bar{q}$ can be handled by direct enumeration.
  The same argument applies if the exponent is $o(kd)$ only along a single sequence with $kd\to\infty$, since the simulations do not need to identify that sequence.
\end{proof}

The parallel simulations above also apply when one parameter is a prescribed computable function of the other.
The corresponding pairs can be enumerated and have unbounded product $kd$, so restricting the simulations to these pairs gives the following corollary.

\begin{corollary}[Single-parameter reduction]\label{cor:parameter-curves}
  Let $\phi(\cdot) \colon \mathbb{N}_{\ge3}\to\mathbb{N}_{\ge2}$ and $\psi(\cdot)\colon\mathbb{N}_{\ge2}\to\mathbb{N}_{\ge3}$ be computable nondecreasing functions.
  If \kmeans restricted to $k=\phi(d)$ or $d=\psi(k)$ can be solved exactly in time
  \begin{equation*}
    f\paren{d}n^{o\paren{d\phi\paren{d}}}\poly\paren{L}\qquad\text{or}\qquad f\paren{k}n^{o\paren{k\psi\paren{k}}}\poly\paren{L},
  \end{equation*}
  for some computable function $f(\cdot)$, then \mcclique can be solved in time $g(q)N^{o(q)}$ for some computable function $g(\cdot)$.
\end{corollary}

% !TeX root = ../main.tex
\section{Conclusion}
\label{sec:conclusion}

We have made progress in understanding the complexity of the clustering of exact $k$-means. For $d \geq 3$, the picture is now essentially complete and the main remaining case is $d = 2$. When we prompted ChatGPT Astra, it gave arguments suggesting that, under a standard  complexity hypothesis (which is probably not valid anymore), for every $\varepsilon > 0$ the problem admits no algorithm with running time $n^{k^{1/2-\varepsilon}}$. However, these arguments are highly technical, and we have not been able to verify them.
It is also open whether a matching upper bound of $n^{O(\sqrt{k})}$ holds. We leave both questions open.
\section*{Statement on the Use of Generative AI}

We worked interactively with OpenAI's GPT-6 Astra and GPT-6.1 Sol models throughout the development of this paper.

For the algorithmic results, starting from the authors' ideas to use planar separators, we worked with GPT-6 Astra to develop an exact algorithm for \planarkmeans{} with running time $n^{k/(\log k)^{\Omega(1)}} \mathrm{poly}(L)$.
GPT-6 Astra and GPT-6.1 Sol with Readable Intelligence were used for the initial draft; proof simplifications and polishing were supported by Claude Fable 5.1 and Opus 5.5.

For the hardness results, our initial work with GPT-6 Astra yielded two reductions from \mcclique{} based on entirely different techniques: one to \kmeans{} in fixed dimension $d\ge3$, and the other to \textsc{Euclidean $2$-means} in unbounded dimension.
We first explored combining these constructions with GPT-6.1 Sol, but this did not directly lead to a unified reduction.
We then analyzed and simplified the underlying ideas, using our understanding to guide further iterations with the model.
After an extended period of iterations and exploration of many alternative gadgets, we selected an elegant construction among those considered and completed the unified reduction presented here.

We organized the exposition to reflect our own understanding of the arguments and used the models to help draft and revise the text and explanatory figures.
The authors independently reviewed the definitions, proofs, equivalence of the source and target instances, quantitative bounds, and citations retained in the manuscript.
The authors take full responsibility for the content and correctness of the paper.

\bibliographystyle{siam}
\bibliography{references}

\end{document}